\documentclass[11pt]{article}
\usepackage{url}
\usepackage{fullpage}
\usepackage{amsmath,amssymb,amsthm,mathtools}
\usepackage{color}
\usepackage{cite}
\usepackage{hyperref}
\usepackage{algorithmic}
\usepackage[boxed,linesnumbered]{algorithm2e}
\usepackage{cleveref}
\usepackage{enumitem}
\setlist[enumerate]{label=(\roman*)}
\usepackage{comment}
\usepackage{lmodern}
\usepackage{aliascnt}

\definecolor{corlinks}{RGB}{10,0,200}
\definecolor{cormenu}{RGB}{10,0,200}
\definecolor{corurl}{RGB}{10,0,200}

\hypersetup{
	colorlinks=true,
	urlcolor=corlinks,
	linkcolor=corlinks,
	menucolor=cormenu,
	citecolor=corlinks,
	pdfborder= 0 0 0
}

\newcommand{\MT}{\mathcal{MT}}
\newcommand{\PV}{\mathsf{PV}}
\newcommand{\PVO}{\mathsf{PV}_1}
\newcommand{\APC}{\mathsf{APC}_1}
\newcommand{\APX}{\mathsf{APX}_1}
\newcommand{\APCtwo}{\mathsf{APC}_2}
\newcommand{\PVtwo}{\mathsf{PV}_2}
\newcommand{\Ttwo}{\mathsf{T}^1_2}
\newcommand{\dWPHP}{\mathsf{dWPHP}}
\newcommand{\VNCtwo}{\mathsf{VNC}^{2}}
\newcommand{\VNCtwobar}{\overline{\mathsf{VNC}^{2}}}

\newcommand{\FNCtwo}{\mathsf{FNC}^{2}}
\newcommand{\Pvars}{\mathcal P}
\newcommand{\A}{\mathcal A}

\newcommand{\Q}{\mathbb{Q}}
\newcommand{\vbl}{\operatorname{vbl}}
\newcommand{\Bad}{\operatorname{Bad}}
\newcommand{\GammaP}{\Gamma^{+}}
\newcommand{\CP}{\operatorname{CP}}
\newcommand{\rank}{\operatorname{rank}}
\newcommand{\unrank}{\operatorname{unrank}}
\newcommand{\domn}{\operatorname{dom}}
\newcommand{\Pass}{\operatorname{Pass}}
\newcommand{\StepSet}{\operatorname{Steps}}
\newcommand{\Bsplit}{\mathbb B}
\newcommand{\barV}{\overline V}
\newcommand{\depth}{\operatorname{depth}}
\newcommand{\cell}{\operatorname{cell}}

\newtheorem{theorem}{Theorem}[section]
\newcommand{\sibling}[2]{%
  \newaliascnt{#1}{theorem}%
  \newtheorem{#1}[#1]{#2}%
  \aliascntresetthe{#1}%
  \crefname{#1}{#2}{#2s}\Crefname{#1}{#2}{#2s}}
\sibling{lemma}{Lemma}
\sibling{fact}{Fact}
\sibling{claim}{Claim}
\sibling{corollary}{Corollary}
\sibling{proposition}{Proposition}
\sibling{hypothesis}{Hypothesis}
\sibling{conjecture}{Conjecture}
\theoremstyle{definition}
\sibling{definition}{Definition}
\sibling{example}{Example}
\sibling{prob}{Problem}
\theoremstyle{remark}
\sibling{remark}{Remark}

\title{Feasible Proofs of the Lovász Local Lemma}
\author{Om Swostik Mishra\\{\footnotesize University of Oxford}\\{\footnotesize\url{om.mishra@mansfield.ox.ac.uk}} \and Dimitrios Tsintsilidas\\{\footnotesize University of Warwick}\\{\footnotesize\url{Dimitrios.Tsintsilidas@warwick.ac.uk}}}
\date{December 2026}

\begin{document}

\maketitle

\begin{abstract}
We study feasible proofs of the Lov\'asz Local Lemma (LLL) in the framework of Bounded Arithmetic. Our main result resolves an open problem of L\^e by formalising the Moser--Tardos theorem in the theory $\APC$, under the standard LLL condition, for instances in which the conditional probabilities of the bad events can be computed efficiently, such as those arising from $k$-CNF formulas. For such instances, our proof moreover yields a deterministic polynomial-time many-one reduction of the LLL good-assignment search problem to a single instance of $\mathsf{LossyCode}$. For bad events given only by their indicator circuits, we formalise the general Moser--Tardos theorem in $\APCtwo$, using Je\v{r}\'abek's approximate counting by hashing.

We also formalise several variants of the LLL under stronger hypotheses or in more restricted settings within weaker theories. In $\PV_1$, we formalise the Chandrasekaran--Goyal--Haeupler algorithm under constant exponent slack, as well as the deterministic Moser--Tardos construction for fixed dependency degree and fixed multiplicative slack. In $\VNCtwo$, we formalise the Haeupler--Harris parallel construction with a single maximal-independent-set computation in the symmetric atomic-event setting.

Together, these results give a proof-theoretic comparison of randomised, deterministic, and parallel forms of the LLL, and show how slack and algorithmic structure affect the strength of the theory needed to prove them.
\end{abstract}

\vspace{0.2cm}

\setcounter{tocdepth}{1}
\tableofcontents

\newpage
\section{Introduction}\label{sec:introduction}
\subsection{Context and Motivation}

Computational complexity theory studies the resources required to perform a computation.  A complementary question is to ask for the resources required to prove that a computation or a mathematical construction has the desired properties.  Bounded Arithmetic provides a natural framework for making this question precise.  Its theories are weak fragments of arithmetic whose axioms are designed to capture reasoning with computationally bounded objects, and whose provably total functions are closely related to standard complexity classes.  For example, Cook's theory $\PV$ (and its first-order extension $\PV_1$) can be regarded as a theory of polynomial-time reasoning: its language contains symbols for polynomial-time functions, and its axioms and proof principles are designed to capture feasible reasoning~\cite{Coo75,buss1986,KPT91,CN10,Kra95}.

From this perspective, formalising a theorem in a weak theory is not merely an exercise in verifying that an informal proof can be encoded.  It asks a quantitative question about the proof itself: ``which computational resources are needed to establish the result?'' In algorithms and complexity theory, one usually studies whether a mathematical object can be constructed efficiently or whether an algorithm runs in polynomial time, but Bounded Arithmetic adds a second layer to this question by asking whether the correctness proof of such a construction can itself be carried out using limited computational resources. A proof in $\PV_1$, for example, shows that the relevant objects and constructions can be handled using deterministic polynomial-time reasoning, whereas stronger theories permit additional forms of counting, search, or induction.  In this way, formalisation gives a refined measure of the computational content of mathematical arguments, and can distinguish between the complexity of an algorithm and the complexity of the reasoning needed to prove that the algorithm works. This distinction is not merely formal: even for polynomial-time algorithms, establishing correctness may require substantially stronger principles than those needed to express or execute the algorithm itself, as illustrated, for instance, by recent work on the formalisation of the AKS primality algorithm \cite{JJ26}.

This perspective on the computational content of proofs underlies the metamathematics of complexity theory, whose aim is to study complexity-theoretic barriers in a mathematically formal way \cite{Oli25}. A central question is to understand which forms of reasoning are captured by the proof techniques currently available to us, and which complexity-theoretic conjectures cannot be established using those resources. Hence, formalisation and unprovability results play complementary roles in this programme. Positive formalisation results identify the classes of arguments, constructions, and proof techniques that can be carried out within a given weak theory, while unprovability results (see \cite{Raz95,KO17,PS21,LO23,JT26,AM26}) show that certain statements cannot be established using the methods available in that theory. The significance of an unprovability theorem as a barrier to existing techniques therefore depends crucially on how much of current mathematical practice the underlying theory is known to formalise; the richer the collection of known methods captured by a theory, the stronger the interpretation of its unprovability results as genuine barriers in complexity theory.

Finally, formalisation results can also have direct algorithmic consequences.  Through witnessing theorems, proofs of suitable existential statements in bounded arithmetic can be transformed into explicit algorithms producing the corresponding witnesses \cite{buss1986,Kra95}. Thus formalisation is not only a tool for analysing the limitations of proofs; it can also extract computational information from them.

A substantial body of work illustrates how much of standard complexity-theoretic and algorithmic reasoning can already be formalised in $\PV_1$. At a foundational level, the theory proves the Cook--Levin theorem, while Pich also formalised the PCP theorem, including the combinatorial and pseudorandom ingredients needed in its proof \cite{Pic15}. The theory is also strong enough to capture non-trivial lower-bound arguments. Carmosino, Kabanets, Kolokolova, Oliveira and Tsintsilidas formalised Subbotovskaya's restriction method for the $\Omega(n^{3/2})$ formula-size lower bound for Parity \cite{CKKOT25}, and more recently Chen, Li, Oliveira and Williams formalised the classical lower bound for Parity against polynomial-size constant-depth circuits \cite{CLOW26}. What is more, Li's work on feasible mathematics develops $\PV_1$ proofs of correctness for standard data structures and textbook algorithms, like Dijkstra's shortest-path algorithm \cite{Li25}. Taken together, these results show that $\PV_1$ is capable of formalising a surprisingly broad range of the deterministic proof techniques that appear throughout algorithms and complexity theory. Beyond $\PV_1$, a much wider literature has established formalisation results for complexity-theoretic, combinatorial, counting, and algebraic arguments in other theories of Bounded Arithmetic of varying strength; see, for example, \cite{SC04,BKZ15,BKKK20,TC21,AT25,AA25}.

Probabilistic reasoning presents a particularly interesting challenge for this programme.  A probabilistic proof typically reasons about a space containing exponentially many possible outcomes, so that even when sampling a single outcome is efficient, estimating the probability of an event may require counting an exponentially large set.  This kind of reasoning is not automatically available in $\PV_1$, and therefore an efficient randomised algorithm does not need to come with a correctness proof formalisable using deterministic polynomial-time reasoning.  Je\v{r}\'abek developed a systematic framework for overcoming this difficulty using the dual weak pigeonhole principle and approximate counting \cite{Jer04,Jer07}.  The resulting theory $\APC$ extends $\PV_1$ with the ability to approximately compare the sizes of exponentially large polynomial-time definable sets, providing a general framework for feasible probabilistic reasoning. For counting with an error relative to the size of the counted set, he later developed approximate counting by hashing in the stronger theory $\APCtwo$ \cite{jevrabek2009approximate}.  This machinery has been used to formalise a variety of probabilistic tools and arguments, including concentration bounds and derandomisation results \cite{Jer07}, randomised algorithms for bipartite perfect matching and the Goldreich--Levin theorem \cite{LC11,Le14}, as well as probabilistic proofs of classical circuit lower bounds based on random restrictions and related techniques \cite{MP20}.

It is natural to ask how much of the additional strength required for probabilistic reasoning is genuinely necessary for particular theorems.  In some cases, although a theorem is most naturally proved by a probabilistic argument, the randomness can ultimately be eliminated not only from the underlying algorithm, but also from its correctness proof, yielding a formalisation already in $\PV_1$. In this sense, derandomisation has a metamathematical dimension: it asks whether probabilistic reasoning can itself be replaced by deterministic feasible reasoning. The recent work of Chen, Li, Oliveira and Williams has explored this question by introducing the intermediate theory $\APX$ in order to
isolate weaker principles sufficient for probabilistic polynomial-time reasoning \cite{CLOW26}.

The Lov\'asz Local Lemma (LLL) provides a particularly natural setting in which to study the proof-theoretic role of probabilistic reasoning.  Its classical proof is one of the paradigmatic applications of the probabilistic method \cite{EL75}, while Moser and Tardos gave a remarkably simple randomised resampling algorithm for constructing the objects whose existence it guarantees \cite{MT10}.  The first steps towards a formalisation in Bounded Arithmetic were taken by L\^e, who used Moser's constructive argument \cite{Moser09} to formalise a restricted version of the LLL for bounded-occurrence $k$-CNF formulas in $\APC$ \cite{Le14}. Extending this result to the general Moser--Tardos theorem, however, remained open. L\^e identified the main obstacle in the standard analysis: the bounds on witness trees are obtained through an infinite branching process, whose treatment does not directly translate into feasible arithmetic, and explicitly left the formalisation of the general theorem as an open problem.

\paragraph{This paper.}
We study the proof-theoretic complexity of the Lov\'asz Local Lemma across several of its main constructive forms. Our first result resolves the problem left open by L\^e \cite{Le14}: we formalise the Moser--Tardos theorem in $\APC$, under the ordinary LLL condition, for instances given together with circuits computing the conditional probabilities of the bad events. For bad events given only by their indicator circuits, we formalise the general Moser--Tardos theorem in $\APCtwo$. We then show that additional structure allows the required reasoning to be carried out in weaker theories. Under the slack condition of Chandrasekaran, Goyal and Haeupler \cite{CGH13}, we formalise their deterministic LLL in $\PV_1$. For fixed dependency degree and multiplicative-slack parameter, we also give a $\PV_1$ formalisation of the deterministic Moser--Tardos construction itself. Finally, we turn to parallel reasoning and formalise the Haeupler--Harris witness-DAG construction with a single maximal-independent-set computation \cite{HH17} in $\VNCtwo$ for the symmetric atomic-event setting.

\subsection{The Lov\'asz Local Lemma and its algorithmic forms}

The Lov\'asz Local Lemma, introduced by Erd\H{o}s and Lov\'asz, is one of the fundamental tools of the probabilistic method \cite{EL75}. Informally, it asserts that a collection of unlikely bad events can be avoided simultaneously provided that their dependencies are sufficiently sparse. The essential feature is that the hypothesis is \emph{local}: unlike a union-bound argument, it depends only on the neighbourhood of each event and not on the total number of bad events. This makes the LLL particularly well suited to combinatorial objects described by many local constraints, such as CNF formulas.

We work in the variable framework. Let $\mathcal P$ be a family of mutually independent variables and let $\mathcal A$ be a finite collection of bad events, where each $A\in\mathcal A$ depends only on a set $\vbl(A)\subseteq\mathcal P$. We write
\[
\Gamma(A)
=
\{B\in\mathcal A\setminus\{A\} :
\vbl(A)\cap\vbl(B)\neq\varnothing\}.
\]
The asymmetric LLL states that if there are numbers $x_A\in(0,1)$ such that
\[
\Pr[A]
\leq
x_A\prod_{B\in\Gamma(A)}(1-x_B) =: x_A'
\qquad
(A\in\mathcal A),
\]
then there exists an assignment on which no bad event occurs.

In the symmetric setting, every bad event has probability at most $p$ and depends on at most $d$ other events, that is, $|\Gamma(A)|\leq d$ for every $A\in\mathcal A$. Taking $x_A=1/(d+1)$ gives $x'_A\geq\lambda_d$, where
\[
\lambda_d:=\frac{d^d}{(d+1)^{d+1}}=\frac{1}{(d+1)(1+1/d)^d}>\frac{1}{e(d+1)},
\]
so the condition $p\leq\lambda_d$, and in particular the familiar condition $ep(d+1)\leq 1$, is sufficient. For example, for an exact-width $k$-CNF formula under a uniformly random assignment, a clause is falsified with probability $2^{-k}$, and the LLL guarantees satisfiability when each clause overlaps with at most $2^k/e-1$ others.

The classical LLL proof is existential. A major question was therefore whether the assignment whose existence it guarantees can be found efficiently. The breakthrough of Moser and Tardos gave an exceptionally simple randomised algorithm \cite{MT10}. One samples all variables independently and, as long as some bad event $A$ is true, resamples precisely the variables in $\vbl(A)$. Under the ordinary LLL condition $\Pr[A]\leq x'_A$, the algorithm terminates efficiently in expectation; in particular, the expected number of resamplings of $A$ is at most $x_A/(1-x_A)$.

The algorithm is simple, but its analysis is considerably subtler. Every resampling gives rise to a \emph{witness tree} encoding the earlier events which may have influenced it. The probability of a fixed witness is bounded by the product of the probabilities of its labels, and the total weight of the relevant witnesses is controlled through an auxiliary branching process. Thus the algorithm itself is efficiently executable, while its correctness proof reasons about a much larger probabilistic object. This distinction is precisely what makes the LLL interesting from the perspective of Bounded Arithmetic, as pointed out in \cite{Le14}.

Several deterministic and parallel variants of the Moser--Tardos framework are also known. Chandrasekaran, Goyal and Haeupler gave a deterministic polynomial-time algorithm, with no bounded-degree assumption, under a fixed exponent-slack condition
\[
\Pr[A]\leq (x'_A)^{1+\varepsilon},
\]
for fixed $\varepsilon>0$ \cite{CGH13}. Their main idea is to replace ordinary witness trees by a carefully chosen family of partial witnesses whose relevant members can be kept polynomially bounded. In a different regime, the original Moser--Tardos argument can itself be derandomised when the dependency degree and a multiplicative-slack parameter are fixed constants \cite{MT10}: large witnesses have exponentially decreasing weight, while the logarithmic-size witnesses which must be avoided can then be enumerated explicitly.

There is also a parallel version of the story. In the symmetric setting, Haeupler and Harris developed a formulation based on witness DAGs \cite{HH17}. Their construction encodes possible resampling histories by DAGs, forms an inconsistency graph between them, and reduces the global choice to a single maximal-independent-set computation (one-MIS). Their one-MIS framework applies under a fixed slack condition, asymptotically $ep(d+1)^{1+\varepsilon}\leq1$ for fixed $\varepsilon>0$. We use it in the form
\[
p\leq\lambda_d\,(d+1)^{-\varepsilon},
\qquad\text{or, writing }\varepsilon=a/b\text{ for fixed integers }1\leq a\leq b,\qquad
p^b(d+1)^a\leq\lambda_d^b.
\]

\subsection{Our Results}\label{subsec:results}

We give four different formalisations of the constructive versions of the LLL. Together they compare the feasible probabilistic reasoning in $\APC$ and $\APCtwo$, the deterministic polynomial-time reasoning in $\PV_1$, and the low-depth parallel reasoning in $\VNCtwo$.

\paragraph{1. The Moser--Tardos theorem.}
The first and main result is the formalisation of the correctness of the Moser--Tardos algorithm under the ordinary LLL condition. This formalisation resolves the problem left open by L\^e \cite{Le14}, who only formalised a weaker bounded-occurrence $k$-CNF case and asked if it is possible to achieve the full bound and the full Moser--Tardos theorem in the theory $\APC$. 

Here, we consider two different cases: whether the conditional probabilities of the bad events are efficiently computable or not.

In the first case, the instance comes with a conditional-probability circuit, which computes the probability of each bad event under a partial assignment (\Cref{def:cp}); in particular, CNF formulas have such circuits.

\begin{theorem}[Informal; Moser--Tardos in $\APC$, \Cref{thm:LLL-in-APC}]
Suppose that an LLL instance is given together with its conditional-probability circuit and satisfies
\[
\Pr[A]\leq x'_A
\qquad
\text{for every }A\in\mathcal A.
\]
Then $\APC$ proves that there exists a total assignment under which no bad event occurs.
\end{theorem}

The resampling algorithm of Moser--Tardos is already a polynomial-time computation; the difficulty is to reproduce its probabilistic analysis feasibly. We replace the usual appeal to an infinite branching process by finite combinatorial objects, and construct in $\PV_1$ an explicit compression of the set of resampling tables on which a sufficiently long run fails.

This also gives a concrete algorithmic consequence. For instances with a conditional-probability circuit, the search problem of finding a good assignment admits a deterministic polynomial-time many-one reduction to a single instance of $\mathsf{LossyCode}$ (\Cref{cor:lossycode}). In particular, it belongs to the class $\mathsf{FLOSSY}$ \cite{LiPyneTell24}, which is contained in the class of total search problems admitting zero-error randomised polynomial-time algorithms \cite{Kor22}. Thus, compared with the original randomised Moser--Tardos procedure, our reduction isolates the entire randomised search into a single instance of $\mathsf{LossyCode}$.

In the second case, we consider the general representation of the problem without a conditional-probability circuit. Here, the bad events are given only by their indicator circuits, and their probabilities, which may be exponentially small, have to be estimated by approximate counting with a relative error. Using Je\v{r}\'abek's approximate counting by hashing \cite{jevrabek2009approximate}, we prove the general Moser--Tardos theorem in the stronger theory $\APCtwo$.

\begin{theorem}[Informal; general Moser--Tardos in $\APCtwo$, \Cref{thm:apc2-moser-tardos}]
Suppose that the bad events of an LLL instance are given by their indicator circuits and that
\[
\Pr[A]\leq x'_A
\qquad
\text{for every }A\in\mathcal A,
\]
where the probabilities are measured by approximate counting by hashing. Then $\APCtwo$ proves that there exists a total assignment under which no bad event occurs.
\end{theorem}

In the remaining results, the instance again comes with a conditional-probability circuit: the deterministic constructions fix the resampling table by the method of conditional expectations, which uses these probabilities, while in the parallel setting the bad events are atomic, so their probabilities are computed directly.

\paragraph{2. Slack LLL in $\PV_1$.}
The algorithm of Chandrasekaran, Goyal and Haeupler \cite{CGH13} uses a polynomially bounded family of combinatorial objects, called partial witnesses, that are enumerable in polynomial time. This, however, requires a stronger bound on the event probabilities. Their correctness proof also uses an infinite branching process, an issue that we resolve as in the previous case. The resampling table of this algorithm is constructed by an exact conditional-expectation argument, formalisable in $\PV_1$.

\begin{theorem}[Informal; CGH in $\PV_1$, \Cref{thm: LLL in PV}]
For every fixed standard integer $r\geq 1$, $\PV_1$ proves the LLL under the condition
\[
\Pr[A]\leq (x'_A)^{1+1/r}
\qquad
\text{for every }A\in\mathcal A.
\]
Moreover, a good assignment is produced by a $\PV$-function.
\end{theorem}

Hence not only the CGH algorithm but also the correctness of its derandomisation can be proved using deterministic polynomial-time reasoning. We note that in this case, the dependency degree $d$ may grow with the input.

\paragraph{3. Fixed-degree deterministic Moser--Tardos.}
If the dependency degree is constant, Moser and Tardos gave a deterministic algorithm for a multiplicative-slack version of the LLL \cite{MT10}. The same finite witness machinery yields a $\PV_1$ formalisation of this algorithm, too.

\begin{theorem}[Informal; deterministic Moser--Tardos in $\PV_1$, \Cref{thm:det-mt-pv}]
For every fixed standard $d\geq 0$ and $r\geq 2$, $\PV_1$ proves the LLL for instances satisfying
\[
|\Gamma(A)|\leq d, \qquad \Pr[A]
\leq
\left(1-\frac1r\right)x'_A
\;
\text{ for every }A\in\mathcal A.
\]
The good assignment is produced by a $\PV$-function.
\end{theorem}

Here $d$ and $r$ are fixed outside the theory, so the theorem is a schema and the polynomial bound may depend on them. Multiplicative slack gives an exponential decay in witness weight, and the fixed-degree hypothesis makes the relevant logarithmic-size witnesses polynomially enumerable.

\paragraph{4. The parallel Lov\'asz Local Lemma.}
The final formalisation is the proof of correctness of the one-MIS construction of Haeupler and Harris \cite{HH17}. The result is stated for the symmetric setting with explicitly represented atomic bad events over independent unbiased Boolean variables.

\begin{theorem}[Informal; Haeupler--Harris in $\VNCtwo$, \Cref{thm:hh-vnc2}]
Let $a,b$ be fixed integers with $1\leq a\leq b$, let $p$ bound the bad-event probabilities and let every event depend on at most $d$ other events. Then the Haeupler--Harris one-MIS construction can be formalised in $\VNCtwo$ for explicit atomic bad events over independent fair bits satisfying
\[
p^b (d+1)^a\leq \lambda_d^b.
\]
Consequently, $\VNCtwo$ proves the existence of a good assignment, and the corresponding assignment is computed by an $\FNCtwo$ function.
\end{theorem}

Here, the witness DAGs, the family of candidate resampling tables, the inconsistency graph, and the maximal-independent-set computation are all implemented by uniform circuits of polynomial size and depth $O(\log^2 N)$. Thus, a substantial parallel form of the LLL can be justified already by low-depth reasoning.

\paragraph{Comparison of the four formalisations.} The four results are distinguished by the mechanism used to control the possible resampling histories. In the CGH regime, partial witnesses and slack produce an explicit polynomial family. In the Moser--Tardos theorem, ordinary witnesses remain too numerous to enumerate, and $\APC$ replaces explicit enumeration by compression and the dual weak pigeonhole principle; without a conditional-probability circuit, the compression is built from approximate counts in $\APCtwo$. Under fixed dependency degree, the ordinary witnesses become explicitly enumerable. In the parallel setting, witness DAGs reorganise the global dependency structure so that consistency can be resolved by a low-depth MIS computation.

The differences between the four formalisations become particularly transparent for the well-known application of the LLL for the satisfiability of exact-width $k$-CNF formulas (\Cref{thm:kcnf}). Here $d$ is the maximum number of other clauses sharing a variable with a given clause, and under a uniformly random assignment every bad event has probability $2^{-k}$. With $\lambda_d$ as above, our results give the following comparison:
\[
\begin{array}{c|c|c}
\text{formalisation}
& \text{symmetric sufficient condition}
& \text{sufficient bound on }d \\\hline \\[-3mm]
\text{Moser--Tardos in }\APC
& 2^{-k}\leq \lambda_d
& \displaystyle d+1\leq \frac{2^k}{e}
\\[4mm]
\text{CGH in }\PVO
& 2^{-k}\leq \lambda_d^{1+1/r}
& \displaystyle d+1\leq \frac{2^{\,kr/(r+1)}}{e}
\\[4mm]
\text{Deterministic MT in }\PVO
& 2^{-k}\leq (1-1/r)\lambda_d
& \displaystyle d+1\leq
\left(1-\frac1r\right)\frac{2^k}{e}
\\[5mm]
\text{HH one-MIS in }\VNCtwo
& 2^{-k}\leq \lambda_d(d+1)^{-a/b}
& \displaystyle d+1\leq e^{-\,b/(a+b)}2^{\,kb/(a+b)}
\end{array}
\]

The table should be read with an important distinction between the uniform and fixed-parameter regimes. In the MT, CGH, and HH results, the dependency degree $d$ is part of the input and may grow with $k$; only in the deterministic Moser--Tardos formalisation is $d$ fixed. In particular, our $\APC$ formalisation reaches the ordinary symmetric LLL range $d+1\lesssim 2^k/e$ uniformly in $k$ and $d$. This improves the range previously obtained in Bounded Arithmetic by L\^e, whose $\APC$ formalisation for $k$-CNF allowed at most $2^{k-3}$ clauses dependent on any given clause. The CGH and Haeupler--Harris results retain a growing dependency degree in the weaker theories $\PV_1$ and $\VNCtwo$, respectively, at the price of additional slack, while the deterministic Moser--Tardos result works much closer to the ordinary LLL threshold but only for fixed degree. Finally, for the same slack $\varepsilon=1/r=a/b$, the CGH and HH bounds have the same exponent $k/(1+\varepsilon)$, and HH improves only the constant, from $1/e$ to $e^{-1/(1+\varepsilon)}$. On the other hand, CGH applies to general asymmetric instances, whereas HH is restricted to symmetric atomic events over fair bits.

\subsection{Proof Overview and Formalisation Challenges}

Our proofs share a common resampling-table viewpoint. We encode in advance the randomness used by the construction in a finite table $T$, and analyse possible resampling histories through finite witness structures associated with this table. These witnesses record the dependencies responsible for the resamplings and provide certificates for executions that are too long or otherwise unsuccessful. The central goal is therefore to obtain a table for which the relevant witness obstructions cannot occur. Once such a table is obtained, the corresponding construction yields an assignment avoiding all bad events. The results differ mainly in how the table and the corresponding assignment are obtained, and in the amount of reasoning needed to prove that it exists.

\paragraph{Eliminating the infinite branching process.}
The first obstacle already appears in the standard Moser--Tardos analysis. The usual bound on the total weight of witness trees is obtained by comparison with an infinite Galton--Watson branching process. This is an elegant probabilistic argument, but it does not directly translate into the weak theories considered here, where the proof must be carried out with explicitly bounded finite objects.

Our first step is to isolate the finite combinatorial content of this argument. To every finite witness we associate a structural cylinder recording, for each possible branch, whether that branch is present or absent. Distinct witnesses yield incompatible cylinders: at the first point where two trees differ, one cylinder requires a branch to be present and the other requires it to be absent. The branching-process estimate is therefore reduced to the finite statement that every pairwise-incompatible family of cylinders has total weight at most one.

We prove this directly in $\PV_1$ by a bounded descent on the total number of coordinates occurring in the family. At each step, we split on one coordinate and preserve a hypothetical violation of the weight bound while strictly decreasing the remaining complexity. This recovers the standard witness bounds without formalising any infinite stochastic object. The resulting mass bound is used in both $\PV_1$ constructions, and the computation of the weight of a cylinder is used again in the $\APC$ proof. In the parallel setting, the relevant witnesses are small enough that the recursive argument of Moser and Tardos can be carried out directly in $\VNCtwo$.

\paragraph{Deterministic constructions in $\PV_1$.}
For the Chandrasekaran--Goyal--Haeupler algorithm, the relevant objects are \emph{partial witnesses}. Using exponent slack together with a finite witness bound, one can restrict attention to witnesses whose weights lie in a suitable critical interval. Thus, the formalisation works with an explicitly bounded list of these objects that can actually be generated by a $\PV$-function. We then construct the resampling table by formalising the method of conditional expectations: an exact rational potential measures the expected number of these witnesses that pass the table check of a random completion of a partially fixed resampling table, and the conditional-probability circuits give the averaging identity needed to fix each table entry without increasing this potential. Finally, a finite range argument proves inside $\PV_1$ that if a witness of weight below the critical interval occurred during the resulting execution, then one of the enumerated critical witnesses would occur as well.

The fixed-degree deterministic Moser--Tardos result follows the same broad strategy but in a different parameter regime. Here the witnesses are ordinary full witness trees rather than partial witnesses. Constant multiplicative slack gives exponential decay in their weights, while the fixed dependency degree makes the logarithmic-size witnesses in the critical range polynomially enumerable. The same exact conditional-expectation argument then produces a table avoiding every critical witness. Thus both $\PV_1$ proofs proceed by explicitly constructing a table which avoids a polynomially bounded obstruction family; the two arguments differ in the mechanism that makes this family small.

\paragraph{The ordinary Moser--Tardos theorem.}
The formalisation of the ordinary Moser--Tardos theorem requires more than replacing the infinite branching process by a finite witness bound. At zero slack, the standard strategy of explicitly listing the relevant witnesses and choosing a table which avoids them is no longer feasible, since the witness family need not be polynomially bounded. We therefore reorganise the proof around the set of resampling tables on which a bounded Moser--Tardos execution fails.

Several finite constructions are needed to make this argument feasible. We first replace each rational product distribution by an explicit finite uniform token space. The conditional-probability circuits then yield polynomial-time ranking and unranking procedures for the local samples on which a bad event occurs, and the LLL inequalities are realised as explicit injections between finite sets. For a fixed full witness, these local injections can be applied simultaneously because admissibility guarantees that distinct vertices use disjoint table cells.

The main remaining issue is to aggregate these local compressions over all possible witnesses without enumerating them. For this purpose we replace the usual branching process by a finite branching transcript. The transcript both encodes the witness and supplies exactly the factor required to combine the local compressions. Aggregating over all resampling occurrences and event labels produces, already in $\PV_1$, a single injection which compresses the set of tables on which the bounded resampling algorithm reaches its cutoff by two bits, together with a $\PV$-decidable range and a $\PV$-computable inverse on that range.

At this point the entire witness analysis and coding argument is already carried out in $\PV_1$. The only use of $\APC$ is a final application of $\dWPHP(\PV)$, which converts one bit of this compression into the existence of a successful resampling table. The second bit gives the algorithmic consequence stated above: the search for a good LLL assignment reduces to a single instance of $\mathsf{LossyCode}$.

\paragraph{Without conditional-probability circuits.}
In the proof above, the conditional-probability circuits are used only to rank the bad local samples of each event exactly. Without them, we rank these samples approximately: in $\APCtwo$, approximate counting by hashing gives an injection of the bad local samples of $A$ into an interval of length at most $(1+\varepsilon)x'_AM_A$, where $M_A$ is the number of local samples. With $\varepsilon:=1/(2H)$, where $H$ is the resampling bound, the relative errors over a witness with at most $H$ vertices accumulate to a factor $(1+\varepsilon)^H\leq 2$, which is absorbed by the second bit of the compression. The rest of the proof goes through with polynomial-time functions with an $\mathsf{NP}$ oracle in place of polynomial-time functions.

\paragraph{The parallel construction.}
The Haeupler--Harris argument requires a different reformulation, since every auxiliary object used by the construction must admit a uniform low-depth representation and every step of the correctness proof must be expressible in $\VNCtwo$. Witness trees are replaced by collectible witness DAGs (CWDs). We develop an explicit low-depth treatment of prefixes, consistency, merging, and compatibility, and prove a finite range lemma showing that every sufficiently large compatible CWD has a compatible prefix whose size lies in a logarithmic critical interval. We also give canonical $\FNCtwo$ encodings of these CWDs and prove a finite mass bound in a form that can be verified inside $\VNCtwo$.

The construction of the resampling table presents a further difficulty. The sequential method of conditional expectations used in the $\PV_1$ arguments is not available in low depth, so we replace it by an explicit polynomial-size almost-independent family of Boolean resampling tables. The required pseudorandomness is established by an explicit finite-field construction; the corresponding probability estimates are converted into finite cardinality inequalities formalisable in $\VNCtwo$. Combining these estimates with the CWD mass bound and the slack condition shows that some seed produces a table with no compatible critical CWD, and the least such seed can be selected by an $\FNCtwo$ computation.

Even after fixing the table, a final assignment is not directly available because there is no sequential Moser--Tardos execution in the low-depth setting. We therefore consider the polynomial-size family of compatible single-sink witness DAGs and build their inconsistency graph. A uniform deterministic $\mathsf{NC}^2$ maximal-independent-set circuit selects a maximal pairwise-consistent family. Its members can be merged, and the resulting WD determines how many entries of each table row have been consumed; the next unused entries define the final assignment. If a bad event remained true, one could append it as a new compatible sink consistent with the selected family, contradicting maximality.

\subsection{Open Problems and Further Directions}

Our results leave several natural questions about the proof-theoretic and computational complexity of the LLL. A fundamental question is whether the ordinary LLL can be formalised in a theory weaker than $\APC$. Since our proof applies $\dWPHP(\PV)$ only to a compression constructed in $\PV_1$, it is natural to ask whether this step can be replaced by a weaker principle, and in particular whether the Moser--Tardos theorem can be formalised in $\APX$. More ambitiously, can the ordinary LLL be formalised in $\PV_1$? By witnessing, such a result would yield a deterministic polynomial-time algorithm for the corresponding LLL search problem, and would therefore have consequences beyond Bounded Arithmetic.

A second question concerns the conditional-probability circuits. Our proof of the general Moser--Tardos theorem uses approximate counting by hashing, and hence the stronger theory $\APCtwo$. Can the general theorem, for bad events given only by their indicator circuits, be proved in $\APC$? Since the probabilities $x'_A$ may be exponentially small, this requires counting the bad local samples with a relative error, which is beyond the approximate counting available in $\APC$.

The reduction to $\mathsf{LossyCode}$ raises a complementary question in the opposite direction. We show that, for instances with a conditional-probability circuit, the search problem of finding a good assignment under the ordinary LLL condition is polynomial-time many-one reducible to $\mathsf{LossyCode}$, and hence belongs to $\mathsf{FLOSSY}$. Is this upper bound tight? In particular, is $\mathsf{LossyCode}$ reducible to the LLL good-assignment problem, perhaps already for a natural restricted family such as bounded-width CNF formulas? Such a result would make the LLL search problem complete for $\mathsf{FLOSSY}$ and would provide evidence that the final use of $\dWPHP(\PV)$ in our proof reflects an intrinsic computational feature of the problem rather than an artefact of our formalisation.

A more concrete question concerns the gap between our two $\PV_1$ formalisations. The CGH construction allows the dependency degree to grow with the input, but requires exponent slack, whereas the deterministic Moser--Tardos argument works under the weaker multiplicative-slack condition only when the dependency degree is fixed. Can the fixed-degree assumption be removed? Equivalently, can one obtain a uniform $\PV_1$ formalisation of the LLL under constant multiplicative slack when the dependency degree is allowed to grow?

Finally, our $\VNCtwo$ result is restricted to the symmetric atomic-event setting over independent fair bits. Can the formalisation be extended to asymmetric instances, more general product distributions, or richer representations of bad events? More broadly, how close to the ordinary LLL condition can one get while retaining both a uniform low-depth construction and a correctness proof in $\VNCtwo$?

\subsection{Organisation of the Paper}

The remainder of the paper is organised as follows. \Cref{sec:preliminaries} introduces the theories we use, the search problem $\mathsf{LossyCode}$, and the encoding of LLL instances. \Cref{sec:det-lll-pv} formalises the Chandrasekaran--Goyal--Haeupler algorithm in $\PV_1$; it also introduces the witness trees and the finite mass bound used in the later sections. \Cref{sec:apc-proof} proves the Moser--Tardos theorem in $\APC$ via the compression argument, and \Cref{sec:apc2-moser-tardos} extends it to the general Moser--Tardos theorem in $\APCtwo$. \Cref{sec:det-mt-pv} gives the fixed-degree deterministic Moser--Tardos formalisation in $\PV_1$, while \Cref{sec:hh-vnc2} formalises the Haeupler--Harris one-MIS construction in $\VNCtwo$. Finally, \Cref{sec:kcnf} specialises and compares the four results for $k$-CNF formulas.

\paragraph{AI Disclosure}
Large language models were used substantially at several stages of this work. In particular, GPT-5.5 was used to understand and clarify ideas in the original proofs. The proofs in \Cref{subsec:apc-local,subsec:apc-transcripts} and \Cref{sec:hh-vnc2} were first drafted with the help of GPT-5.5 and GPT-5.6, and those in \Cref{sec:apc2-moser-tardos} with the help of GPT-6. GPT-5.6 and Claude Opus 5.5 were also used for drafting, checking and revising parts of the manuscript. The authors simplified these proofs, verified the correctness and originality of all content, including references, and take full responsibility for the paper.

\paragraph{Acknowledgements}
We would like to thank Igor C. Oliveira for suggesting the problem of formalising the Lov\'asz Local Lemma and its variants in Bounded Arithmetic. We also thank the anonymous reviewers for their suggestions on the presentation, and for suggesting the $\APCtwo$ formalisation of the general Moser--Tardos theorem.

Furthermore, we would like to thank the Isaac Newton Institute for Mathematical Sciences, Cambridge, for support and hospitality during the programme ``Logical foundations of complexity theory'', where the final version of this paper was completed. This work was supported by EPSRC grant EP/Z000580/1. Dimitrios Tsintsilidas was supported by the UKRI Frontier Research Guarantee Grant EP/Y007999/1, the Centre for Discrete Mathematics and its Applications (DIMAP) at the University of Warwick, and the Chancellor's International Scholarship.

\section{Preliminaries}\label{sec:preliminaries}
\subsection{Bounded Arithmetic background}

We briefly recall the theories and formalisation conventions used throughout the paper. For general background on Bounded Arithmetic we refer to~\cite{CN10,Kra95,buss1986}. All finite objects are represented by their standard binary encodings, and all complexity bounds are measured with respect to the length of these encodings. Whenever a parameter is declared to be a fixed standard integer, it is fixed externally to the theory and may affect the polynomial bound of the corresponding construction. For a positive integer $N$, we write $[N]:=\{1,\ldots,N\}$.

The theory $\PV_1$ is our base theory for polynomial-time reasoning. We use the language of $\PV$, containing function symbols for polynomial-time functions, together with the usual induction principles of $\PV_1$. A $\PV$-function will mean a polynomial-time function represented in this language. In particular, bounded searches over polynomially many candidates, manipulation of polynomial-length sequences and finite combinatorial structures, and arithmetic on polynomial-length integers and rationals are represented by $\PV$-functions. When we say that a construction is formalised in $\PV_1$, we mean that the relevant functions are $\PV$-functions and that $\PV_1$ proves the properties asserted of their outputs.

By \emph{bounded induction} we mean induction on a number $s\leq N$, where $N$ is bounded by the length of the input (for instance, the stage of an iterative construction, or the length of an explicitly given list), applied to a statement expressed by a $\PV$-predicate. Such statements often contain quantifiers ranging over explicitly given lists of polynomial length; these are evaluated by $\PV$-functions, so the statement is again a $\PV$-predicate. Bounded induction is thus an instance of the length induction available in $\PV_1$. It is the way we verify polynomial-time iterative constructions. In particular, it gives the following standard facts.

\begin{fact}
\label{lem:finite-rational-algebra}
$\PVO$ proves the usual identities and order rules for polynomial-length sequences of rational numbers. In particular, it proves commutativity, associativity and distributivity
of finite sums and products, monotonicity of finite sums and of products of numbers in $[0,1]$,
and, for each fixed $r\geq 1$,
\[
0\leq a,b\ \wedge\ a^r\leq b^r
\quad\Longrightarrow\quad
a\leq b.
\]
\end{fact}

The theory $\APC$~\cite{Jer04} extends $\PV_1$ by the dual weak pigeonhole principle for $\PV$-functions. We use it in the following form: for every $\PV$-function $f$, possibly with parameters,
\[
\mathsf{dWPHP}(\PV):
\qquad
\forall N>0\
\exists y\in[2N]\ \forall x\in[N]\; f(x)\neq y.
\]
Composing $f$ with the standard $\PV$-bijections between intervals and polynomial-time encoded finite product spaces, the same holds for maps from a product space of size $N$ to one of size $2N$. We use no additional properties of approximate counting. In \Cref{sec:apc-proof}, all coding and compression maps are constructed and verified already in $\PV_1$, and $\mathsf{dWPHP}(\PV)$ is invoked only at the final existence step.

\paragraph{Lossy codes.} The computational content of $\mathsf{dWPHP}(\PV)$ is captured by the following total search problem, introduced by Korten~\cite{Kor22}. An instance of $\mathsf{LossyCode}$ consists of Boolean circuits
\[
C:\{0,1\}^n\to\{0,1\}^{n-1},
\qquad
D:\{0,1\}^{n-1}\to\{0,1\}^n,
\]
and a solution is any $x\in\{0,1\}^n$ with $D(C(x))\neq x$. Since $D\circ C$ takes at most $2^{n-1}$ values, at least half of all $x\in\{0,1\}^n$ are solutions, and a solution is verified by evaluating the two circuits. Thus $\mathsf{LossyCode}$ is a total $\mathsf{NP}$ search problem, and it is solved in zero-error randomised polynomial time by sampling $x$ uniformly. We write $\mathsf{FLOSSY}$ for the class of total search problems that are deterministic polynomial-time many-one reducible to $\mathsf{LossyCode}$. The $\forall\Sigma^b_1$-consequences of $\APC$ are witnessed by polynomial-time algorithms with access to a $\mathsf{LossyCode}$ oracle; this is due to Wilkie (unpublished) and Thapen~\cite{Tha02}.

For the parallel formalisation we use the standard two-sorted theory $\VNCtwo$ and its universal conservative extension. The first sort consists of numbers and the second sort of finite binary strings. The provably total string functions of the universal extension are the functions in $\FNCtwo$, represented by FO-uniform polynomial-size Boolean circuits of depth $O(\log^2 N)$. We use the universal extension when it is convenient to name such functions explicitly. Statements in the original language are transferred back to $\VNCtwo$ by conservativity. In $\VNCtwo$, the analogues of the polynomial-time constructions above are given by uniform $\mathsf{NC}^2$ circuits, and their correctness is proved using the available bounded induction and circuit-evaluation principles. In all theories, the enumerations, encodings, searches, inverses, and auxiliary data structures appearing below have explicit bounds provable in the theory in which they are used.

Finally, our formalisation statements are intended to include the corresponding witnessing functions. Thus, when $\PV_1$ proves the existence of a good assignment in \Cref{sec:det-lll-pv,sec:det-mt-pv}, the assignment is produced by an explicitly defined $\PV$-function ($\mathrm{FP}$). Likewise, the assignment in \Cref{sec:hh-vnc2} is produced by an $\FNCtwo$ function. For the Moser--Tardos formalisation in $\APC$, the general witnessing result above gives an algorithm in $\mathrm{FP}^{\mathsf{LossyCode}}$; our proof gives more, namely a many-one reduction to a single instance of $\mathsf{LossyCode}$ (\Cref{cor:lossycode}).

\subsection{LLL Framework}\label{subsec:lllframework}

We use the standard binary encodings of finite sequences, finite functions, rooted labelled trees, partial assignments, rational numbers, circuits, tables, and event logs. A rational is represented by a signed numerator and a positive denominator, and equality and order are decided by cross multiplication in $\PV_1$. The domain lists, event scopes, splitting trees, and all circuits occurring in an instance are explicitly encoded.

\paragraph{Padded instances.} Some of our constructions run for a number of steps that depends on numerical parameters of the instance, and not only on its bit-length. In particular, the Moser--Tardos analysis~\cite{MT10} bounds the expected total number of resamplings by
\[
S:=\sum_{A\in\mathcal A}\frac{x_A}{1-x_A},
\]
which may be exponential in the bit-length of the numbers $x_A$. We therefore use a padded encoding of LLL instances: the input contains, in unary (or, equivalently, is padded by), an upper bound on the parameter that controls the corresponding construction, namely $S$ in \Cref{sec:apc-proof,sec:apc2-moser-tardos} and the integer $M$ of \eqref{eq:choice-M} in \Cref{sec:det-lll-pv}. With this convention, all tables, bounded searches, and loops whose lengths are defined from these parameters have polynomial length and are $\PV$-computable. The convention is natural from the algorithmic point of view, since the running-time bounds of resampling-based LLL algorithms are expressed in terms of these parameters. It holds automatically when the numbers $1/x'_A$ and $1/(1-x_A)$ (defined below) are polynomially bounded, as for the $k$-CNF instances of \Cref{sec:kcnf}. Unless stated otherwise, ``encoded LLL instance'' below always refers to this padded representation.

\begin{definition}[Variables and distributions]
An LLL instance contains variables $\Pvars=\{P_1,\ldots,P_n\}$.  The domain of $P_i$ is $D_i=\{0,\ldots,d_i-1\}$ and its distribution is given by the $\PV$-functions $\mu_i: D_i\to \Q^{\geq 0}$ satisfying
\[
\sum_{a<d_i}\mu_i(a)=1.
\]
The list of all domains is explicit and polynomially bounded.
\end{definition}

\begin{definition}[Bad events and dependency]
The LLL instance contains bad events $\A=\{A_1,\ldots,A_m\}$.  Each
$A\in\A$ has a (non-empty) scope $\vbl(A)\subseteq\{P_1,\ldots,P_n\}$ and an
indicator predicate $\Bad_A$, which is a $\PV$-function that takes as input an assignment to the variables in the scope and decides whether the event happens. An assignment to $\Pvars$ is \textbf{good} if $\Bad_A=0$ for all $A\in \A$.

Two events are \emph{dependent}, written
\[
 A\sim B\quad\Longleftrightarrow\quad \vbl(A)\cap\vbl(B)\ne\emptyset,
\]
if their scopes intersect. We write $\Gamma(A)=\{B:B\sim A,\;  A\ne B\}$, and set
$\GammaP(A)=\Gamma(A)\cup\{A\}$.
\end{definition}

A \emph{partial assignment} is a function $\rho$ with
$\domn(\rho)\subseteq\Pvars$ such that $\rho(P_i)\in D_i$ whenever
$P_i\in\domn(\rho)$. If $P_i\notin\domn(\rho)$, we write
$\rho\cup\{P_i=a\}$ for the extension of $\rho$ assigning the value $a$ to
$P_i$.

\begin{definition}[Conditional-probability circuit]\label{def:cp}
For every $A\in\A$ and every partial assignment $\rho$ with
$\domn(\rho)\subseteq\vbl(A)$, the instance supplies a single uniformly represented polynomial-size circuit family
$\CP(A,\rho)$ satisfying the following identities.
\begin{enumerate}
  \item If $\rho$ assigns all variables in $\vbl(A)$, then
  \[
  \CP(A,\rho)=
  \begin{cases}
  1,&\Bad_A(\rho)=1,\\
  0,&\text{otherwise.}
  \end{cases}
  \]
  \item For every unset variable $P_i\in\vbl(A)\setminus\domn(\rho)$,
  \[
  \CP(A,\rho)=
  \sum_{a<d_i}\mu_i(a)\CP\bigl(A,\rho\cup\{P_i=a\}\bigr).
  \]
\end{enumerate}
\end{definition}

The circuit $\CP(A,\rho)$ represents the probability that $A$ occurs when the
variables in $\domn(\rho)$ are fixed according to $\rho$ and the remaining variables of $\vbl(A)$ are sampled independently from their distributions. In particular,
$\CP(A,\emptyset)$ represents the unconditional probability $\Pr[A]$. Since the second identity is required for every unset variable, the value does not depend on the order in which the variables are exposed. By bounded induction on the number of unset variables, the two identities imply
\[
0\leq \CP(A,\rho)\leq 1.
\]

We include these circuits in the instance because the probability of an event cannot, in general, be computed feasibly from $\Bad_A$ alone: the defining sum ranges over all assignments to $\vbl(A)$, of which there may be exponentially many. The two identities are exactly what the method of conditional expectations needs. When the scopes are small, or the events have a simple form, the circuits are easy to give explicitly. For instance, for clause-falsification events of a CNF, $\CP(A,\rho)$ is $0$ if $\rho$ already satisfies the clause and $2^{-t}$ otherwise, where $t$ is the number of unset variables of the clause (\Cref{sec:kcnf}).

\begin{definition}[Certificate, LLL condition and slack]
\label{defn:slack_LLL}
A \emph{certificate} for an LLL instance is a family of rational numbers
$(x_A)_{A\in\A}$ with $0<x_A<1$. For every $A\in\A$, let
\[
x'_A\coloneqq x_A\prod_{B\in\Gamma(A)}(1-x_B).
\]
The instance satisfies the \emph{LLL condition} if
\[
\CP(A,\emptyset)\leq x'_A
\qquad(A\in\A).
\]
For a fixed integer $r\geq 1$, it satisfies the \emph{slack condition with parameter $r$} if
\begin{equation}\label{eqn:slack_LLL}
\CP(A,\emptyset)^r\leq (x'_A)^{r+1}
\qquad(A\in\A).
\end{equation}
\end{definition}

The slack condition is a slightly stronger version of the LLL condition. It is equivalent to $\Pr[A]\leq (x'_A)^{1+1/r}$, which is the $\epsilon$-slack of~\cite{CGH13} with $\epsilon = 1/r$. Stating it with integer exponents keeps it a comparison between rationals.

\section{\texorpdfstring{Lovász Local Lemma with slack in $\PVO$}{PV1}}
\label{sec:det-lll-pv}
This section proves the following theorem, the main result of the section.

\begin{theorem}\label{thm: LLL in PV}
Let $r\geq 1$ be a fixed standard integer. $\PVO$ proves that every encoded LLL instance
$\Bigl(\Pvars, \A, \{\mu_i\}_{P_i\in\Pvars}, \{\Bad_A\}_{A\in \A}, \CP\Bigr)$
with a certificate $(x_A)_{A\in\A}$ satisfying the slack condition~\eqref{eqn:slack_LLL} has a good assignment:
\[
\PVO \vdash \exists \Tilde{\rho}\,\bigl(\domn(\Tilde{\rho})=\Pvars\ \wedge\ \forall A\in \A\ \Bad_A(\Tilde{\rho})=0\bigr).
\]
Moreover, a good assignment is computed from the instance by a $\PV$-function.
\end{theorem}

\paragraph{Proof overview.}
Our proof follows the derandomisation of Chandrasekaran, Goyal and Haeupler~\cite{CGH13}. The assignment is computed in two steps:
\begin{enumerate}
\item Algorithm~$\MT$ (\Cref{alg:mt}) is the Moser--Tardos resampling algorithm in which the random values are not sampled, but read from a \emph{sampling table} $T$ fixed in advance.
\item A good table $T^*$, on which the run of $\MT$ provably succeeds, is constructed deterministically by the method of conditional expectations.
\end{enumerate}
In the randomised analysis of Moser and Tardos, every resampling is explained by a \emph{witness tree} that records the earlier resamplings which influenced it. A fixed tree is consistent with a random table with probability at most the product of the probabilities of its labels, and a union bound over all trees, controlled by a Galton--Watson branching process, bounds the expected running time. This union bound ranges over exponentially many trees. Under the slack condition, \cite{CGH13} work instead with \emph{partial witness trees}, whose root stands for a subset of the variables of an event, and observe that only polynomially many of them, the \emph{forbidden} trees, whose weight lies in a window $[\theta^2,\theta]$, have to be avoided. The proof is organised as follows.
\begin{itemize}
\item \Cref{subsec:mt-alg} presents \Cref{alg:mt} and its event log.
\item \Cref{subsec:pwt} defines partial witness trees, their weights, the parameters $M,\theta,K$, and heavy and forbidden trees.
\item \Cref{subsec:weights} proves the mass bound (\Cref{lem:partial-witness-mass}): distinct proper partial witness trees have total weight at most $M/2$. This is our finite replacement for the branching-process argument.
\item \Cref{subsec:enum} uses the mass bound to list all forbidden trees explicitly, by a $\PV$-function.
\item \Cref{subsec:extract} extracts partial witness trees from a run of \Cref{alg:mt} and shows that they pass a \emph{table check}.
\item \Cref{subsec:good-table} constructs the good table $T^*$, which no forbidden tree passes. This is where the slack condition is used.
\item \Cref{subsec:range} proves the range lemma: if a partial witness tree of weight at most $\theta$ occurs in a run, then so does a forbidden one.
\item \Cref{subsec:proof-main} combines these steps: a run on $T^*$ cannot be long, and therefore returns a good assignment.
\end{itemize}

\subsection{The resampling algorithm and its event log}\label{subsec:mt-alg}

We fix the total order $\prec_{\A}$ on $\A$ given by the indexing, $A_1\prec_{\A}A_2\prec_{\A}\cdots\prec_{\A}A_m$.

\begin{definition}[Sampling table]
For an integer $H\geq0$, a \emph{sampling table} of height $H$ is a
matrix
\[
T=(T(i,j))_{i\in[n],\,0\leq j\leq H}
\]
such that $T(i,j)\in D_i$ for every $i\in[n]$ and $0\leq j\leq H$.
\end{definition}

The randomised Moser--Tardos algorithm samples all variables independently and, as long as some bad event holds, selects one such event and resamples its variables with fresh independent values. As in the analysis of~\cite{MT10}, we fix all random values in advance: row $i$ of a sampling table lists the successive values of $P_i$, namely its initial value $T(i,0)$ and the value $T(i,j)$ it receives at its $j$-th resampling. Algorithm~$\MT$ runs the Moser--Tardos algorithm with randomness read from $T$. It keeps a pointer $t_i$ that counts how often $P_i$ has been resampled, so that the current value of $P_i$ is $T(i,t_i)$. Since it always selects the $\prec_\A$-first bad event, the run is determined by $T$, and when the entries of $T$ are sampled independently from the distributions $\mu_i$, it behaves exactly as the randomised algorithm. The table height $H$ and the resampling bound $R$ make the run a polynomial-time computation: it stops with the failure symbol $\bot$ if it would need more than $H$ resampled values for some variable, or after $R$ steps. \Cref{alg:mt} is clearly a $\PV$-function.

\begin{algorithm}[H]
\caption{Algorithm-$\MT$}
\label{alg:mt}
\KwIn{An LLL instance $(\mathcal P,\mathcal A)$, a sampling table $T$ of height $H$, and a resampling bound $R$}
\KwOut{A good assignment $\rho$, or the failure symbol $\bot$}

Set $t_i\gets 0$ and $\rho(P_i)\gets T(i,0)$ for every $i\in[n]$\;

\For{$s\gets 1$ \KwTo $R$}{
    \If{$\Bad_A(\rho)=0$ for all $A\in\mathcal A$}{
        \Return{$\rho$}\nllabel{alg:mt:good}\;
    }
    $C(s)\gets$ the $\prec_{\mathcal A}$-first event $A\in\A$ with $\Bad_A(\rho)=1$\nllabel{alg:mt:select} \tcp*{the $s$-th log entry}
    \If{$t_i=H$ for some $P_i\in\vbl(C(s))$}{
        \Return{$\bot$}\nllabel{alg:mt:exhaust} \tcp*{table exhausted}
    }
    \For{each $P_i\in\vbl(C(s))$}{
        $t_i\gets t_i+1$; \quad $\rho(P_i)\gets T(i,t_i)$\;
    }
}
\Return{$\bot$} \tcp*{resampling bound reached}
\end{algorithm}

The \emph{event log} of a run is the sequence $C(1), C(2),\ldots,C(L)$ of the events selected in line~\ref{alg:mt:select}, so that $L\leq R$ and $C(s)$ is the event selected at step $s$. Every log entry is resampled, except the last one when the run stops at line~\ref{alg:mt:exhaust}. The following invariant connects the pointers with the event log.

\begin{lemma}[Pointer invariant]\label{lem:pointer-invariant}
$\PVO$ proves the following. Consider a run of \Cref{alg:mt} on a table $T$, with event log $C(1),\ldots,C(L)$, and let $s\leq L$. At the beginning of step $s$, for every $i\in[n]$,
\[
t_i=\#\{s'<s:P_i\in\vbl(C(s'))\}
\qquad\text{and}\qquad
\rho(P_i)=T(i,t_i),
\]
and $\Bad_{C(s)}(\rho)=1$ for the current assignment $\rho$.
\end{lemma}

\begin{proof}
By bounded induction on $s$. At the beginning of step $1$ all pointers are $0$ and $\rho(P_i)=T(i,0)$. Step $s'<L$ ends with the last loop of \Cref{alg:mt}, which increments exactly the pointers $t_i$ with $P_i\in\vbl(C(s'))$, by one, and sets each such $P_i$ to $T(i,t_i)$. The last statement holds by the choice of $C(s)$ in line~\ref{alg:mt:select}.
\end{proof}

\subsection{Partial witness trees and parameters}\label{subsec:pwt}

We now define the combinatorial objects of the analysis. Partial witness trees are due to~\cite{CGH13}. They generalise the witness trees of Moser and Tardos by letting the root stand for a subset $S$ of the variables of an event. The subsets are taken from a fixed binary splitting of each scope, which allows us to split a witness into two smaller ones in the range lemma (\Cref{subsec:range}).

\begin{definition}[Binary splitting]
For every $A\in\A$, we fix a full rooted binary tree $\Bsplit_A$ whose
nodes are labelled by pairs $(A,S)$ with
$\emptyset\neq S\subseteq\vbl(A)$. The root is labelled by
$(A,\vbl(A))$, and the leaves are labelled by $(A,\{P_i\})$ for
$P_i\in\vbl(A)$. If an internal node is labelled by $(A,S)$ and its
two children are labelled by $(A,S_0)$ and $(A,S_1)$, then
\[
S=S_0\mathbin{\dot\cup}S_1.
\]
\end{definition}
The event label $A$ distinguishes nodes arising from different splitting trees,
even when their subset labels coincide.
We also write $\Bsplit_A$ for the set of labels occurring in
this tree. In particular,
\[
|\Bsplit_A|=2|\vbl(A)|-1.
\]

\begin{definition}[Partial witness tree]
A \emph{partial witness tree} $\tau$ is a finite rooted tree with the
following labels.
\begin{enumerate}
\item The root is labelled by $(A,S)$ for some $(A,S)\in\Bsplit_A$.
\item Every nonroot vertex $v$ is labelled by an event $[v]\in\A$.
\item If $v$ is a child of the root, then
$\vbl([v])\cap S\neq\emptyset$.
\item If $v$ is a child of a nonroot vertex $u$, then $[v]\in\GammaP([u])$.
\end{enumerate}
We write $V(\tau)$ for the vertex set of $\tau$ and $\barV(\tau)$ for its set of nonroot vertices. The tree is
\emph{proper} if siblings have distinct event labels. It is
\emph{admissible} if it is proper and
\[
  \vbl([u])\cap\vbl([v])=\emptyset
\]
for all distinct $u,v\in\barV(\tau)$ at the same depth.
\end{definition}
Partial witness trees are represented canonically: the
children of every vertex are listed from left to right according to
$\prec_{\mathcal A}$.

A \emph{full witness tree rooted at $A$} is a partial witness tree whose root is labelled by $(A,\vbl(A))$. In this case we label the root simply by $A$, and write $[v]=A$ for its root $v$. Full witness trees are the witness trees of Moser and Tardos, and they are used again in the later sections.
The weights of a partial witness tree $\tau$ and of a full witness tree $\sigma$ are
\begin{align*}
X(\tau)&\coloneqq \prod_{v\in\barV(\tau)}x'_{[v]}, &
Y(\sigma)&\coloneqq\prod_{v\in V(\sigma)}x'_{[v]}.
\end{align*}
Notice that $Y(\sigma)$ includes the factor $x'_A$ of the root label, while $X(\tau)$ ignores the root. An empty product is equal to $1$.

\paragraph{Parameters.}
Throughout this section, $r$ is the fixed slack parameter. Let $M$ be the least integer such that
\begin{equation}\label{eq:choice-M}
M\geq\max_{A\in\A}\frac{1}{x'_A}
\qquad\text{and}\qquad
M\geq
2\sum_{A\in\A}
\frac{|\Bsplit_A|}{x'_A}
\frac{x_A}{1-x_A}.
\end{equation}
Let $\ell$ be the binary length of $M$, so that $M<2^\ell$, and set
\[
\theta:=M^{-r},
\qquad
K:=2r\ell\,\lceil M/2\rceil,
\qquad
H:=K.
\]
The integer $M$ bounds the total weight of partial witness trees (\Cref{lem:partial-witness-mass}), $\theta$ is the weight threshold of the argument, $K$ bounds the size of heavy trees (see~\eqref{eq:K-bound} below), and $H$ is the height of the table we construct.

\paragraph{Feasibility of the parameters.}
The numbers $x'_A$ and the right-hand sides of~\eqref{eq:choice-M} are rationals computed exactly from the certificate, and $M$ is the larger of the ceilings of these two rationals. Hence $M$, $\theta$ and $K$ are computed from the instance by $\PV$-functions. By the padding convention, $M$ is at most the length of the instance, and since $r$ is fixed and $\ell\leq M$, also $K\leq 2rM^2$ is polynomially bounded. Moreover, $\PVO$ proves that
\begin{equation}\label{eq:K-bound}
\prod_{j<k}x'_{B_j}<\theta^2
\qquad\text{for every } k\geq K \text{ and all events } B_0,\ldots,B_{k-1}\in\A.
\end{equation}
Indeed, since $|\Bsplit_A|\geq1$ and $x'_A\leq x_A$, the choice of $M$ gives $M\geq 2/(1-x_A)>2$, hence $x'_A\leq x_A\leq 1-2/M$ for every $A$. Let $g:=\lceil M/2\rceil\geq2$, so that every $x'_B$ is at most $1-1/g$. Then $(1-1/g)^g\leq 1/2$, by Bernoulli's inequality $(1+y)^g\geq 1+gy$ (for $y\geq -1$, proved in $\PVO$ by bounded induction on the exponent) with $y=1/(g-1)$, which gives $(g/(g-1))^g\geq 2$. Splitting the first $K=2r\ell g$ factors of the product in~\eqref{eq:K-bound} into $2r\ell$ blocks of $g$ factors each, and using that the remaining factors are at most $1$, \Cref{lem:finite-rational-algebra} gives
\[
\prod_{j<k}x'_{B_j}\leq 2^{-2r\ell}<M^{-2r}=\theta^2,
\]
where the strict inequality holds because $M<2^\ell$.

\begin{definition}[Heavy and forbidden witnesses]
An admissible partial witness tree $\tau$ is \emph{heavy} if
$X(\tau)\geq\theta^2$, and \emph{forbidden} if
$\theta^2\leq X(\tau)\leq\theta$.
\end{definition}
By~\eqref{eq:K-bound}, every heavy partial witness tree has fewer than $K$ nonroot vertices.

Heavy trees are the trees explored by the enumeration of \Cref{subsec:enum}, and forbidden trees are the trees that the good table must avoid. The window $[\theta^2,\theta]$ serves three purposes.
\begin{enumerate}
\item Every forbidden tree is heavy, so by the mass bound there are only polynomially many forbidden trees, and they can be listed explicitly (\Cref{subsec:enum}).
\item The upper end $\theta$ is small: by the slack condition, a forbidden tree passes the table check of a random table with probability at most $X(\tau)/M$, so that a table avoiding all forbidden trees can be found (\Cref{subsec:good-table}).
\item The window is wide: since $x'_B\geq\theta$ for all $B$, the range lemma turns every occurring tree of weight at most $\theta$ into an occurring forbidden tree (\Cref{subsec:range}).
\end{enumerate}

\subsection{Bounds on the weights of trees}\label{subsec:weights}

The goal of this subsection is the mass bound of \Cref{lem:partial-witness-mass}: any list of pairwise distinct proper partial witness trees has total weight at most $M/2$. It is the only result of this subsection used later in this section (in \Cref{lem:enum-poly,lem:table-potential}), and it is a finite, $\PVO$-provable replacement for the branching-process bound of~\cite{MT10}. We prove it in three steps.
\begin{enumerate}
\item We encode a proper full witness tree $\sigma$ rooted at $A$ by its \emph{cylinder} $\rho_\sigma$, a finite record of which possible children are present and which are absent. Its weight is $\frac{1-x_A}{x_A}Y(\sigma)$ (\Cref{lem:cylinder-weight}).
\item Pairwise incompatible records have total weight at most $1$ (\Cref{lem:finite-kraft}). Distinct trees have incompatible cylinders, which gives $\sum Y(\sigma)\leq\frac{x_A}{1-x_A}$ (\Cref{lem:full-witness-mass}).
\item Partial witness trees are reduced to full ones by relabelling the root (\Cref{lem:partial-witness-mass}).
\end{enumerate}

In a proper tree, siblings have distinct labels, so a vertex is determined by the sequence of labels on the path leading to it. This allows us to name the possible children of a vertex independently of the tree.

\begin{definition}[Branch coordinates and structural signatures]
Let $\sigma$ be a proper full witness tree. The \emph{address} $\alpha(v)$ of a vertex $v$ is the sequence of event labels of the nonroot vertices on the path from the root to $v$; the root has the empty address. Distinct vertices have distinct addresses.
A \emph{branch coordinate} is a triple $e=(\alpha,C,B)$, where $\alpha$ is a finite sequence of events, $C\in\A$, and $B\in\GammaP(C)$. It stands for the binary question whether the vertex with address $\alpha$, labelled $C$, has a child labelled $B$. Its weights are
\[
w_e(1)=x_B,
\qquad
w_e(0)=1-x_B,
\]
so $w_e$ is the distribution of a coin deciding whether this child is present. Branch coordinates are finite objects, encoded as natural numbers; the map $(e,b)\mapsto w_e(b)$ is a $\PV$-function.

A \emph{structural signature} is a finite list
$\eta=\langle (e_1,b_1),\ldots,(e_k,b_k)\rangle$ of pairwise distinct branch coordinates $e_j$ with bits $b_j\in\{0,1\}$. We identify $\eta$ with the partial function $e_j\mapsto b_j$, with domain $\domn(\eta)=\{e_1,\ldots,e_k\}$; the value $1$ means that the corresponding child is present, and $0$ that it is absent. Its weight is the product
\[
\operatorname{wt}(\eta)
=\prod_{j=1}^{k}w_{e_j}(b_j)
\]
over this explicit list, with the empty product equal to $1$. Two structural signatures are
\emph{incompatible} if they assign different values to some branch coordinate in both of their domains.
\end{definition}

Thus a signature is an ordinary finite object of explicit length, and its domain, its values, its weight and the incompatibility relation are computed by $\PV$-functions. A signature is not tied to a particular tree; trees give rise to particular signatures, as follows.

\begin{definition}[Cylinder]\label{def:cylinder}
The \emph{cylinder} of a proper full witness tree $\sigma$ is the structural signature $\rho_\sigma$ with domain
\[
\domn(\rho_\sigma)=\bigl\{(\alpha(v),[v],B): v\in V(\sigma),\ B\in\GammaP([v])\bigr\},
\]
listed in canonical order, and values
\[
\rho_\sigma(\alpha(v),[v],B)=1 \ \Longleftrightarrow\
v \text{ has a child labelled by }B.
\]
\end{definition}
These coordinates are pairwise distinct, because distinct vertices have distinct addresses. Every child $u$ of $v$ satisfies $[u]\in\GammaP([v])$ (for a child of the root because $\vbl([u])\cap\vbl(A)\neq\emptyset$), so the cylinder records the complete set of children of every vertex. Hence $\sigma$ can be reconstructed from $\rho_\sigma$, and $\rho_\sigma$ is computed from $\sigma$ by a $\PV$-function. The weight $\operatorname{wt}(\rho_\sigma)$ is the probability that the branching process of~\cite{MT10}, in which a vertex labelled $C$ independently receives a child labelled $B$ with probability $x_B$ for each $B\in\GammaP(C)$, produces exactly $\sigma$. The next lemma computes it.

\begin{lemma}
\label{lem:cylinder-weight}
The following statement is provable in $\PVO$: for every $A\in\A$ and every
proper full witness tree $\sigma$ rooted at $A$,
\[
\operatorname{wt}(\rho_\sigma)
=
\frac{1-x_A}{x_A}Y(\sigma).
\]
\end{lemma}

\begin{proof}
We argue in $\PVO$. All products below range over explicit lists of polynomial length (the vertices of $\sigma$ and the lists $\GammaP([v])$), and each step only rearranges such products, as justified by \Cref{lem:finite-rational-algebra}.
Let $v_0$ be the root of $\sigma$, so that $[v_0]=A$, and write $\operatorname{ch}(v)$ for the set of children of $v$.

\emph{Factor of a vertex.} By properness, the coordinates of $v$ with value $1$ are exactly $(\alpha(v),[v],[u])$ for $u\in\operatorname{ch}(v)$, and they are pairwise distinct. Start from the product $\prod_{B\in\GammaP([v])}(1-x_B)$, in which all children are absent, and replace the factor $1-x_{[u]}$ by $x_{[u]}$ for every child $u$. This gives
\[
\operatorname{wt}(\rho_\sigma)
=
\prod_{v\in V(\sigma)}
\Biggl(
\prod_{B\in\GammaP([v])}(1-x_B)
\prod_{u\in\operatorname{ch}(v)}
\frac{x_{[u]}}{1-x_{[u]}}
\Biggr).
\]

\emph{Cancellation.} Since $\GammaP([v])=\Gamma([v])\mathbin{\dot\cup}\{[v]\}$, the first inner product equals $(1-x_{[v]})\prod_{B\in\Gamma([v])}(1-x_B)$. Every nonroot vertex is the child of exactly one vertex, so the pairs $(v,u)$ with $u\in\operatorname{ch}(v)$ correspond bijectively to the nonroot vertices $u$. Hence
\[
\operatorname{wt}(\rho_\sigma)
=
\underbrace{\prod_{v\in V(\sigma)}(1-x_{[v]})
\prod_{u\in V(\sigma)\setminus\{v_0\}}\frac{1}{1-x_{[u]}}}_{=\,1-x_A}
\cdot
\prod_{u\in V(\sigma)\setminus\{v_0\}}x_{[u]}
\cdot
\prod_{v\in V(\sigma)}\prod_{B\in\Gamma([v])}(1-x_B).
\]
In the underbraced part, every factor $1-x_{[u]}$ of a nonroot vertex cancels, and only the root factor $1-x_A$ remains.

\emph{Regrouping.} Multiplying and dividing by $x_A=x_{[v_0]}$, we obtain
\[
\operatorname{wt}(\rho_\sigma)
=
\frac{1-x_A}{x_A}
\prod_{v\in V(\sigma)}
\Biggl(
x_{[v]}
\prod_{B\in\Gamma([v])}(1-x_B)
\Biggr)
=
\frac{1-x_A}{x_A}
\prod_{v\in V(\sigma)}x'_{[v]}
=
\frac{1-x_A}{x_A}Y(\sigma).
\qedhere
\]
\end{proof}

The next proposition is the finite core of the branching-process argument. It is the analogue of Kraft's inequality for prefix-free codes.

\begin{proposition}[Finite Kraft inequality]\label{lem:finite-kraft}
$\PVO$ proves the following statement. Let $L$ be a finite list of pairwise incompatible structural signatures. Then
\[\operatorname{Wt}(L):=\sum_{\eta\in L}\operatorname{wt}(\eta)\leq 1.\]
\end{proposition}

\begin{proof}
We argue in $\PVO$. For a list $L$ of structural signatures, let $N(L):=\sum_{\eta\in L}|\domn(\eta)|$ be the total number of coordinate occurrences in $L$. The functions $\operatorname{Wt}$ and $N$ are $\PV$-functions, and ``the members of $L$ are pairwise incompatible'' is a $\PV$-predicate, since it only requires checking all pairs of members. We show that a pairwise incompatible list $L$ with $\operatorname{Wt}(L)>1$ can be transformed into another such list with smaller $N$. Iterating this leads to a list with $N=0$, which is impossible.

\emph{The splitting step.} Let $L$ be pairwise incompatible with $N(L)>0$, and let $e$ be the least branch coordinate (in the order of the encodings as natural numbers) occurring in some member of $L$. Partition $L$ into the sublists
\[
L_*:=\langle\eta\in L:e\notin\domn(\eta)\rangle,
\qquad
L_b:=\langle\eta\in L:\eta(e)=b\rangle\quad(b\in\{0,1\}).
\]
Let $L'_b$ be obtained from $L_b$ by deleting the pair $(e,b)$ from every
signature, and let $\widehat L_b$ be the concatenation of $L_*$ and $L'_b$. Thus $\widehat L_b$ describes the situation after the coin at $e$ has come up $b$: the signatures requiring the other outcome are discarded, and the coordinate $e$ is no longer needed.

\begin{claim}\label{eq:kraft-recursion}
$\operatorname{Wt}(L)=
w_e(0)\operatorname{Wt}(\widehat L_0) +
w_e(1)\operatorname{Wt}(\widehat L_1)$.
\end{claim}
\begin{proof}[Proof of the claim]
If $\eta\in L_b$ and $\eta'$ is $\eta$ with the pair $(e,b)$ deleted, then $\operatorname{wt}(\eta)=w_e(b)\operatorname{wt}(\eta')$, because the product defining $\operatorname{wt}(\eta)$ contains exactly one factor for $e$. Summing over $L_b$ gives $\operatorname{Wt}(L_b)=w_e(b)\operatorname{Wt}(L'_b)$. Moreover, $w_e(0)+w_e(1)=(1-x_B)+x_B=1$, where $B$ is the last entry of $e$, so $\operatorname{Wt}(L_*)=w_e(0)\operatorname{Wt}(L_*)+w_e(1)\operatorname{Wt}(L_*)$. Therefore
\begin{align*}
\operatorname{Wt}(L)
&=\operatorname{Wt}(L_*)+\operatorname{Wt}(L_0)+\operatorname{Wt}(L_1)\\
&=w_e(0)\bigl(\operatorname{Wt}(L_*)+\operatorname{Wt}(L'_0)\bigr)
 +w_e(1)\bigl(\operatorname{Wt}(L_*)+\operatorname{Wt}(L'_1)\bigr)\\
&=w_e(0)\operatorname{Wt}(\widehat L_0)+w_e(1)\operatorname{Wt}(\widehat L_1).
\qedhere
\end{align*}
\end{proof}

Consequently, if $\operatorname{Wt}(L)>1$, then $\operatorname{Wt}(\widehat L_b)>1$ for some $b\in\{0,1\}$: otherwise the claim gives $\operatorname{Wt}(L)\leq w_e(0)+w_e(1)=1$.

Next, the list $\widehat L_b$ is again pairwise incompatible. Two signatures inherited from $L_*$ are unchanged. Two signatures inherited from $L_b$ agree at $e$, so their incompatibility is witnessed by another coordinate, which is not deleted. A signature from $L_*$ does not contain $e$, so its incompatibility with a signature from $L_b$ is also witnessed by a coordinate different from $e$.

Finally, $N(\widehat L_b)\leq N(L)-1$. Indeed, $N(\widehat L_b)=N(L_*)+N(L_b)-|L_b|$, whereas $N(L)=N(L_*)+N(L_0)+N(L_1)$. If $L_b$ is nonempty, at least one coordinate occurrence is deleted. If $L_b$ is empty, then $L_{1-b}$ is nonempty, since $e$ occurs in some member of $L$, and its members, which have nonempty domains, are discarded.

\emph{The descent.} Define $\operatorname{Next}(L):=\widehat L_b$ for the least $b$ with $\operatorname{Wt}(\widehat L_b)>1$ if $N(L)>0$ and $\operatorname{Wt}(L)>1$, and $\operatorname{Next}(L):=L$ otherwise. Since $\operatorname{Next}(L)$ is obtained from $L$ by deletions, the iterates $L^{(0)}:=L$ and $L^{(s+1)}:=\operatorname{Next}(L^{(s)})$, for $s\leq N(L)$, are computed by a $\PV$-function. Now suppose, towards a contradiction, that $L$ is pairwise incompatible and $\operatorname{Wt}(L)>1$. By bounded induction on $s\leq N(L)$, using the three properties above, every $L^{(s)}$ is pairwise incompatible and satisfies
\[
\operatorname{Wt}(L^{(s)})>1
\qquad\text{and}\qquad
N(L^{(s)})\leq N(L)-s.
\]
(If $N(L^{(s)})=0$ for some $s<N(L)$, then $L^{(s+1)}=L^{(s)}$, and the bound still holds.) For $s=N(L)$ we get $N(L^{(s)})=0$, so every signature in $L^{(s)}$ is empty. Two empty signatures are compatible, so $L^{(s)}$ has at most one member, and $\operatorname{Wt}(L^{(s)})\leq1$. This is a contradiction.
\end{proof}

\begin{proposition}
\label{lem:full-witness-mass}
$\PVO$ proves the following statement. Let $A\in\A$, and let $L_A$ be a finite list of pairwise distinct proper full witness trees rooted at $A$. Then
\[
\sum_{\sigma\in L_A}Y(\sigma)
\leq
\frac{x_A}{1-x_A}.
\]
\end{proposition}

\begin{proof}
We argue in $\PVO$. First we show that the cylinders $\rho_\sigma$, $\sigma\in L_A$, are pairwise incompatible. Fix distinct $\sigma_1,\sigma_2\in L_A$. A proper full witness tree rooted at $A$ is determined by its set of addresses, since the label of a nonroot vertex is the last entry of its address. As $\sigma_1\neq\sigma_2$, some address occurs in one of the two trees but not in the other; let $\alpha'$ be a shortest such address, say a vertex of $\sigma_1$. It is nonempty, because both trees have the root address. Let $\alpha$ be $\alpha'$ without its last entry $B$. By the minimality of $\alpha'$, the address $\alpha$ occurs in both trees, and its vertices carry the same label $C$ (the last entry of $\alpha$, or $A$ if $\alpha$ is empty). In $\sigma_1$ this vertex has a child labelled $B$, so $B\in\GammaP(C)$; in $\sigma_2$ it has no such child. Thus the branch coordinate $e=(\alpha,C,B)$ lies in both domains, with $\rho_{\sigma_1}(e)=1$ and $\rho_{\sigma_2}(e)=0$.

By \Cref{lem:finite-kraft} and \Cref{lem:cylinder-weight},
\[
\frac{1-x_A}{x_A}
\sum_{\sigma\in L_A}Y(\sigma)
=
\sum_{\sigma\in L_A}\operatorname{wt}(\rho_{\sigma})
\leq 1.
\]
Since $0<x_A<1$, multiplying by $x_A/(1-x_A)$ gives the claim.
\end{proof}

We now come to the main result of this subsection.

\begin{proposition}[Mass bound]
\label{lem:partial-witness-mass}
$\PVO$ proves the following statement. Let $\boldsymbol{\tau}$ be a finite list of pairwise distinct proper partial witness trees. Then
\[
\sum_{\tau\in\boldsymbol{\tau}}X(\tau)
\leq
\sum_{A\in\A}
\frac{|\Bsplit_A|}{x'_A}\frac{x_A}{1-x_A}
\leq
\frac{M}{2}.
\]
\end{proposition}

\begin{proof}
We argue in $\PVO$. Fix $A\in\A$ and a label $(A,S)\in\Bsplit_A$, and let $\boldsymbol{\tau}_{A,S}$ be the sublist of the trees in $\boldsymbol{\tau}$ whose root is labelled by $(A,S)$.

\emph{Relabelling the root.} For $\tau\in\boldsymbol{\tau}_{A,S}$, let $\sigma_\tau$ be the tree obtained by replacing the root label $(A,S)$ by $A$, leaving the rest of the tree unchanged. Then $\sigma_\tau$ is a proper full witness tree rooted at $A$: every child $v$ of the root satisfies $\vbl([v])\cap\vbl(A)\supseteq\vbl([v])\cap S\neq\emptyset$, and the other conditions and properness are not affected. The map $\tau\mapsto\sigma_\tau$ is injective on $\boldsymbol{\tau}_{A,S}$, since $\tau$ is recovered by restoring the root label $(A,S)$. Hence the trees $\sigma_\tau$, for $\tau\in\boldsymbol{\tau}_{A,S}$, are pairwise distinct.

\emph{Comparing the weights.} The vertex set of $\sigma_\tau$ consists of the root, with label $A$, and the nonroot vertices of $\tau$, with unchanged labels. Hence
\[
Y(\sigma_\tau)=x'_A\prod_{v\in\barV(\tau)}x'_{[v]}=x'_A X(\tau).
\]
By \Cref{lem:full-witness-mass},
\[
x'_A
\sum_{\tau\in\boldsymbol{\tau}_{A,S}}X(\tau)
=
\sum_{\tau\in\boldsymbol{\tau}_{A,S}}Y(\sigma_\tau)
\leq
\frac{x_A}{1-x_A},
\qquad\text{so}\qquad
\sum_{\tau\in\boldsymbol{\tau}_{A,S}}X(\tau)
\leq
\frac{1}{x'_A}\frac{x_A}{1-x_A}.
\]

\emph{Summing over root labels.} The sublists $\boldsymbol{\tau}_{A,S}$ partition
$\boldsymbol{\tau}$. Summing the last inequality over all $A\in\A$ and the $|\Bsplit_A|$ labels $(A,S)\in\Bsplit_A$ gives the first inequality of the proposition. The second inequality is the choice of $M$ in~\eqref{eq:choice-M}.
\end{proof}

\subsection{Enumeration of heavy witnesses}\label{subsec:enum}

In this subsection, we construct an explicit list $\mathcal{F}$ of all forbidden partial witness trees, of polynomial length. It is computed by the deterministic algorithm \texttt{EnumHeavy} (\Cref{alg:enum_bounded}), which is a $\PV$-function. The algorithm performs a breadth-first enumeration by the number of
nonroot vertices. Starting with all root-only trees, it tries every
one-leaf extension and keeps exactly the extensions that are new,
admissible, and heavy. By~\eqref{eq:K-bound}, every heavy tree has fewer than $K$
nonroot vertices, so $K-1$ rounds suffice.

\begin{algorithm}[H]
\caption{Algorithm-\texttt{EnumHeavy}}
\label{alg:enum_bounded}
\KwIn{An LLL instance $(\mathcal P,\mathcal A)$ and parameters
$\theta,K$}
\KwOut{The list $\mathcal F$ of forbidden partial witness trees}

$W_0\gets$ the canonical list of all root-only trees labelled by
$(A,S)$, where $A\in\mathcal A$ and $(A,S)\in\Bsplit_A$\;

$\mathcal H\gets W_0$\;

\For{$k\gets 0$ \KwTo $K-2$}{
    \tcp{$W_k$ contains the trees with exactly $k$ nonroot vertices.}
    $W_{k+1}\gets\emptyset$\;

    \For{each $\tau\in W_k$, $v\in V(\tau)$, and
    $B\in\mathcal A$}{
        Let $\tau'$ be obtained from $\tau$ by attaching to $v$ a new
        leaf labelled by $B$\;

        \If{$\tau'$ is an admissible partial witness tree,
        $X(\tau')\geq\theta^2$, and $\tau'\notin\mathcal H$}{
            Append $\tau'$ to $W_{k+1}$ and to $\mathcal H$\;
        }
    }
}

$\mathcal F\gets
\{\tau\in\mathcal H:X(\tau)\leq\theta\}$\;

\Return{$\mathcal F$}\;
\end{algorithm}

We now show that the list $\mathcal{F}$ computed by \Cref{alg:enum_bounded} has polynomial length and contains all forbidden partial witness trees.

\begin{lemma}
\label{lem:enum-poly}
For a fixed slack parameter $r\geq 1$, \Cref{alg:enum_bounded} is a $\PV$-function.
Moreover, $\PVO$ proves that at every stage of the algorithm,
\[
|\mathcal H|
\leq
\left\lfloor\frac{M^{2r+1}}{2}\right\rfloor.
\]
In particular, $\PVO$ proves that the output list $\mathcal F$ has polynomial length.
\end{lemma}

\begin{proof}
Every root-only partial witness tree is admissible and has weight $X(\tau)=1\geq\theta^2$.
\Cref{alg:enum_bounded} inserts into $\mathcal H$ only admissible heavy trees, and the test
$\tau'\notin\mathcal H$ ensures that the members of $\mathcal H$ are
pairwise distinct. Admissible trees are proper, so applying \Cref{lem:partial-witness-mass} to the list $\mathcal H$ at any stage of the algorithm gives
\[
|\mathcal H|\theta^2
\leq
\sum_{\tau\in\mathcal H}X(\tau)
\leq
\frac{M}{2},
\]
as every $\tau\in\mathcal H$ satisfies
$X(\tau)\geq\theta^2$.
Using $\theta=M^{-r}$, we obtain
\[
|\mathcal H|
\leq
\frac{M}{2\theta^2}
=
\frac{M^{2r+1}}{2}.
\]
It remains to bound the running time of \Cref{alg:enum_bounded}. Each stored tree has fewer than
$K$ nonroot vertices and hence at most $K$ vertices in total. For every
stored tree, the algorithm considers at most $K$ choices of a vertex
$v$ and $m$ choices of an event $B$, and each test takes polynomial time. Thus the number of attempted
extensions is at most $O(M^{2r+1}Km)$.
Since $r$ is fixed and $M$ and $K$ are polynomially bounded (\Cref{subsec:pwt}), the enumeration runs in
polynomial time. Hence \Cref{alg:enum_bounded} defines a
$\PV$-function, and its output $\mathcal F\subseteq\mathcal H$ has
polynomial length.
\end{proof}

\begin{lemma}
\label{lem:enum-complete}
The following statement is provable in $\PVO$.
Every forbidden partial witness tree belongs to the output
list $\mathcal F$ of \Cref{alg:enum_bounded}.
\end{lemma}

\begin{proof}
Let $\tau$ be a forbidden partial witness tree. It is heavy, so by~\eqref{eq:K-bound} it has fewer than $K$ nonroot vertices.

Choose a leaf $v'$ of $\tau$ and let $\tau^{-}$ be the tree
obtained by deleting it. Deleting a leaf preserves admissibility, and
\[
X(\tau^{-})
=
\frac{X(\tau)}{x'_{[v']}}
>
X(\tau)
\geq
\theta^2.
\]
Therefore, $\tau^{-}$ is again heavy. Repeating this operation produces a sequence
of heavy admissible partial witness trees, beginning with the root of $\tau$ and ending with $\tau$, in which every tree is
obtained from the preceding one by adding a new leaf.

We now use bounded induction along this sequence. The root of $\tau$ belongs to $W_0$. Suppose that the prefix of $\tau$ with $k$ nonroot vertices belongs to $\mathcal H$, and hence to $W_k$.
During round $k$, the algorithm considers the one-leaf extension that
produces the next prefix. Since the next prefix is an admissible heavy partial witness tree, it is either appended to $W_{k+1}$ or is already
present in $\mathcal H$.
It follows that $\tau$ is eventually inserted into $\mathcal H$. Finally,
since $X(\tau)\leq\theta$, it is kept in the output list
$\mathcal F$.
\end{proof}

\subsection{Extracting partial witnesses from a run}\label{subsec:extract}

Throughout this subsection, we fix a run of \Cref{alg:mt} on a sampling table $T$, with event log $C(1),\ldots,C(L)$.
In the analysis of Moser and Tardos, the resampling at step $t$ is explained by a witness tree. Scanning the log backwards from $t$, one collects every earlier resampling that could have influenced the variables of $C(t)$, directly or through a chain of overlapping events, and attaches each collected event below the deepest previously collected event that it overlaps. A partial witness tree restricts this to the history of a subset $S$ of the variables of $C(t)$. The construction is given in \Cref{alg:extract-witness}.

Fix a step $t\leq L$ and a label $(C(t),S)\in\Bsplit_{C(t)}$. The partial witness tree $W(t,S)$ is constructed by
scanning the entries of $C$ in descending order. For each nonroot vertex $v$ of $W(t,S)$, let $s(v)<t$ denote the log position at which $v$ was created, so that $[v]=C(s(v))$.

\begin{algorithm}[H]
\caption{Algorithm-\texttt{ExtractWitness}}
\label{alg:extract-witness}
\KwIn{Event log $C(1),\ldots,C(L)$, an index $t\leq L$, and
$(C(t),S)\in\Bsplit_{C(t)}$}
\KwOut{The partial witness tree $W(t,S)$}

Initialize $W$ with a single root labelled by $(C(t),S)$\;

\For{$s\gets t-1$ \KwTo $1$}{
    Set $U\gets
    \{v\in\barV(W):
      \vbl(C(s))\cap\vbl([v])\neq\emptyset\}$\;

    \uIf{$U\neq\emptyset$}{
        Choose $v\in U$ of maximum depth, breaking ties by the
        smallest log index $s(v)$\;
        Attach a new child $v'$ of $v$ labelled by $C(s)$, and set
        $s(v')\gets s$\;
    }
    \uElseIf{$\vbl(C(s))\cap S\neq\emptyset$}{
        Attach a new child $v'$ of the root labelled by $C(s)$, and set
        $s(v')\gets s$\;
    }
    \Else{
        \tcp{$C(s)$ is not selected, and $W$ is unchanged}
    }
}

\Return{$W(t,S)\gets W$}\;
\end{algorithm}

A partial witness tree \emph{occurs} in the event log $C$ if it equals $W(t,S)$ for some
$t\leq L$ and some $(C(t),S)\in\Bsplit_{C(t)}$.
\Cref{alg:extract-witness} is clearly a $\PV$-function. We write
\[
\StepSet(t,S)
:=
\{s(v):v\in\barV(W(t,S))\}
\]
for the set of log positions \emph{selected} by the scan. Each selected position creates exactly one vertex, so $s$ is a bijection between $\barV(W(t,S))$ and $\StepSet(t,S)$, and
\[
X(W(t,S))
=
\prod_{s\in\StepSet(t,S)}x'_{C(s)}.
\]
The following lemma describes the selected positions without reference to the tree.

\begin{lemma}[Selection rule]\label{lem:selection-rule}
$\PVO$ proves the following. Let $t\leq L$, let $(C(t),S)\in\Bsplit_{C(t)}$, and let $s<t$. Then:
\begin{enumerate}
\item $s\in\StepSet(t,S)$ if and only if $\vbl(C(s))\cap S\neq\emptyset$, or $C(s)\sim C(s')$ for some $s'\in\StepSet(t,S)$ with $s<s'<t$;
\item if $s\in\StepSet(t,S)$, the vertex created at $s$ is a child of the root if and only if $C(s)\not\sim C(s')$ for all $s'\in\StepSet(t,S)$ with $s<s'<t$.
\end{enumerate}
\end{lemma}

\begin{proof}
Vertices are only added, and the positions are processed in decreasing order. Hence, by bounded induction on the number of processed positions, the nonroot vertices present when the scan reaches $s$ are exactly the vertices created at the positions $s'\in\StepSet(t,S)$ with $s<s'<t$. Therefore $U\neq\emptyset$ if and only if $C(s)\sim C(s')$ for one of these positions. If $U\neq\emptyset$, then $s$ is selected and attached below a nonroot vertex. Otherwise, $s$ is selected if and only if $\vbl(C(s))\cap S\neq\emptyset$, and then it is attached to the root.
\end{proof}

\begin{lemma}
\label{lem:occurrence-admissible}
$\PVO$ proves the following statement. Let $\tau=W(t,S)$, and let $u,v\in\barV(\tau)$. If $\vbl([u])\cap\vbl([v])\neq\emptyset$ and $s(u)<s(v)$,
then $\depth(u)>\depth(v)$.
Consequently, every occurring partial witness tree is admissible.
\end{lemma}

\begin{proof}
We argue in $\PVO$. Since the event log is scanned in decreasing order and
$s(u)<s(v)$, the vertex $v$ is already present when the scan reaches
the entry $C(s(u))=[u]$. As $[u]$ and
$[v]$ share a variable, $v$ belongs to the candidate set $U$ at
this stage. The algorithm attaches $u$ below a vertex of maximum depth
in $U$, whose depth is therefore at least $\depth(v)$. It follows that $\depth(u)>\depth(v)$.

We now verify that $\tau$ is admissible. By construction, every child $w$ of the
root satisfies $\vbl([w])\cap S\neq\emptyset$, and every child $w$ of a nonroot vertex $p$ satisfies $\vbl([w])\cap\vbl([p])\neq\emptyset$, that is, $[w]\in\GammaP([p])$. Thus $\tau$ is a partial witness tree.
Suppose that two distinct nonroot vertices $a$ and $b$ at the same
depth shared a variable. After exchanging $a$ and
$b$ if necessary, $s(a)<s(b)$, and the first part of the lemma
gives $\depth(a)>\depth(b)$,
a contradiction. Hence distinct vertices at the same depth have
disjoint scopes. In particular, siblings cannot have the same event label (scopes are nonempty), so $\tau$
is proper, and therefore admissible.
\end{proof}

Next, we define the table check. It is a test, depending only on a tree $\tau$ and a table $T$, which every tree occurring in a run on $T$ passes. For every vertex $v$ and every variable $P_i$ of $[v]$, the tree predicts how often $P_i$ was resampled before $[v]$ was resampled, namely once for every deeper vertex containing $P_i$. Hence it predicts the table cell holding the value of $P_i$ at that moment.

\begin{definition}[Table check]
\label{def:check-cells}
Let $\tau$ be an admissible partial witness tree and let $T$ be a sampling table of height $H$. For every nonroot vertex
$v$ and every $P_i\in\vbl([v])$, define
\[
j_\tau(v,i)
:=
\#\{u\in\barV(\tau):
      \depth(u)>\depth(v),\
      P_i\in\vbl([u])\},
\qquad
\cell_\tau(v,i)
:=
\bigl(i,j_\tau(v,i)\bigr),
\]
where $\#$ is the length of the sublist of the (explicit) vertex list of $\tau$ selected by the condition. If all these cells lie in $T$, that is, $j_\tau(v,i)\leq H$, let $\rho^T_{\tau,v}$ be the assignment to $\vbl([v])$ given by
\[
\rho^T_{\tau,v}(P_i):=T(\cell_\tau(v,i))\qquad(P_i\in\vbl([v])).
\]
The tree $\tau$ \emph{passes the table check} for $T$, written $\Pass(\tau,T)$, if all these cells lie in $T$ and
\[
\Bad_{[v]}\bigl(\rho^T_{\tau,v}\bigr)=1\qquad\text{for every } v\in\barV(\tau).
\]
\end{definition}

\begin{lemma}[Distinct cells]\label{lem:cell-injective}
$\PVO$ proves the following. Let $\tau$ be an admissible partial witness tree. Then the map $(v,i)\mapsto\cell_\tau(v,i)$, defined on the pairs with $v\in\barV(\tau)$ and $P_i\in\vbl([v])$, is injective. Moreover, $j_\tau(v,i)\leq|\barV(\tau)|-1$.
\end{lemma}

\begin{proof}
Pairs with different variables give cells in different rows. Let $v\neq v'$ be nonroot vertices whose labels both contain $P_i$. By admissibility they lie at different depths, say $\depth(v)<\depth(v')$. Then $v'$ is counted in $j_\tau(v,i)$, and every vertex counted in $j_\tau(v',i)$ is deeper than $v'$, hence deeper than $v$, and is counted in $j_\tau(v,i)$ as well. So $j_\tau(v,i)\geq j_\tau(v',i)+1$, and the cells differ. The bound holds because $v$ itself is not counted in $j_\tau(v,i)$.
\end{proof}

\begin{lemma}\label{lem:occurrence-passes}
$\PVO$ proves the following statement. Let $\tau=W(t,S)$ occur in the event log of the fixed run on $T$. Then, for every
$v\in\barV(\tau)$ and every $P_i\in\vbl([v])$,
\[
j_\tau(v,i)
=
\#\{s'<s(v):P_i\in\vbl(C(s'))\}.
\]
Consequently, $\Pass(\tau,T)$ is true.
\end{lemma}

\begin{proof}
We argue in $\PVO$. Fix $v\in\barV(\tau)$ and
$P_i\in\vbl([v])$, and consider the sets
\[
D:=\{u\in\barV(\tau):
  \depth(u)>\depth(v),\
  P_i\in\vbl([u])\},
\qquad
E:=\{s'<s(v):P_i\in\vbl(C(s'))\}.
\]
We show that $u\mapsto s(u)$ is a bijection from $D$ onto $E$, so that $j_\tau(v,i)=|D|=|E|$.

\emph{The map sends $D$ into $E$.} Let $u\in D$. The events $[u]$ and $[v]$
both contain $P_i$. If we had $s(v)<s(u)$, then
\Cref{lem:occurrence-admissible}, applied with the roles of $u$ and $v$ exchanged, would give
$\depth(v)>\depth(u)$, contrary to $u\in D$. Hence $s(u)<s(v)$, and $P_i\in\vbl(C(s(u)))$ because $C(s(u))=[u]$.

\emph{The map is injective,} since distinct vertices are created at distinct log positions.

\emph{The map is onto $E$.} Let $s'\in E$. Then $C(s')\sim C(s(v))$, since both contain $P_i$, and $s(v)\in\StepSet(t,S)$ with $s'<s(v)<t$. By the selection rule (\Cref{lem:selection-rule}), $s'\in\StepSet(t,S)$, so $s'=s(u)$ for some vertex $u$. Since $[u]$ and $[v]$ share $P_i$ and $s(u)<s(v)$, \Cref{lem:occurrence-admissible} gives $\depth(u)>\depth(v)$, so $u\in D$.

\emph{The table check.} By the pointer invariant (\Cref{lem:pointer-invariant}), at the beginning of step $s(v)$ the pointer $t_i$ equals $|E|=j_\tau(v,i)\leq H$, and $P_i$ has the value $T(i,t_i)=T(\cell_\tau(v,i))$. Thus the current assignment agrees with $\rho^T_{\tau,v}$ on $\vbl([v])$. The event $[v]=C(s(v))$ is selected at step $s(v)$, so it is true for this assignment, again by \Cref{lem:pointer-invariant}. This holds for every nonroot vertex $v$, and therefore $\Pass(\tau,T)$ is true.
\end{proof}

To summarise, the partial witness trees extracted from a run are admissible (\Cref{lem:occurrence-admissible}) and pass the table check of the table used by the run (\Cref{lem:occurrence-passes}). Hence, if no forbidden tree passes the table check of $T$, then no forbidden tree occurs in a run on $T$. It remains to construct such a table (\Cref{subsec:good-table}) and to show that a long run would force a forbidden tree to occur (\Cref{subsec:range}).

\subsection{Constructing a good table}\label{subsec:good-table}

We now construct a sampling table $T^*$ of height $H$ such that no forbidden partial witness tree passes the table check. It is built by the method of conditional expectations.

Consider first a random table whose entries $T(i,j)$ are independent with distribution $\mu_i$. By \Cref{lem:cell-injective}, the cells read by a tree $\tau$ are distinct, so $\tau$ passes the table check with probability $\prod_{v}\Pr[[v]]$, which by the slack condition is at most $X(\tau)^{1+1/r}\leq X(\tau)/M$ for a forbidden tree. By the mass bound, the expected number of forbidden trees that pass is therefore at most $1/2$. We fix the cells one at a time, each time choosing a value that does not increase the conditional expectation. For the completed table, the expectation is the number of forbidden trees that pass, an integer which is at most $1/2$, hence $0$.

In $\PVO$, we replace the conditional expectation by an explicit rational \emph{potential} $\Phi(F)$, computed from the conditional-probability circuits, and prove directly the two properties used above: the bound for the empty table, and the averaging identity (\Cref{lem:table-potential}).

\begin{definition}\label{def:partial-table}
A \emph{partial table} $F$ assigns a value $F(i,j)\in D_i$ to some of the cells $(i,j)$, where $i\in[n]$ and $0\leq j\leq H$.
Let $\tau$ be an admissible partial witness tree whose cells lie in the table, and let
$v\in\barV(\tau)$. The partial assignment
$\rho^F_{\tau,v}$ to the variables of $[v]$ is
\[
\rho^F_{\tau,v}(P_i)
:=
F(\cell_\tau(v,i))
\qquad\text{if the cell } \cell_\tau(v,i) \text{ is filled in } F,
\]
and leaves $P_i$ unset otherwise. For a complete table, this is the assignment of \Cref{def:check-cells}.
For $\tau\in\mathcal F$, define
\[
\widetilde{\Phi}(\tau,F)
:=
\prod_{v\in\barV(\tau)}
\CP([v],\rho^F_{\tau,v}),
\qquad
\Phi(F)
:=
\sum_{\tau\in\mathcal F}
\widetilde{\Phi}(\tau,F).
\]
\end{definition}
Every $\tau\in\mathcal F$ is heavy, so it has fewer than $K$ nonroot vertices, and its cells satisfy $j_\tau(v,i)<K=H$ by \Cref{lem:cell-injective}; thus they lie in the table.
Intuitively, $\widetilde{\Phi}(\tau,F)$ is the probability that $\tau$ passes the table check when the unfilled cells of $F$ are sampled from the distributions $\mu_i$, and $\Phi(F)$ is the expected number of forbidden trees that pass.

\begin{lemma}
\label{lem:table-potential}
$\PVO$ proves the following statements.
\begin{enumerate}
\item For every $\tau\in\mathcal F$,
\[
\widetilde{\Phi}(\tau,\emptyset)
\leq
\frac{X(\tau)}{M},
\]
and consequently
\[
\Phi(\emptyset)\leq\frac12.
\]

\item Let $F$ be a partial table and let $(i,j)$ be an unfilled cell.
Then
\[
\Phi(F)
=
\sum_{a<d_i}
\mu_i(a)\,
\Phi\bigl(F\cup\{(i,j)=a\}\bigr).
\]
Consequently, the least value
\[
a^{\ast}
\in
\arg\min_{a<d_i}
\Phi\bigl(F\cup\{(i,j)=a\}\bigr)
\]
satisfies
\[
\Phi\bigl(F\cup\{(i,j)=a^{\ast}\}\bigr)
\leq
\Phi(F).
\]
\end{enumerate}
\end{lemma}

\begin{proof}
We argue in $\PVO$.
Fix $\tau\in\mathcal F$. At the empty table,
$\rho^\emptyset_{\tau,v}$ is the empty assignment for every nonroot
vertex $v$. Multiplying the slack inequalities~\eqref{eqn:slack_LLL} over the nonroot
vertices of $\tau$ gives
\[
\widetilde{\Phi}(\tau,\emptyset)^r
\leq
X(\tau)^{r+1}.
\]
Since $\tau$ is forbidden,
$X(\tau)\leq\theta=M^{-r}$,
and therefore
\[
X(\tau)^{r+1}
\leq
X(\tau)^rM^{-r}
=
\left(\frac{X(\tau)}{M}\right)^r.
\]
Taking $r$-th roots (\Cref{lem:finite-rational-algebra}) yields
$\widetilde{\Phi}(\tau,\emptyset)
\leq
X(\tau)/M$.
Summing over the explicit list $\mathcal F$, whose members are pairwise distinct and proper, and applying
\Cref{lem:partial-witness-mass}, we obtain
\[
\Phi(\emptyset)
\leq
\frac1M\sum_{\tau\in\mathcal F}X(\tau)
\leq
\frac12.
\]
For the second statement, fix an unfilled cell $(i,j)$ and write
$F_a:=F\cup\{(i,j)=a\}$ for $a< d_i$.
We first prove the averaging identity separately for each
$\tau\in\mathcal F$.
If $\tau$ does not use the cell $(i,j)$, then
$\widetilde{\Phi}(\tau,F_a)
=
\widetilde{\Phi}(\tau,F)$
for every $a<d_i$, and the identity follows from
$\sum_{a<d_i}\mu_i(a)=1$.
Otherwise, by \Cref{lem:cell-injective} there is a unique vertex $v$ with $\cell_\tau(v,i)=(i,j)$. Filling the cell $(i,j)$ changes only the factor of $v$, by adding $P_i=a$ to the assignment $\rho^F_{\tau,v}$, in which $P_i$ was unset. Thus the second identity of \Cref{def:cp} gives
\[
\CP([v],\rho^F_{\tau,v})
=
\sum_{a<d_i}
\mu_i(a)\,
\CP([v],\rho^{F_a}_{\tau,v}).
\]
Multiplying by the unchanged factors of the other
vertices yields
\[
\widetilde{\Phi}(\tau,F)
=
\sum_{a<d_i}
\mu_i(a)\,
\widetilde{\Phi}(\tau,F_a).
\]
Summing this identity over $\tau\in\mathcal F$ gives
$\Phi(F)
=
\sum_{a<d_i}\mu_i(a)\Phi(F_a)$.

Finally, let $a^*$ be the least minimiser. Then $\Phi(F_a)\geq\Phi(F_{a^*})$ for every $a<d_i$, and since $\mu_i(a)\geq0$ and $\sum_{a<d_i}\mu_i(a)=1$, the monotonicity of finite sums (\Cref{lem:finite-rational-algebra}, proved by bounded induction on the number of summands) gives
\[
\Phi(F)=\sum_{a<d_i}\mu_i(a)\Phi(F_a)\geq\sum_{a<d_i}\mu_i(a)\Phi(F_{a^*})=\Phi(F_{a^*}).
\qedhere
\]
\end{proof}

\Cref{alg:build_table_clear} fills the cells one at a time, always choosing the least value that minimises the potential. The order of the cells is irrelevant for the argument; we fill them row by row, that is, $(i,j)$ before $(i',j')$ if $i<i'$, or $i=i'$ and $j<j'$.

\begin{algorithm}[H]
\caption{Algorithm-\texttt{BuildGoodTable}}
\label{alg:build_table_clear}
\KwIn{The forbidden witness list $\mathcal F$, domains
$D_1,\ldots,D_n$, and the table height $H$}
\KwOut{A complete table $T^*$ indexed by
$i\in[n]$ and $0\leq j\leq H$}

$F\gets\emptyset$\;

\For{each $(i,j)\in[n]\times\{0,\ldots,H\}$, row by row}{
    $a^*\gets$ the least $a\in D_i$ minimising $\Phi\bigl(F\cup\{(i,j)=a\}\bigr)$\;
    $F\gets F\cup\{(i,j)=a^*\}$\;
}

\Return{$T^*\gets F$}\;
\end{algorithm}

\begin{proposition}[Good table]
\label{lem:avoid-forbidden}
For a fixed slack parameter $r$, \Cref{alg:build_table_clear} is
a $\PV$-function. Moreover, $\PVO$ proves that its output $T^*$ is a
good table: $\neg\Pass(\tau,T^*)$ holds for every $\tau\in\mathcal F$.
\end{proposition}

\begin{proof}
\emph{Running time.} The algorithm fills $n(H+1)$ cells. For a cell $(i,j)$, it computes $\Phi(F\cup\{(i,j)=a\})$ for each of the $d_i$ values $a\in D_i$, compares these rationals, and takes the least value attaining the minimum. Each evaluation of $\Phi$ is a sum over the $|\mathcal F|\leq M^{2r+1}/2$ trees of $\mathcal F$ (\Cref{lem:enum-poly}), of products of fewer than $K$ values of conditional-probability circuits, which are rationals of polynomial length. Since $n$, $H$, $\sum_i d_i$, $M$ and $K$ are polynomially bounded, \Cref{alg:build_table_clear} is a $\PV$-function.

\emph{Correctness.} Let $F_0,F_1,\ldots,F_{n(H+1)}$ be the successive partial tables produced by the algorithm, with
$F_0=\emptyset$ and $F_{n(H+1)}=T^*$. By \Cref{lem:table-potential}(ii), $\Phi(F_{k+1})\leq\Phi(F_k)$ for every $k<n(H+1)$. By bounded induction on $k$ and \Cref{lem:table-potential}(i),
\begin{equation}
\label{eq:completed-table-potential}
  \Phi(T^*)\leq\Phi(F_0)=\Phi(\emptyset)\leq\frac12.
\end{equation}
For a complete table, the assignment
$\rho^{T^*}_{\tau,v}$ is total on $\vbl([v])$ for every $\tau\in\mathcal F$ and every
$v\in\barV(\tau)$. By the first identity of \Cref{def:cp}, $\CP([v],\rho^{T^*}_{\tau,v})$ is $1$ if $\Bad_{[v]}(\rho^{T^*}_{\tau,v})=1$, and $0$ otherwise. Taking the product over $v\in \barV(\tau)$, we get $\widetilde{\Phi}(\tau,T^*)=1$ if $\Pass(\tau,T^*)$ is true, and $0$ otherwise. Thus
\[
  \Phi(T^*)
  =
  \bigl|\{\tau\in\mathcal F:\Pass(\tau,T^*)\}\bigr|
\]
is a non-negative integer, which is at most $1/2$ by~\eqref{eq:completed-table-potential}. Hence it is zero, and no $\tau\in\mathcal F$ passes the table check for $T^*$.
\end{proof}

\subsection{Range lemma}\label{subsec:range}

In this subsection, we prove the range lemma: if a partial witness tree of weight at most $\theta$ occurs in an event log, then a forbidden partial witness tree occurs in the same log. Since no forbidden tree passes the table check of $T^*$, it follows that no tree of weight at most $\theta$ occurs in a run on $T^*$. Throughout, we fix an event log $C(1),\ldots,C(L)$, and ``occurring'' refers to this log.

The proof is a descent. Let $\tau=W(t,S)$ be an occurring tree with $X(\tau)\leq\theta$ which is not forbidden, so that $X(\tau)<\theta^2$. We replace $\tau$ by a smaller occurring tree of weight at most $\theta$, in one of two ways.
\begin{itemize}
\item If the root has a single child $v$, we make $v$ the new root (\Cref{lem:unique-root-child}). This divides the weight by $x'_{[v]}\geq\theta$, so the new weight is still below $\theta^2/\theta=\theta$.
\item If the root has at least two children, we split the root set $S$ into its two halves in the splitting tree. The weights of the two resulting trees multiply to at most $X(\tau)<\theta^2$ (\Cref{lem:scan-comparison}), so one of them is below $\theta$.
\end{itemize}
Each step decreases the number of nonroot vertices, or keeps it and decreases the root set. Hence the descent ends at a forbidden tree. Both steps rest on the selection rule (\Cref{lem:selection-rule}).

\begin{lemma}\label{lem:scan-comparison}
$\PVO$ proves the following. Let $t\leq L$, and let $(C(t),Q)$ be an internal node of $\Bsplit_{C(t)}$ with children $(C(t),Q_0)$ and $(C(t),Q_1)$. Then
\[
\StepSet(t,Q_b)\subseteq\StepSet(t,Q)\quad(b\in\{0,1\})
\qquad\text{and}\qquad
\StepSet(t,Q)\subseteq\StepSet(t,Q_0)\cup\StepSet(t,Q_1).
\]
Consequently, $X(W(t,Q_0))\,X(W(t,Q_1))\leq X(W(t,Q))$.
\end{lemma}

\begin{proof}
We argue in $\PVO$. We prove the second inclusion; the first one is proved in the same way, using $Q_b\subseteq Q$ in place of $Q\subseteq Q_0\cup Q_1$. We show, by bounded induction on $s$ from $t-1$ down to $1$, that every position $s'\in\StepSet(t,Q)$ with $s\leq s'<t$ lies in $\StepSet(t,Q_0)\cup\StepSet(t,Q_1)$. By the induction hypothesis, this is true for all $s'$ with $s<s'<t$, so it remains to prove it for $s$. The case that $s\notin\StepSet(t,Q)$ makes the inductive step true, so assume $s\in\StepSet(t,Q)$. By the selection rule (\Cref{lem:selection-rule}), there are two cases.
\begin{itemize}
\item $\vbl(C(s))$ meets $Q=Q_0\cup Q_1$. Then it meets some $Q_b$, and $s\in\StepSet(t,Q_b)$ by the selection rule.
\item $C(s)\sim C(s')$ for some $s'\in\StepSet(t,Q)$ with $s<s'<t$. By the induction hypothesis, $s'\in\StepSet(t,Q_b)$ for some $b$, and then $s\in\StepSet(t,Q_b)$ by the selection rule.
\end{itemize}
For the weights, write $E:=\StepSet(t,Q)$ and $E_b:=\StepSet(t,Q_b)$, so that $E=E_0\cup E_1$. Since every factor $x'_{C(s)}$ lies in $(0,1)$, \Cref{lem:finite-rational-algebra} gives
\[
X(W(t,Q_0))\,X(W(t,Q_1))
=\prod_{s\in E}x'_{C(s)}\prod_{s\in E_0\cap E_1}x'_{C(s)}
=X(W(t,Q))\prod_{s\in E_0\cap E_1}x'_{C(s)}
\leq X(W(t,Q)).
\qedhere
\]
\end{proof}

\begin{lemma}\label{lem:unique-root-child}
$\PVO$ proves the following. Let $\tau=W(t,S)$ be an occurring partial witness tree whose root has a unique child $v$. Let $b:=s(v)$ and $B:=[v]=C(b)$. Then $\tau':=W(b,\vbl(B))$ is an occurring partial witness tree with
\[
\StepSet(b,\vbl(B))=\StepSet(t,S)\setminus\{b\},
\qquad
X(\tau')=\frac{X(\tau)}{x'_B}.
\]
\end{lemma}

\begin{proof}
We argue in $\PVO$. Write $E:=\StepSet(t,S)$ and $E':=\StepSet(b,\vbl(B))$.
First, $b$ is the largest element of $E$. Indeed, no selected position lies above the largest selected position, so by the selection rule (\Cref{lem:selection-rule}(ii)) its vertex is a child of the root, and the root has the unique child $v$.

Next we show, by bounded induction on $s$ from $b-1$ down to $1$, that $s\in E$ if and only if $s\in E'$. Assume that this holds for all positions strictly between $s$ and $b$. Then the selected positions of the original scan above $s$ are
\[
\{s'\in E:s<s'<t\}=\{b\}\cup\{s'\in E:s<s'<b\}=\{b\}\cup\{s'\in E':s<s'<b\}.
\]
Suppose that $s\in E'$. If $\vbl(C(s))$ meets $\vbl(B)$, then $C(s)\sim C(b)$ with $b\in E$; otherwise $C(s)\sim C(s')$ for some $s'\in E'$ with $s<s'<b$, and such an $s'$ lies in $E$. In both cases $s\in E$ by the selection rule. Conversely, suppose that $s\in E$. Since $s<b$, the vertex created at $s$ is not $v$, so it is not a child of the root. By the selection rule~(ii), $C(s)\sim C(s')$ for some $s'\in E$ with $s<s'<t$. If $s'=b$, then $\vbl(C(s))$ meets $\vbl(B)$; otherwise $s'\in E'$ and $s<s'<b$. In both cases $s\in E'$.

Hence $E'=E\setminus\{b\}$. Since $(B,\vbl(B))$ is the root of $\Bsplit_B$, the tree $\tau'$ occurs, and
$X(\tau')=\prod_{s\in E'}x'_{C(s)}=X(\tau)/x'_{C(b)}=X(\tau)/x'_B$.
\end{proof}

\begin{lemma}[Range lemma]
\label{lem:range}
$\PVO$ proves the following statement. If a partial witness tree
of weight at most $\theta$ occurs in a finite event log, then a forbidden partial witness tree occurs in this log.
\end{lemma}

\begin{proof}
We argue in $\PVO$. The occurring partial witness trees form an explicit list of polynomial length, indexed by $t\leq L$ and the nodes of $\Bsplit_{C(t)}$. For an occurring tree $\tau=W(t,S)$, let
\[
\nu(\tau):=(n+1)\,|\barV(\tau)|+|S|.
\]
By assumption, the sublist of occurring trees of weight at most $\theta$ is nonempty. Choose $\tau=W(t,S)$ in it with the least value of $\nu(\tau)$. We claim that $\tau$ is forbidden, that is, $X(\tau)\geq\theta^2$. By \Cref{lem:occurrence-admissible} it is admissible.

Suppose, towards a contradiction, that $X(\tau)<\theta^2$. The root of $\tau$ has a child, since a root-only tree has weight $1>\theta$. We have two cases.

\emph{The root has exactly one child $v$.} Let $B:=[v]$ and let $\tau'$ be the occurring tree of \Cref{lem:unique-root-child}. By the choice~\eqref{eq:choice-M} of $M$, we have $x'_B\geq1/M\geq M^{-r}=\theta$, and therefore
\[
X(\tau')=\frac{X(\tau)}{x'_B}<\frac{\theta^2}{\theta}=\theta.
\]
Moreover, $|\barV(\tau')|=|\barV(\tau)|-1$ and $|\vbl(B)|\leq n$, so $\nu(\tau')\leq\nu(\tau)-(n+1)+n<\nu(\tau)$. This contradicts the choice of $\tau$.

\emph{The root has at least two children.} Two children $u\neq w$ of the root lie at depth $1$, so their scopes are disjoint by admissibility, and both meet $S$. Hence $|S|\geq2$, and $(C(t),S)$ is an internal node of $\Bsplit_{C(t)}$; let $(C(t),S_0)$ and $(C(t),S_1)$ be its children, and $\tau_b:=W(t,S_b)$. These trees occur, and by \Cref{lem:scan-comparison}
\[
X(\tau_0)\,X(\tau_1)\leq X(\tau)<\theta^2.
\]
The two weights cannot both be at least $\theta$, so $X(\tau_b)<\theta$ for some $b\in\{0,1\}$. By \Cref{lem:scan-comparison} we also have $|\barV(\tau_b)|=|\StepSet(t,S_b)|\leq|\StepSet(t,S)|=|\barV(\tau)|$, and $|S_b|<|S|$. Hence $\nu(\tau_b)<\nu(\tau)$, again contradicting the choice of $\tau$.
\end{proof}

\subsection{Proof of \texorpdfstring{\Cref{thm: LLL in PV}}{Theorem~\ref{thm: LLL in PV}}}\label{subsec:proof-main}

We now have all the pieces in place: the explicit list $\mathcal F$ of forbidden trees (\Cref{subsec:enum}), the good table $T^*$ (\Cref{subsec:good-table}), and the range lemma (\Cref{subsec:range}). We combine them to prove the main theorem of this section.

\begin{proof}[Proof of \Cref{thm: LLL in PV}]
We argue in $\PVO$. If $\mathcal A=\emptyset$, the
assignment $\widetilde\rho(P_i)=0$ for every $i\in[n]$ is good.
We may therefore assume that $m\geq 1$.
Let $M,\theta,K$ and $H=K$ be the parameters of \Cref{subsec:pwt}, and set the resampling bound
\[
R:=nH+1.
\]
The assignment is computed in three steps, each a $\PV$-function by \Cref{subsec:pwt} and \Cref{lem:enum-poly,lem:avoid-forbidden}.
\begin{enumerate}
\item Run \Cref{alg:enum_bounded}, and let $\mathcal F$ be its output. By \Cref{lem:enum-poly,lem:enum-complete}, $\mathcal F$ is a list of polynomial length which consists of forbidden trees and contains every forbidden tree.
\item Run \Cref{alg:build_table_clear} with table height $H$, and let $T^*$ be its output. By \Cref{lem:avoid-forbidden}, $\neg\Pass(\tau,T^*)$ holds for all $\tau\in\mathcal F$.
\item Run \Cref{alg:mt} on $T^*$ with resampling bound $R$, and let $C(1),\ldots,C(L)$ be its event log.
\end{enumerate}
We show that the run returns a good assignment $\widetilde\rho$.

\emph{No occurring tree has weight at most $\theta$.} Otherwise, \Cref{lem:range} gives a forbidden tree $\tau$ occurring in the log. By \Cref{lem:occurrence-admissible}, $\tau$ is admissible, so $\tau\in\mathcal F$ by \Cref{lem:enum-complete}, and $\Pass(\tau,T^*)$ holds by \Cref{lem:occurrence-passes}. This contradicts the choice of $T^*$.

\emph{The table is never exhausted.} Suppose that the run returns $\bot$ at line~\ref{alg:mt:exhaust} of \Cref{alg:mt} at step $s$, with $A:=C(s)$, because $t_i=H$ for some $P_i\in\vbl(A)$. By the pointer invariant (\Cref{lem:pointer-invariant}), there are $H=K$ positions $s'<s$ with $P_i\in\vbl(C(s'))$. Each of them is selected by the scan defining $\tau:=W(s,\vbl(A))$, by the selection rule, because $\vbl(C(s'))$ meets the root set $\vbl(A)$ in $P_i$. So $\tau$ is an occurring tree with at least $K$ nonroot vertices, and by~\eqref{eq:K-bound}, $X(\tau)<\theta^2<\theta$. This contradicts the previous paragraph.

\emph{The resampling bound is never reached.} Every step that does not return resamples $C(s)$, and so increases $\sum_{i}t_i$ by $|\vbl(C(s))|\geq1$. A pointer is only incremented while it is smaller than $H$, so $\sum_it_i\leq nH$ throughout the run. Hence at most $nH<R$ steps resample, and the run returns at some step $s\leq R$.

By the previous two paragraphs, the run returns at line~\ref{alg:mt:good}, with an assignment $\widetilde\rho$ satisfying $\Bad_A(\widetilde\rho)=0$ for all $A\in\A$. The composition of the three steps is a $\PV$-function computing $\widetilde\rho$ from the instance.
\end{proof}

\section{Randomised Moser--Tardos Algorithm in \texorpdfstring{$\APC$}{APC1}}
\label{sec:apc-proof}
We formalise the Moser--Tardos resampling argument~\cite{MT10} in $\APC$, under the standard LLL condition
\begin{equation}
\label{eq:apc-lll-condition}
  \CP(A,\emptyset)\leq x'_A
  \qquad(A\in\A).
\end{equation}
Here the instance comes with the conditional-probability circuits of \Cref{def:cp}. The general case, in which the bad events are given only by their indicator circuits, is treated in \Cref{sec:apc2-moser-tardos}, in the stronger theory $\APCtwo$.

\begin{theorem}[Moser--Tardos in $\APC$]
\label{thm:LLL-in-APC}
$\APC$ proves that every encoded LLL instance with a certificate $(x_A)_{A\in\A}$ satisfying the LLL condition~\eqref{eq:apc-lll-condition} has a good assignment:
\[
  \APC\vdash
  \exists\rho\,
  \bigl(
    \domn(\rho)=\Pvars
    \ \wedge\
    \forall A\in\A\,\Bad_A(\rho)=0
  \bigr).
\]
\end{theorem}

\noindent The proof also gives a polynomial-time reduction of the search for a good assignment to $\mathsf{LossyCode}$ (\Cref{cor:lossycode}).

\paragraph{The classical argument.}
Run \Cref{alg:mt} with resampling bound $H$ on a random sampling table. If the run fails, then for every $t\leq H$ the $t$-th resampling is explained by a full witness tree $\sigma$ that passes the table check, and different $t$ give different trees. A fixed $\sigma$ passes with probability at most $Y(\sigma)$. Hence, by a union bound,
\begin{equation}
\label{eq:apc-classical}
  H\cdot\Pr[\text{fail}]
  \leq
  \sum_{\sigma}\Pr[\sigma\text{ passes}]
  \leq
  \sum_{\sigma}Y(\sigma).
\end{equation}
The last sum is bounded by the Galton--Watson argument of Moser and Tardos. If $\sigma$ has root label $A$, then $Y(\sigma)=\frac{x_A}{1-x_A}\Pr_A[\sigma]$, where $\Pr_A[\sigma]$ is the probability that a certain branching process started at $A$ generates $\sigma$. These probabilities sum to at most $1$ for each $A$. So the right-hand side of~\eqref{eq:apc-classical} is at most $S=\sum_A x_A/(1-x_A)$, the number of \Cref{subsec:lllframework}. The formal proof bounds each ratio $x_A/(1-x_A)$ separately by $\kappa:=\lceil S\rceil$, which gives the cruder bound $m\kappa$. With $H:=4m\kappa$, the run fails with probability at most $1/4$.

\paragraph{What changes in $\APC$.}
There are two obstacles.
\begin{enumerate}
\item \emph{Probabilities.} We sample every variable as a uniform integer, so that every probability is a ratio of sizes of finite sets (\Cref{subsec:apc-local}). Inequalities between sizes are proved by injections.
\item \emph{The union bound.} The sum~\eqref{eq:apc-classical} has exponentially many terms. \Cref{lem:apc-union} replaces it by a single injection. The idea is to give each tree $\sigma$ its own piece of a common finite set, of size proportional to $\Pr_A[\sigma]$; this is the set of branching transcripts generating $\sigma$ (\Cref{subsec:apc-transcripts}).
\end{enumerate}
This gives, in $\PVO$, an injection that compresses failing tables by two bits. One bit suffices for the existence proof, and the second is used for the reduction to $\mathsf{LossyCode}$ (\Cref{cor:lossycode}). Then $\mathsf{dWPHP}(\PV)$, which says that no $\PV$-function maps a set onto a set twice as large, gives a table that does not fail.

\paragraph{Conventions.}
We write $f:X\hookrightarrow Y$ for a $\PV$-function that $\PVO$ proves injective, whose range is $\PV$-decidable, and whose inverse on its range is $\PV$-computable. We write $X\longleftrightarrow Y$ for a pair of mutually inverse $\PV$-functions. The sets below are exponentially large, so they are not objects of $\PVO$. Their elements are strings of polynomial length, membership is decided by a $\PV$-function, and their sizes are numbers of polynomial length. A product of intervals $[N_1]\times\cdots\times[N_k]$ is identified with the interval $[N_1\cdots N_k]$ by the standard product coding.

\subsection{Discretising the samples}\label{subsec:apc-local}

Let $\Lambda$ be a positive common multiple of the denominators of all the rationals $\mu_i(a)$, for instance their product. For $a\in D_i$, the number $\lambda_i(a):=\Lambda\mu_i(a)$ is a nonnegative integer, and we put $L_i(a):=\sum_{b<a}\lambda_i(b)$. Define $\operatorname{Val}_i:[\Lambda]\to D_i$ by
\[
  \operatorname{Val}_i(\omega)=a
  \quad\Longleftrightarrow\quad
  L_i(a)<\omega\leq L_i(a)+\lambda_i(a).
\]
So $[\Lambda]$ is cut into consecutive blocks of lengths $\lambda_i(a)$, and if $\omega$ is uniform on $[\Lambda]$, then $\operatorname{Val}_i(\omega)$ has distribution $\mu_i$.

For $A\in\A$, a \emph{local sample} is a tuple $\omega=(\omega_i)_{P_i\in\vbl(A)}$ of elements of $[\Lambda]$. Let $\Omega_A$ be the set of local samples, so that $M_A:=|\Omega_A|=\Lambda^{|\vbl(A)|}$, and let $\Omega_A^{\mathrm{bad}}$ be the set of $\omega\in\Omega_A$ with $\Bad_A\bigl((\operatorname{Val}_i(\omega_i))_{P_i\in\vbl(A)}\bigr)=1$. By the LLL condition, at most an $x'_A$ fraction of the local samples is bad. The next lemma makes this explicit by numbering the bad samples.

\begin{lemma}[Local coding]
\label{lem:apc-local-coding}
For every $A\in\A$, the rational $b_A:=\CP(A,\emptyset)M_A$ is a nonnegative integer with $b_A\leq x'_AM_A$, and there are mutually inverse $\PV$-functions
\[
  \rank_A:\Omega_A^{\mathrm{bad}}\longrightarrow [b_A],
  \qquad
  \unrank_A:[b_A]\longrightarrow\Omega_A^{\mathrm{bad}}.
\]
These functions take $A$ as an input, and $\PVO$ proves their properties.
\end{lemma}

\begin{proof}
We argue in $\PVO$. Without loss of generality, $\vbl(A)=\{P_1,\ldots,P_s\}$, so that $\Omega_A=[\Lambda]^s$. For a prefix $w=(w_1,\ldots,w_k)\in[\Lambda]^k$, $k\leq s$, let $\rho_w$ be the partial assignment $P_j\mapsto\operatorname{Val}_j(w_j)$, $j\leq k$, and put
\[
  c(w):=\CP(A,\rho_w)\,\Lambda^{s-k}.
\]
Intuitively, $c(w)$ is the number of bad local samples beginning with $w$.

\emph{Counting identity.} For $\omega\in\Omega_A$, the first identity of \Cref{def:cp} gives $c(\omega)=\Bad_A(\rho_\omega)\in\{0,1\}$. For $k<s$ and $w'\in [\Lambda]$, the value $c(w\,w')$ depends only on $a=\operatorname{Val}_{k+1}(w')$; denote it by $c(w;a)$. Exactly $\lambda_{k+1}(a)=\Lambda\mu_{k+1}(a)$ elements $w'\in[\Lambda]$ have value $a$. So the second identity of \Cref{def:cp}, applied to $P_{k+1}$, gives
\begin{equation}
\label{eq:apc-completion-recurrence}
  c(w)=\sum_{w'\in[\Lambda]}c(w\,w')=\sum_{a\in D_{k+1}}\lambda_{k+1}(a)\,c(w;a).
\end{equation}

\emph{Integrality.} Every $c(w)$ is nonnegative, since $\CP\geq0$, and we show that it is an integer. Otherwise, by~\eqref{eq:apc-completion-recurrence}, some term $\lambda_{k+1}(a)\,c(w;a)$ is not an integer, and a bounded search finds such an $a$. Then $\lambda_{k+1}(a)>0$, so some $w'\in[\Lambda]$ has value $a$, and $c(w\,w')=c(w;a)$ is not an integer. Iterating this step $s-k$ times, which is a $\PV$-function, yields $\omega\in\Omega_A$ such that $c(\omega)$ is not an integer, a contradiction. As a result, $b_A=c(\emptyset)$ is a nonnegative integer, and $b_A\leq x'_AM_A$ by the LLL condition.

\emph{Partial sums.} For $k<s$, $w\in[\Lambda]^k$ and $v\in[\Lambda]$, let $N_w(v):=\sum_{w'<v}c(w\,w')$ be the number of bad local samples that begin with $w$ and whose coordinate $k+1$ is smaller than $v$. To compute $N_w(v)$, group the $w'<v$ by their value. Recall that the elements with value $b$ form the block $\{L_{k+1}(b)+1,\ldots,L_{k+1}(b)+\lambda_{k+1}(b)\}$, and that $c(w\,w')=c(w;b)$ on this block. Let $a:=\operatorname{Val}_{k+1}(v)$. Every block with $b<a$ lies entirely below $v$, no block with $b>a$ meets $\{1,\ldots,v-1\}$, and exactly $v-L_{k+1}(a)-1$ elements of the block of $a$ lie below $v$. Hence
\[
  N_w(v)=\sum_{b<a}\lambda_{k+1}(b)\,c(w;b)+\bigl(v-L_{k+1}(a)-1\bigr)\,c(w;a).
\]
This is a sum of at most $|D_{k+1}|$ terms, so $N_w$ is a $\PV$-function. Moreover, as $v$ runs through $[\Lambda]$, $N_w(v)$ increases from $0$ in steps of $c(w\,v)\geq0$, and by~\eqref{eq:apc-completion-recurrence} it reaches $c(w)$ after the last step. Hence:
\begin{itemize}
\item[$(\ast)$] For every $y\in[c(w)]$ there is a unique $v\in[\Lambda]$ with $N_w(v)<y\leq N_w(v)+c(w\,v)$. It is found by a bounded search for the block of $v$, followed by a division by $c(w;a)$ within that block.
\end{itemize}

\emph{Ranking and unranking.} Order $\Omega_A$ lexicographically, and write $\omega_{\leq k}:=\omega_1\cdots\omega_k$. A bad sample smaller than $\omega$ agrees with $\omega$ on the first $k$ coordinates and is smaller in coordinate $k+1$, for a unique $k<s$. So the position of $\omega$ among the bad samples is
\[
  \rank_A(\omega):=1+\sum_{k<s}N_{\omega_{\leq k}}(\omega_{k+1}).
\]

Conversely, $\unrank_A$ reverses this. Given $z\in[b_A]$, we choose the coordinates of $\omega:=\unrank_A(z)$ one at a time. We keep a number $z_k$ with $1\leq z_k\leq c(\omega_{\leq k})$, meaning that the sample we are looking for is the $z_k$-th bad sample beginning with $\omega_{\leq k}$. Initially $z_0:=z$. At stage $k<s$, let $\omega_{k+1}$ be the unique $v\in[\Lambda]$ with
\[
  N_{\omega_{\leq k}}(v)<z_k\leq N_{\omega_{\leq k}}(v)+c(\omega_{\leq k}\,v),
\]
which exists by $(\ast)$. Skipping the $N_{\omega_{\leq k}}(\omega_{k+1})$ bad samples whose coordinate $k+1$ is smaller leaves $z_{k+1}:=z_k-N_{\omega_{\leq k}}(\omega_{k+1})$, and the displayed inequality gives $1\leq z_{k+1}\leq c(\omega_{\leq k+1})$. At the end, $1\leq z_s\leq c(\omega)\leq1$. So $c(\omega)=1$, that is, $\omega$ is bad, and $z_s=1$.

\emph{The two maps are mutually inverse.} By the definition of $z_k$ and $z_s=1$,
\[
\rank_A(\unrank_A(z))=1+\sum_{k<s}N_{\omega_{\leq k}}(\omega_{k+1})= z_s+\sum_{k<s}(z_k-z_{k+1})=z_0=z.
\]
Conversely, let $\omega$ be bad, and put $r_k:=1+\sum_{k\leq j<s}N_{\omega_{\leq j}}(\omega_{j+1})$. We have $r_s=1=c(\omega)$. Bounded induction on $k$ from $s$ down to $0$ gives $1\leq r_{k+1}\leq c(\omega_{\leq k+1})$ at each step, and hence
\[
  N_{\omega_{\leq k}}(\omega_{k+1})<r_k\leq N_{\omega_{\leq k}}(\omega_{k+1})+c(\omega_{\leq k+1})\leq c(\omega_{\leq k}).
\]
For $k=0$, this shows $\rank_A(\omega)=r_0\in[b_A]$. It also shows that $(\ast)$, applied to $\omega_{\leq k}$ and $y=r_k$, returns $\omega_{k+1}$ with remainder $r_{k+1}$. By bounded induction on $k$, $\unrank_A(\rank_A(\omega))=\omega$.
\end{proof}

\subsection{Failing tables and their witnesses}\label{subsec:apc-full}

\paragraph{Tables.}
Let $\kappa:=\lceil S\rceil$, for the number $S$ of \Cref{subsec:lllframework}, and $H:=4m\kappa$. By the padding convention, $H$ is polynomially bounded. Let $\Omega_H$ be the set of maps $R$ assigning to every cell $(i,j)$, with $i\in[n]$ and $0\leq j\leq H$, an element $R(i,j)\in [\Lambda]$; we write $|\Omega_H|:=\Lambda^{n(H+1)}$ for the number of such maps. Each $R\in\Omega_H$ encodes the sampling table $T_R(i,j):=\operatorname{Val}_i(R(i,j))$. Run \Cref{alg:mt} on $T_R$ with table height $H$ and resampling bound $H$, and denote its event log by $C_R$. At step $s\leq H$ every pointer is at most $s-1<H$, so the table is never exhausted. Let $\operatorname{Fail}_H$ be the set of $R\in\Omega_H$ on which the run returns $\bot$, that is, performs $H$ resamplings. Thus
\begin{equation}
\label{eq:failure-equivalence}
  R\notin\operatorname{Fail}_H
  \quad\Longleftrightarrow\quad
  \text{the run on $T_R$ returns a good assignment.}
\end{equation}

\paragraph{Full witnesses.}
We extend the table check of \Cref{def:check-cells} to the root.

\begin{definition}[Table check for full witnesses]\label{def:full-check}
Let $\sigma$ be an admissible full witness tree and $T$ a sampling table of height $H$. For every $v\in V(\sigma)$, including the root, and every $P_i\in\vbl([v])$, put
\[
  j_\sigma(v,i):=
  \#\{u\in V(\sigma):
       \depth(u)>\depth(v),\ P_i\in\vbl([u])\},
  \qquad
  \cell_\sigma(v,i):=(i,j_\sigma(v,i)).
\]
We write $\Pass(\sigma,T)$ if all these cells lie in $T$ and every vertex $v\in V(\sigma)$, including the root, passes its event test, that is, $\Bad_{[v]}\bigl((T(\cell_\sigma(v,i)))_{P_i\in\vbl([v])}\bigr)=1$.
\end{definition}

The root is the only vertex at depth $0$, so the proof of \Cref{lem:cell-injective} applies verbatim: the cells $\cell_\sigma(v,i)$ are pairwise distinct, and $j_\sigma(v,i)\leq|V(\sigma)|-1$.

\begin{lemma}\label{lem:full-witness-passes}
$\PVO$ proves the following. Consider a run of \Cref{alg:mt} on a table $T$, with event log $C(1),\ldots,C(L)$. Let $t\leq L$, let $A:=C(t)$, and let $\sigma$ be the full witness tree obtained from $W(t,\vbl(A))$ by relabelling its root by $A$. Then $\sigma$ is admissible, $|V(\sigma)|\leq t$, and $\Pass(\sigma,T)$ holds. Moreover, if $C(t)$ is the $\ell$-th occurrence of $A$ in the log, then $\sigma$ has exactly $\ell$ vertices labelled $A$.
\end{lemma}

\begin{proof}
We argue in $\PVO$. By \Cref{lem:occurrence-admissible}, $\sigma$ is admissible. Its nonroot vertices correspond to distinct positions $s<t$, so $|V(\sigma)|\leq t$. For a nonroot vertex $v$, the root is not deeper than $v$, so $j_\sigma(v,i)=j_{W(t,\vbl(A))}(v,i)$, and $v$ passes by \Cref{lem:occurrence-passes}.

For the root $v_0$, the proof of \Cref{lem:occurrence-passes} applies with $s(v_0):=t$. Every position $s<t$ with $P_i\in\vbl(C(s))$ meets $\vbl(A)$, so it is selected by \Cref{lem:selection-rule}, and every nonroot vertex is deeper than $v_0$. Hence $j_\sigma(v_0,i)=\#\{s<t:P_i\in\vbl(C(s))\}$. By \Cref{lem:pointer-invariant}, the root therefore reads the current assignment at step $t$, on which $A=C(t)$ is true.

Finally, every earlier occurrence of $A$ meets $\vbl(A)$, so it is selected, and every nonroot vertex labelled $A$ comes from an earlier occurrence of $A$. Together with the root, this gives exactly $\ell$ vertices labelled $A$.
\end{proof}

For $R\in\operatorname{Fail}_H$ and $t\in[H]$, let $\sigma_t(R)$ be the tree of \Cref{lem:full-witness-passes} for the run on $T_R$. Then $t$ is determined by $R$ and $\sigma_t(R)$. If $A$ is the root label and $\sigma_t(R)$ has $\ell$ vertices labelled $A$, then $t$ is the position of the $\ell$-th occurrence of $A$ in $C_R$.

\begin{lemma}[Tables passing a witness]
\label{lem:apc-pass-coding}
$\PVO$ proves the following. Let $\sigma$ be an admissible full witness tree with $|V(\sigma)|\leq H$, let $\mathrm{Free}_\sigma$ be the set of cells of the table that are not of the form $\cell_\sigma(v,i)$, and put
\[
  b_\sigma:=\Bigl(\prod_{v\in V(\sigma)}b_{[v]}\Bigr)\Lambda^{|\mathrm{Free}_\sigma|}.
\]
Then $\{R\in\Omega_H:\Pass(\sigma,T_R)\}\longleftrightarrow[b_\sigma]$, and $b_\sigma\leq Y(\sigma)\,|\Omega_H|$.
\end{lemma}

\begin{proof}
We argue in $\PVO$. Since $j_\sigma(v,i)\leq|V(\sigma)|-1<H$, every cell $\cell_\sigma(v,i)$ lies in the table, and these cells are pairwise distinct. So every cell of the table is either $\cell_\sigma(v,i)$ for exactly one pair $(v,i)$, or lies in $\mathrm{Free}_\sigma$.

\emph{Splitting a table.} For $R\in\Omega_H$ and $v\in V(\sigma)$, let
\[
  \omega_v(R):=\bigl(R(\cell_\sigma(v,i))\bigr)_{P_i\in\vbl([v])}\in\Omega_{[v]}
\]
be the local sample that $v$ reads, and let $R|_{\mathrm{Free}}$ be the restriction of $R$ to $\mathrm{Free}_\sigma$. By the previous paragraph,
\[
  R\longmapsto\bigl((\omega_v(R))_{v\in V(\sigma)},\,R|_{\mathrm{Free}}\bigr)
\]
is a bijection from $\Omega_H$ onto $\prod_{v}\Omega_{[v]}\times[\Lambda]^{\mathrm{Free}_\sigma}$. Its inverse writes the coordinate $i$ of each $\omega_v$ into the cell $\cell_\sigma(v,i)$ and copies the remaining entries into $\mathrm{Free}_\sigma$. Both maps are $\PV$-functions, since $\sigma$ has at most $H$ vertices.

\emph{Passing means bad local samples.} The cell $\cell_\sigma(v,i)$ lies in row $i$, so 
\[
T_R(\cell_\sigma(v,i))=\operatorname{Val}_i\bigl(R(\cell_\sigma(v,i))\bigr).\]
Hence $v$ passes its event test exactly when $\omega_v(R)\in\Omega_{[v]}^{\mathrm{bad}}$. So $\Pass(\sigma,T_R)$ holds if and only if $\omega_v(R)$ is bad for every $v$, and the bijection restricts to
\[
  \{R\in\Omega_H:\Pass(\sigma,T_R)\}
  \longleftrightarrow
  \prod_{v\in V(\sigma)}\Omega_{[v]}^{\mathrm{bad}}\times[\Lambda]^{\mathrm{Free}_\sigma}.
\]

\emph{Numbering.} Applying $\rank_{[v]}$ to each component, with inverse $\unrank_{[v]}$ (\Cref{lem:apc-local-coding}), and then the product coding, identifies the right-hand side with $\prod_{v}[b_{[v]}]\times[\Lambda]^{|\mathrm{Free}_\sigma|}\longleftrightarrow[b_\sigma]$.

\emph{The bound.} The table has $n(H+1)=\sum_{v}|\vbl([v])|+|\mathrm{Free}_\sigma|$ cells, so $|\Omega_H|=\bigl(\prod_{v}M_{[v]}\bigr)\Lambda^{|\mathrm{Free}_\sigma|}$. Since $b_{[v]}\leq x'_{[v]}M_{[v]}$ by \Cref{lem:apc-local-coding}, we get $b_\sigma\leq\bigl(\prod_{v}x'_{[v]}\bigr)|\Omega_H|=Y(\sigma)\,|\Omega_H|$.
\end{proof}

\subsection{Branching transcripts}\label{subsec:apc-transcripts}

Let $\Delta$ be a positive common multiple of the denominators of all $x_A$, so that every $\Delta x_A$ is an integer. A \emph{transcript} is a pair $(A,\gamma)$ of an event $A\in\A$ and an array $\gamma\in\Omega_{\mathrm{coin}}:=[\Delta]^{H\times\A}$, and we write $|\Omega_{\mathrm{coin}}|:=\Delta^{mH}$. We say that coin $(s,B)$ is \emph{heads} if $\gamma(s,B)\leq\Delta x_B$, and \emph{tails} otherwise. For uniformly random $\gamma$, this coin is heads with probability $x_B$, independently of the other coins.

A transcript $(A,\gamma)$ generates a tree in breadth-first order, using a queue of vertices. Initially, the queue holds a single root labelled $A$, which gets slot $1$. The vertices are processed in the order of their slots. When the vertex in slot $s$, labelled $B'$, is processed, then for each $B\in\GammaP(B')$, in the order $\prec_\A$, it receives a child labelled $B$ if coin $(s,B)$ is heads, and this child gets the next free slot. The process stops when all vertices have been processed. If more than $H$ vertices would be created, the transcript generates nothing. This is the branching process of~\cite{MT10}, and generation is a $\PV$-function.

\begin{lemma}[Transcripts of a witness]
\label{lem:apc-transcripts}
$\PVO$ proves the following. Let $\sigma$ be an admissible full witness tree with root label $A$ and $|V(\sigma)|\leq H$, and let $\mathcal C_\sigma$ be the set of transcripts that generate $\sigma$. Then there is a number $c_\sigma$, computed from $\sigma$ by a $\PV$-function, such that $\mathcal C_\sigma\longleftrightarrow[c_\sigma]$, $\sigma$ is computed from any element of $\mathcal C_\sigma$, and
\[
  c_\sigma
  =
  \frac{1-x_A}{x_A}\,Y(\sigma)\,|\Omega_{\mathrm{coin}}|
  \geq
  \frac{1}{\kappa}\,Y(\sigma)\,|\Omega_{\mathrm{coin}}|.
\]
\end{lemma}

\begin{proof}
We argue in $\PVO$. Let $v_1,\ldots,v_k$ be the vertices of $\sigma$ in breadth-first order, with children listed in the order $\prec_\A$, so that $k\leq H$ and $v_1$ is the root. Since $\sigma$ is admissible, it is proper, so the children of $v_s$ are determined by the set of their labels, which is a subset of $\GammaP([v_s])$. Call a coin $(s,B)$ \emph{relevant} if $s\leq k$ and $B\in\GammaP([v_s])$.

\emph{Which transcripts generate $\sigma$.} We claim that $(A',\gamma)$ generates $\sigma$ if and only if $A'=A$ and, for every relevant coin $(s,B)$,
\begin{equation}
\label{eq:apc-coin-condition}
  \text{coin $(s,B)$ is heads}
  \quad\Longleftrightarrow\quad
  \text{$v_s$ has a child labelled $B$.}
\end{equation}
Suppose that $A'=A$ and~\eqref{eq:apc-coin-condition} holds. By bounded induction on $s\leq k$, after slot $s$ has been processed, the generated vertices, their labels and their slots agree with those of $v_1,\ldots,v_j$, where $v_1,\ldots,v_j$ are the root and the children of $v_1,\ldots,v_s$. Indeed, by~\eqref{eq:apc-coin-condition}, processing slot $s$ creates children with exactly the labels of the children of $v_s$, in the order $\prec_\A$, and these come next in breadth-first order. After slot $k$, all $k\leq H$ vertices have been processed, so the generated tree is $\sigma$. Conversely, if $(A',\gamma)$ generates $\sigma$, then $A'=A$ is the root label, and slot $s$ holds $v_s$, because both orders are breadth-first with children in the order $\prec_\A$. The children created while processing slot $s$ are the children of $v_s$, which gives~\eqref{eq:apc-coin-condition}.

\emph{The set $\mathcal C_\sigma$.} By the claim, $\mathcal C_\sigma=\{A\}\times\prod_{(s,B)}I_{s,B}$, where $I_{s,B}$ is $[\Delta x_B]$ if $(s,B)$ is relevant and $v_s$ has a child labelled $B$, $\{\Delta x_B+1,\ldots,\Delta\}$ if $(s,B)$ is relevant otherwise,
and $I_{s,B}=[\Delta]$ if $(s,B)$ is not relevant. Put $c_\sigma:=\prod_{(s,B)}|I_{s,B}|$, a product of explicitly given numbers. The product coding gives $\mathcal C_\sigma\longleftrightarrow[c_\sigma]$. Moreover, $\sigma$ is computed from any element of $\mathcal C_\sigma$ by running the generation.

\emph{Its size.} The relevant coins $(s,B)$ correspond bijectively to the coordinates $(\alpha(v_s),[v_s],B)$ of the cylinder $\rho_\sigma$ (\Cref{def:cylinder}), and \eqref{eq:apc-coin-condition} says that the coin is heads exactly when $\rho_\sigma$ has value $1$ there. A relevant coin contributes the factor $|I_{s,B}|=\Delta x_B$ or $\Delta(1-x_B)$, that is, $\Delta$ times the weight of the corresponding coordinate. An irrelevant coin contributes $\Delta$. Since $|\Omega_{\mathrm{coin}}|=\Delta^{mH}$, this gives $c_\sigma=\operatorname{wt}(\rho_\sigma)\,|\Omega_{\mathrm{coin}}|$. By \Cref{lem:cylinder-weight}, $\operatorname{wt}(\rho_\sigma)=\frac{1-x_A}{x_A}Y(\sigma)$. Finally, $\frac{x_A}{1-x_A}\leq S\leq\kappa$, which gives the inequality.
\end{proof}

\subsection{A feasible union bound}\label{subsec:apc-union}

The next lemma is the feasible replacement for the union bound~\eqref{eq:apc-classical}. Every element of a set $\mathcal E$ carries a \emph{label}, and we map the elements into a common set $\mathcal C$. Each label $\ell$ gets its own piece $\mathcal C_\ell\subseteq\mathcal C$, whose size is proportional to the probability of $\ell$, and the elements with label $\ell$ are mapped into $\mathcal C_\ell$. Since $\ell$ can be read off from any element of $\mathcal C_\ell$, elements with different labels never collide. In \Cref{lem:failure-compression}, the elements are the pairs $(t,R)$ of a step and a failing table, the label of $(t,R)$ is the witness tree $\sigma_t(R)$, and the piece of a tree $\sigma$ is the set $\mathcal C_\sigma$ of transcripts that generate $\sigma$.

\begin{lemma}[Feasible union bound]
\label{lem:apc-union}
Let $\mathcal E$ and $\mathcal C$ be sets, let $\operatorname{lab}$ be a $\PV$-function that assigns to every $e\in\mathcal E$ a string $\operatorname{lab}(e)$, its \emph{label}, and let $\alpha,\beta\geq1$ be integers. Suppose that, for every label $\ell$, the following are computed uniformly from $\ell$:
\begin{enumerate}
\item a number $a_\ell$ and an injection $\{e\in\mathcal E:\operatorname{lab}(e)=\ell\}\hookrightarrow[a_\ell]$;
\item a set $\mathcal C_\ell\subseteq\mathcal C$ and a number $c_\ell$ with $\mathcal C_\ell\longleftrightarrow[c_\ell]$.
\end{enumerate}
Suppose moreover that a $\PV$-function $\operatorname{rec}$ recovers the label from the piece, that is, $\operatorname{rec}(c)=\ell$ for every label $\ell$ and every $c\in\mathcal C_\ell$, and that $\alpha\,a_\ell\leq\beta\,c_\ell$ for every label $\ell$. Then there is an injection $F:[\alpha]\times\mathcal E\hookrightarrow[\beta]\times\mathcal C$.
\end{lemma}

\begin{proof}
\emph{The map.} Let $(i,e)\in[\alpha]\times\mathcal E$, and let $\ell:=\operatorname{lab}(e)$. By~(i), $e$ has a number $j\in[a_\ell]$. The product coding turns the pair $(i,j)\in[\alpha]\times[a_\ell]$ into a number in $[\alpha a_\ell]$. Since $\alpha a_\ell\leq\beta c_\ell$, this number lies in $[\beta c_\ell]$, which the product coding and~(ii) identify with $[\beta]\times\mathcal C_\ell$. Let $F(i,e)\in[\beta]\times\mathcal C_\ell\subseteq[\beta]\times\mathcal C$ be the resulting pair.

\emph{The inverse.} Given $(k,c)\in[\beta]\times\mathcal C$, put $\ell:=\operatorname{rec}(c)$, and undo the steps above: invert the identification $[\beta c_\ell]\longleftrightarrow[\beta]\times\mathcal C_\ell$, decode the resulting number as a pair $(i,j)\in[\alpha]\times[a_\ell]$, and invert~(i) to obtain $e$. Let $G(k,c):=(i,e)$, and let $G(k,c)$ be undefined if one of these steps fails. If $(k,c)=F(i,e)$, then $c\in\mathcal C_\ell$ for $\ell=\operatorname{lab}(e)$, so $\operatorname{rec}(c)=\operatorname{lab}(e)$, and each step of $G$ undoes the corresponding step of $F$. Hence $G(F(i,e))=(i,e)$, so $F$ is injective. The range of $F$ consists of the pairs $(k,c)$ for which $G(k,c)$ is defined and $F(G(k,c))=(k,c)$, and $G$ is the inverse of $F$ on its range. All these maps are $\PV$-functions, and $\PVO$ proves these properties.
\end{proof}

\subsection{Proof of \texorpdfstring{\Cref{thm:LLL-in-APC}}{the main theorem}}\label{subsec:apc-main}

\begin{proposition}[Failure compression]
\label{lem:failure-compression}
Assume $m\geq1$, and put $Z:=[\kappa]\times\A\times\Omega_{\mathrm{coin}}$. Then there is a $\PV$-function $F$, which also takes the instance as an input, such that $\PVO$ proves it is an injection:
\[
  F:[4]\times Z\times\operatorname{Fail}_H\hookrightarrow Z\times\Omega_H.
\]
\end{proposition}
\begin{proof}
Apply \Cref{lem:apc-union} with the following data.
\begin{itemize}
\item $\mathcal E:=[H]\times\operatorname{Fail}_H$, with label $\operatorname{lab}(t,R):=\sigma_t(R)$.
\item For~(i): if $\sigma_t(R)=\sigma$, then $R$ passes $\sigma$, $|V(\sigma)|\leq t\leq H$ by \Cref{lem:full-witness-passes}, and $t$ is determined by $R$ and $\sigma$. So \Cref{lem:apc-pass-coding} gives an injection into $[b_\sigma]$ where $b_\sigma\leq Y(\sigma)|\Omega_H|$.
\item For~(ii): $\mathcal C$ is the set of transcripts, and $\mathcal C_\sigma$ and $c_\sigma$ are as in \Cref{lem:apc-transcripts}. The function $\operatorname{rec}$ runs the generation, which returns $\sigma$ on every element of $\mathcal C_\sigma$.
\item $\alpha:=|\Omega_{\mathrm{coin}}|$ and $\beta:=\kappa|\Omega_H|$. Then
\[
  \alpha\,b_\sigma\leq|\Omega_{\mathrm{coin}}|\,Y(\sigma)\,|\Omega_H|\leq\kappa\,|\Omega_H|\,c_\sigma=\beta\,c_\sigma.
\]
\end{itemize}
This gives an injection $\Omega_{\mathrm{coin}}\times[H]\times\operatorname{Fail}_H\hookrightarrow[\kappa]\times\Omega_H\times\A\times\Omega_{\mathrm{coin}}$. Since $H=4m\kappa$, we have $[H]\cong[4]\times[\kappa]\times\A$. Rearranging the factors, the domain is $[4]\times Z\times\operatorname{Fail}_H$ and the codomain is $Z\times\Omega_H$.
\end{proof}

\begin{proof}[Proof of \Cref{thm:LLL-in-APC}]
We argue in $\APC$. If $m=0$, the theorem is trivial. Assume $m\geq1$, let $F$ be the restriction of the injection of \Cref{lem:failure-compression} to $[2]\times Z\times\operatorname{Fail}_H$, and let $J$ be its inverse on its image. Put $N:=\kappa m\,|\Omega_{\mathrm{coin}}|\,|\Omega_H|$, the size of $Z\times\Omega_H$, and let
\[
  \phi:Z\times\Omega_H\longleftrightarrow [N],
  \qquad
  \psi:[2]\times Z\times\Omega_H\longleftrightarrow [2N]
\]
be the product codings. Define $g:[N]\to [2N]$ by $g(z):=\psi(J(\phi^{-1}(z)))$ if $\phi^{-1}(z)$ lies in the image of $F$, and $g(z):=1$ otherwise.

By $\mathsf{dWPHP}(\PV)$, there is $z^*\in [2N]$ outside the range of $g$. Write $\psi^{-1}(z^*)=(b^*,w^*,R^*)$. If $R^*\in\operatorname{Fail}_H$, then $z:=\phi(F(b^*,w^*,R^*))$ satisfies $g(z)=z^*$, which is impossible. Hence $R^*\notin\operatorname{Fail}_H$, and by~\eqref{eq:failure-equivalence} the run of \Cref{alg:mt} on $T_{R^*}$ returns a good assignment.
\end{proof}

\begin{corollary}\label{cor:lossycode}
The search problem of finding a good assignment for an encoded LLL instance satisfying the LLL condition is deterministic polynomial-time many-one reducible to a single instance of $\mathsf{LossyCode}$. Consequently, it belongs to $\mathsf{FLOSSY}$.
\end{corollary}

\begin{proof}
Let $F:[4]\times Z\times\operatorname{Fail}_H\hookrightarrow Z\times\Omega_H$ be the injection of \Cref{lem:failure-compression}, let $J$ be its inverse on its image, put $N:=\kappa m\,|\Omega_{\mathrm{coin}}|\,|\Omega_H|$, and let
\[
  \phi:Z\times\Omega_H\longleftrightarrow[N],
  \qquad
  \psi:[4]\times Z\times\Omega_H\longleftrightarrow[4N]
\]
be the product codings. All of these are computed from the instance in polynomial time. Choose $n$ with $2^n\leq4N<2^{n+1}$, so that $2^{n-1}>N$. We identify $x\in\{0,1\}^n$ with the element $1+\sum_i x_i2^i$ of $[2^n]\subseteq[4N]$, and $y\in\{0,1\}^{n-1}$ with $1+\sum_iy_i2^i\in[2^{n-1}]$, which contains $[N]$. For $x\in\{0,1\}^n$, let $R_x$ be the table component of $\psi^{-1}(x)$. Define circuits $C:\{0,1\}^n\to\{0,1\}^{n-1}$ and $D:\{0,1\}^{n-1}\to\{0,1\}^n$ by
\[
  C(x):=
  \begin{cases}
    \phi\bigl(F(\psi^{-1}(x))\bigr), & R_x\in\operatorname{Fail}_H,\\
    1, & \text{otherwise},
  \end{cases}
\]
and
\[
  D(y):=
  \begin{cases}
    \psi\bigl(J(\phi^{-1}(y))\bigr), & \text{if this is defined and at most }2^n,\\
    1, & \text{otherwise}.
  \end{cases}
\]
Here $\psi(J(\phi^{-1}(y)))$ is defined when $y\leq N$ and $\phi^{-1}(y)$ lies in the image of $F$. Both circuits are computed from the instance in polynomial time. If $R_x\in\operatorname{Fail}_H$, then $D(C(x))=x$. Hence every solution $x$ of the $\mathsf{LossyCode}$ instance $(C,D)$, that is, every $x$ with $D(C(x))\neq x$, satisfies $R_x\notin\operatorname{Fail}_H$, and running \Cref{alg:mt} on $T_{R_x}$ gives a good assignment by~\eqref{eq:failure-equivalence}.
\end{proof}

\section{General Moser--Tardos in \texorpdfstring{$\APCtwo$}{APC2}}
\label{sec:apc2-moser-tardos}
\Cref{thm:LLL-in-APC} assumes the conditional-probability circuit $\CP$ of \Cref{def:cp}. In \Cref{sec:apc-proof}, this circuit is used only to state the LLL condition~\eqref{eq:apc-lll-condition} and, in \Cref{lem:apc-local-coding}, to number the bad local samples $\Omega_A^{\mathrm{bad}}$ exactly. Without $\CP$, these sets have to be counted approximately. The approximate counting available in $\APC$~\cite{Jer07} estimates the size of a set $X\subseteq[M]$ only up to an additive error that is polynomially small relative to $M$. For $X=\Omega_A^{\mathrm{bad}}$ and $M=M_A$, this error may exceed $x'_AM_A$, since $x'_A$ may be exponentially small. We therefore use Je\v{r}\'{a}bek's approximate counting by hashing~\cite{jevrabek2009approximate}, whose error is relative to the size of the counted set, in order to resolve this issue and prove the \emph{general} Moser--Tardos theorem, that is, the Moser--Tardos theorem for bad events that are given only by their indicator circuits $\Bad_A$.

\paragraph{Counting by hashing.} The idea goes back to Sipser. Suppose that a set $X$ of strings has at most $s$ elements, and hash $X$ by a random linear map $x\mapsto Ax$ over $\mathbb F_2$ with somewhat more than $\log_2 s$ output bits. Then most elements of $X$ are \emph{separated}, that is, no other element of $X$ has the same hash value. A few independent random maps $A_1,\ldots,A_t$ therefore separate every element of $X$ by at least one of them. Conversely, such maps inject $X$ into $t$ copies of the range, which bounds $|X|$ from above up to a factor of about $t$. Applying the same to a Cartesian power $X^c$ makes this factor negligible. For $X\subseteq[M]$, a number $s\geq0$, and $\varepsilon$ with $\varepsilon^{-1}$ polynomially bounded, we write
\[
X\precsim_\varepsilon s
\]
if, for $c:=12|S|\lceil\varepsilon^{-1}\rceil^2$ and $t:=|S^c|+1$ with some $0<S\leq s$, there are $t$ matrices $A_1,\ldots,A_t$ over $\mathbb F_2$ with $t$ rows each, such that every element of $X^c$ is separated from the other elements of $X^c$ by some $A_i$. Here $|S|$ is the binary length of $S$, so each $A_i$ hashes $X^c$ into $\{0,1\}^t$, a set of more than $S^c$ elements. Allowing any $S\leq s$ makes $\precsim_\varepsilon$ monotone in $s$. Finally, $X\precsim_\varepsilon0$ means $X=\emptyset$. This is~\cite[Definition~3.1]{jevrabek2009approximate}, applied to the set $\{x-1:x\in X\}$ of numbers below $M$. In the standard model, $|X|\leq s$ implies $X\precsim_\varepsilon s$, by the union bound sketched above.

Je\v{r}\'{a}bek~\cite{jevrabek2009approximate} develops this notion in the theory
\[
\APCtwo:=\Ttwo+\mathsf{dWPHP}(\PVtwo).
\]
Here $\PVtwo$-functions are the polynomial-time functions with an $\mathsf{NP}$ oracle ($\mathrm{FP}^{\mathrm{NP}}$ in the standard model), which can be introduced in $\Ttwo$ by definitions, and $\mathsf{dWPHP}(\PVtwo)$ is the dual weak pigeonhole principle for $\PVtwo$-functions: no $\PVtwo$-function maps $[N]$ onto $[2N]$. He shows that, in $\APCtwo$, $X\precsim_\varepsilon s$ behaves like the statement $|X|\leq s$ up to a factor $1+\varepsilon$. 

The only consequence we need is \Cref{thm:apc2-counting} below: a set of approximate size at most $s$ can be numbered by an interval of length about $s$, just as \Cref{lem:apc-local-coding} numbers $\Omega_A^{\mathrm{bad}}$ exactly. Since $\APCtwo$ contains $\PVO$, all results of \Cref{sec:det-lll-pv,sec:apc-proof} that are proved in $\PVO$ also hold in $\APCtwo$.

\paragraph{The theorem.} We keep the notation of \Cref{sec:apc-proof}, which does not depend on $\CP$: the local samples $\Omega_A\supseteq\Omega_A^{\mathrm{bad}}$, with $|\Omega_A|=M_A$, and their product coding $\phi_A:\Omega_A\longleftrightarrow[M_A]$; the numbers $\kappa=\lceil S\rceil$ and $H=4m\kappa$; the tables $R\in\Omega_H$; and the set $\operatorname{Fail}_H$.  We also use the notation $f:X\hookrightarrow Y$ and $X\longleftrightarrow Y$ of \Cref{sec:apc-proof} with $\PVtwo$ in place of $\PV$ and $\APCtwo$ in place of $\PVO$. 

Put
\[
\varepsilon:=\frac1{2H},
\qquad
\eta:=\frac{\varepsilon}{8}.
\]
By the padding convention, $\varepsilon^{-1}$ and $\eta^{-1}$ are polynomially bounded. For $X\subseteq\Omega_A$, we write $X\precsim_\eta s$ for $\phi_A(X)\precsim_\eta s$.

\begin{theorem}[General Moser--Tardos in $\APCtwo$]
\label{thm:apc2-moser-tardos}
$\APCtwo$ proves that every encoded LLL instance without a conditional-probability circuit, with a certificate $(x_A)_{A\in\A}$ satisfying
\begin{equation}
\label{eq:apc2-lll}
 \Omega_A^{\mathrm{bad}}\precsim_\eta\lfloor x'_AM_A\rfloor
 \qquad(A\in\A),
\end{equation}
has a good assignment:
\[
 \APCtwo\vdash\exists\rho\,\bigl(\domn(\rho)=\Pvars\ \wedge\
 \forall A\in\A\ \Bad_A(\rho)=0\bigr).
\]
\end{theorem}

Condition~\eqref{eq:apc2-lll} says that at most an $x'_A$ fraction of the local samples of $A$ is bad, as witnessed by hashing; it is the LLL condition stated without $\CP$. In the standard model, it follows from $\Pr[A]\leq x'_A$, as noted above. 

\paragraph{Proof overview.} The proof is the proof of \Cref{thm:LLL-in-APC}, with one change: the exact numbering of the bad local samples is replaced by an approximate one.
\begin{itemize}
\item \Cref{subsec:apc2-local} replaces \Cref{lem:apc-local-coding} by an injection of $\Omega_A^{\mathrm{bad}}$ into an interval of length at most $(1+\varepsilon)x'_AM_A$ (\Cref{thm:apc2-counting}). This is the only place where counting by hashing is used.
\item \Cref{subsec:apc2-proof} adapts \Cref{lem:apc-pass-coding}: over a witness with at most $H$ vertices, the relative errors accumulate to a factor $(1+\varepsilon)^H\leq2$ (\Cref{lem:apc2-pass-coding}). The rest of the proof of \Cref{thm:LLL-in-APC} goes through with $\PVtwo$-functions. The factor $2$ is absorbed by the second bit of compression in \Cref{lem:failure-compression}, so $H$ is the same as in \Cref{sec:apc-proof}.
\end{itemize}

\subsection{Numbering the bad samples approximately}\label{subsec:apc2-local}

The following theorem replaces \Cref{lem:apc-local-coding}. It is the only result about counting by hashing that we use.

\begin{theorem}[Approximate numbering~\cite{jevrabek2009approximate}]
\label{thm:apc2-counting}
$\APCtwo$ proves the following. Let $(X_k)_{k\in[m]}$ be a family of sets $X_k\subseteq[M_k]$ whose membership is decided by a $\PV$-function of $k$ and $x$, let $(B_k)_{k\in[m]}$ be numbers, and let $\varepsilon^{-1}$ be polynomially bounded. If $X_k\precsim_{\varepsilon/8}B_k$ for every $k\in[m]$, then there are numbers $\widetilde b_k\leq(1+\varepsilon)B_k$ and $\PVtwo$-functions, uniform in $k$,
\[
 \rank_k:X_k\hookrightarrow[\widetilde b_k],
 \qquad
 \unrank_k:[\widetilde b_k]\longrightarrow X_k,
\]
such that $\unrank_k(\rank_k(x))=x$ for every $x\in X_k$.
\end{theorem}

\begin{proof}
    \emph{Numbering a single set.} Let $X$ be one of the sets, and put $\delta:=\varepsilon/2$. By~\cite[Theorem~3.21]{jevrabek2009approximate}, there are numbers $s\leq\widetilde b\leq(1+\delta)s$ and $\PVtwo$-functions
\[
  \rank:X\to[\widetilde b],
  \qquad
  \unrank:[\widetilde b]\to X,
  \qquad
  g:X\to[s],
\]
such that $\unrank(\rank(x))=x$ for every $x\in X$, and $g$ is onto, with a $\PVtwo$-right inverse. In particular, $\rank$ is injective, and its range is the $\PVtwo$-decidable set of all $z\in[\widetilde b]$ with $\rank(\unrank(z))=z$. So $\rank$ and $\unrank$ number $X$ by an interval of length $\widetilde b$, and it remains to show that $\widetilde b$ is not much larger than $B$.

\emph{Comparing with the bound $B$.} Put $B':=\lfloor(1+\varepsilon/8)B\rfloor$. By~\cite[Theorem~3.8]{jevrabek2009approximate}, the hypothesis $X\precsim_{\varepsilon/8}B$ gives, for some $c>0$, a $\PVtwo$-surjection
\[
  [B']^c\twoheadrightarrow X^c.
\]
Composing it with the $c$-th power of $g$ gives a $\PVtwo$-surjection
\[
  [B']^c\twoheadrightarrow[s]^c.
\]
Suppose that $s>(1+\varepsilon/8)B'$. Then $[s]^c$ is larger than $[B']^c$ by a factor greater than $(1+\varepsilon/8)^{c}$, and a suitable power of this surjection maps an interval onto one at least twice as long. This contradicts $\mathsf{dWPHP}(\PVtwo)$. Hence $s\leq(1+\varepsilon/8)^2B$, and since $\varepsilon<1$,
\[
  \widetilde b\leq(1+\varepsilon/2)\,s\leq(1+\varepsilon/8)^2(1+\varepsilon/2)\,B\leq(1+\varepsilon)\,B.
\]

\emph{Uniformity.} All functions in the proof of~\cite[Theorem~3.21]{jevrabek2009approximate} are defined explicitly from one predicate, which bounds the approximate sizes of the sets $X\cap[u,v)$ for all intervals at once. That predicate is provided by~\cite[Lemma~3.14]{jevrabek2009approximate}, which applies to any family of sets indexed by a parameter. Applying it to the family of sets $X_k\cap[u,v)$, indexed by $k$, $u$ and $v$, makes the whole construction uniform in $k$. The one exception is the case of small sets, where~\cite{jevrabek2009approximate} uses an explicit list of the elements; for our family, such lists are computed uniformly in $k$ by a $\PVtwo$-function, which finds the elements one by one by binary search with the $\mathsf{NP}$ oracle.
\end{proof}

We apply \Cref{thm:apc2-counting} to the family $(\phi_A(\Omega_A^{\mathrm{bad}}))_{A\in\A}$, with $B_A:=\lfloor x'_AM_A\rfloor$. By~\eqref{eq:apc2-lll}, this gives numbers $\widetilde b_A\leq(1+\varepsilon)x'_AM_A$ and $\PVtwo$-functions $\rank_A:\Omega_A^{\mathrm{bad}}\hookrightarrow[\widetilde b_A]$ and $\unrank_A$ with $\unrank_A\circ\rank_A=\mathrm{id}$, uniform in $A$. They take over the role of the maps of \Cref{lem:apc-local-coding}, except that $\rank_A$ is now only injective and $\widetilde b_A$ exceeds $x'_AM_A$ by a factor of up to $1+\varepsilon$.

\subsection{Proof of \texorpdfstring{\Cref{thm:apc2-moser-tardos}}{the main theorem}}\label{subsec:apc2-proof}

\begin{lemma}[Tables passing a witness, approximately]
\label{lem:apc2-pass-coding}
Assume~\eqref{eq:apc2-lll}. Then $\APCtwo$ proves the following. Let $\sigma$ be an admissible full witness tree with $|V(\sigma)|\leq H$, let $\mathrm{Free}_\sigma$ be as in \Cref{lem:apc-pass-coding}, and put
\[
  \widetilde b_\sigma:=\Bigl(\prod_{v\in V(\sigma)}\widetilde b_{[v]}\Bigr)\Lambda^{|\mathrm{Free}_\sigma|}.
\]
Then $\{R\in\Omega_H:\Pass(\sigma,T_R)\}\hookrightarrow[\widetilde b_\sigma]$, and $\widetilde b_\sigma\leq2\,Y(\sigma)\,|\Omega_H|$.
\end{lemma}

\begin{proof}
We argue in $\APCtwo$. The proof of \Cref{lem:apc-pass-coding} applies with the maps $\rank_{[v]}$ and $\unrank_{[v]}$ above. A table still splits into the local samples $\omega_v(R)$, $v\in V(\sigma)$, and its entries in the free cells, and $\Pass(\sigma,T_R)$ holds if and only if every $\omega_v(R)$ is bad. Numbering each $\omega_v(R)$ by $\rank_{[v]}$ and combining the numbers with the free entries by the product coding gives an injection into $[\widetilde b_\sigma]$. Its range consists of the codes whose component for each vertex $v$ lies in the range of $\rank_{[v]}$, and on this range its inverse applies the maps $\unrank_{[v]}$.

For the bound, let $k:=|V(\sigma)|\leq H$. Since $|\Omega_H|=\bigl(\prod_vM_{[v]}\bigr)\Lambda^{|\mathrm{Free}_\sigma|}$ and $\widetilde b_{[v]}\leq(1+\varepsilon)x'_{[v]}M_{[v]}$,
\[
  \widetilde b_\sigma
  \leq
  (1+\varepsilon)^k\Bigl(\prod_{v\in V(\sigma)}x'_{[v]}\Bigr)|\Omega_H|
  =
  (1+\varepsilon)^k\,Y(\sigma)\,|\Omega_H|.
\]
Finally, $(1+\varepsilon)^k\leq1+2k\varepsilon\leq2$, by induction on $k\leq H$: by the choice of $\varepsilon$, if $(1+\varepsilon)^k\leq1+2k\varepsilon$ and $k<H$, then $(1+\varepsilon)^{k+1}\leq1+(2k+1)\varepsilon+2k\varepsilon^2\leq1+2(k+1)\varepsilon$, since $2k\varepsilon\leq1$.
\end{proof}

\begin{proof}[Proof of \Cref{thm:apc2-moser-tardos}]
We argue in $\APCtwo$. If $m=0$, the theorem is trivial, so assume $m\geq1$.

\emph{Failure compression.} We repeat the proof of \Cref{lem:failure-compression}. \Cref{lem:apc-union} holds with $\PVtwo$ in place of $\PV$, since its proof only composes the given maps. We apply it with the same data, except that \Cref{lem:apc2-pass-coding} now provides the injection into $[\widetilde b_\sigma]$ in~(i), and $\beta:=2\kappa|\Omega_H|$ is twice as large. With $\alpha=|\Omega_{\mathrm{coin}}|$ and \Cref{lem:apc-transcripts},
\[
  \alpha\,\widetilde b_\sigma\leq2\,|\Omega_{\mathrm{coin}}|\,Y(\sigma)\,|\Omega_H|\leq2\kappa\,|\Omega_H|\,c_\sigma=\beta\,c_\sigma.
\]
This gives a $\PVtwo$-injection $\Omega_{\mathrm{coin}}\times[H]\times\operatorname{Fail}_H\hookrightarrow[2\kappa]\times\Omega_H\times\A\times\Omega_{\mathrm{coin}}$. Since $[H]\cong[4]\times[\kappa]\times\A$, rearranging the factors as in \Cref{lem:failure-compression} gives a $\PVtwo$-injection
\[
  F:[4]\times Z\times\operatorname{Fail}_H\hookrightarrow[2]\times Z\times\Omega_H,
  \qquad
  Z=[\kappa]\times\A\times\Omega_{\mathrm{coin}}.
\]
Compared with \Cref{lem:failure-compression}, one of the two bits of compression has been spent on the approximation: that is the factor $2$ of \Cref{lem:apc2-pass-coding} which reappears as the factor $[2]$ on the right-hand side of $F$.

\emph{Conclusion.} We finish as in the proof of \Cref{thm:LLL-in-APC}. Let $J$ be the inverse of $F$ on its image, put $N:=\kappa m\,|\Omega_{\mathrm{coin}}|\,|\Omega_H|$, and let
\[
  \phi:[2]\times Z\times\Omega_H\longleftrightarrow[2N],
  \qquad
  \psi:[4]\times Z\times\Omega_H\longleftrightarrow[4N]
\]
be the product codings. Define $g:[2N]\to[4N]$ by $g(z):=\psi(J(\phi^{-1}(z)))$ if $\phi^{-1}(z)$ lies in the image of $F$, and $g(z):=1$ otherwise. This is a $\PVtwo$-function, so by $\mathsf{dWPHP}(\PVtwo)$ there is $z^*\in[4N]$ outside its range. Write $\psi^{-1}(z^*)=(b^*,w^*,R^*)$. If $R^*\in\operatorname{Fail}_H$, then $z:=\phi(F(b^*,w^*,R^*))$ satisfies $g(z)=z^*$, which is impossible. Hence $R^*\notin\operatorname{Fail}_H$, and by~\eqref{eq:failure-equivalence} the run of \Cref{alg:mt} on $T_{R^*}$ returns a good assignment.
\end{proof}

\section{The deterministic Moser--Tardos algorithm in \texorpdfstring{$\PVO$}{Lovász Local Lemma with slack in PV1}}
\label{sec:det-mt-pv}
In this section, we formalise the deterministic variant of the
Moser--Tardos argument~\cite{MT10} in $\PVO$, for fixed dependency degree and fixed multiplicative slack.
Fix integers $d\geq 0$ and $r\geq 2$. Assume
\begin{equation}
\label{eq:det-mt-degree}
  |\Gamma(A)|\leq d\qquad(A\in\A)
\end{equation}
and the multiplicative-slack condition
\begin{equation}
\label{eq:det-mt-slack}
  \CP(A,\emptyset)
  \leq
  \left(1-\frac1r\right)
  x_A\prod_{B\in\Gamma(A)}(1-x_B)
  =\left(1-\frac1r\right)x'_A
  \qquad(A\in\A).
\end{equation}

This section proves the following theorem.

\begin{theorem}[Deterministic Moser--Tardos in $\PVO$]
\label{thm:det-mt-pv}
For every fixed standard $d\geq0$ and $r\geq2$, $\PVO$ proves that every
encoded LLL instance satisfying~\eqref{eq:det-mt-degree} and
\eqref{eq:det-mt-slack} has a good assignment:
\[
  \PVO\vdash
  \exists\rho\,
  \bigl(
    \domn(\rho)=\Pvars
    \ \wedge\
    \forall A\in\A\,\Bad_A(\rho)=0
  \bigr).
\]
Moreover, the witnessing assignment is produced by a $\PV$-function.
\end{theorem}

\paragraph{Proof overview.}
The proof follows the plan of \Cref{sec:det-lll-pv}: we construct a sampling table $T^*$ by the method of conditional expectations, and show that \Cref{alg:mt} succeeds on it. The two arguments differ in the mechanism that makes the family of witnesses to be avoided small. Here the ordinary full witness trees (\Cref{subsec:pwt}), with the table check of \Cref{def:full-check}, suffice, and the window of forbidden weights is replaced by a window of sizes: the \emph{critical} witnesses are the admissible full witnesses $\sigma$ with $u\leq|V(\sigma)|\leq(d+1)u$, where $u=O(\log m)$.
\begin{itemize}
\item \Cref{subsec:det-mt-critical} fixes the parameters. The fixed degree bound makes the critical witnesses polynomially many and explicitly enumerable (\Cref{lem:det-mt-enumeration}).
\item \Cref{subsec:det-mt-range} proves the range lemma: if a full witness with at least $u$ vertices occurs in a run, then so does a critical one.
\item \Cref{subsec:det-mt-table} constructs $T^*$. The multiplicative slack makes the probability that a witness $\sigma$ passes the table check of a random table at most $\alpha^{|V(\sigma)|}\widetilde Y(\sigma)$, so by the mass bound for full witnesses (\Cref{lem:full-witness-mass}) the expected number of critical witnesses that pass is below $1/2$.
\item \Cref{subsec:det-mt-main} combines these steps: on $T^*$ every occurring witness has fewer than $u$ vertices, which bounds the run.
\end{itemize}
Compared with \Cref{sec:det-lll-pv}, the fixed degree bound replaces the exponent slack: it is what makes the critical family polynomial, while the multiplicative slack makes large witnesses exponentially unlikely. The degree bound is used only in \Cref{lem:det-mt-enumeration,lem:det-mt-range}. Thus \Cref{sec:det-lll-pv} removes the fixed-degree assumption at the cost of exponent slack, and \Cref{sec:apc-proof} removes the slack at the cost of the dual weak pigeonhole principle.

\subsection{Critical witnesses}\label{subsec:det-mt-critical}

We first make the standard normalisation that keeps the witness weights bounded
away from $1$.  Let
\[
  \alpha:=1-\frac{1}{2r},
  \qquad
  \widetilde x_A:=\alpha x_A,
  \qquad
  \widetilde x'_A:=
  \widetilde x_A
  \prod_{B\in\Gamma(A)}(1-\widetilde x_B).
\]
Then $\widetilde x_A\leq\alpha<1$, and $\PVO$ proves
\begin{equation}
\label{eq:det-mt-normalized-slack}
  \CP(A,\emptyset)\leq \alpha\widetilde x'_A.
\end{equation}
Indeed,
$1-1/r\leq\alpha^2$ and
$1-\widetilde x_B\geq1-x_B$, so
\[
  \left(1-\frac1r\right)x'_A
  \leq
  \alpha^2x_A\prod_{B\in\Gamma(A)}(1-\widetilde x_B)
  =\alpha\widetilde x'_A.
\]
Since $1-\widetilde x_A\geq1-\alpha=1/(2r)$, we also have
\begin{equation}
\label{eq:det-mt-ratio-bound}
  \sum_{A\in\A}\frac{\widetilde x_A}{1-\widetilde x_A}
  \leq 2rm.
\end{equation}
For a full witness $\sigma$, let 
\[
  \widetilde Y(\sigma):=
  \prod_{v\in V(\sigma)}\widetilde x'_{[v]}.
\]
The proof of \Cref{lem:full-witness-mass} is uniform in the certificate, and
therefore applies to the numbers $(\widetilde x_A)_{A\in\A}$.  Thus, for every
finite list $L_A$ of pairwise distinct proper full witnesses rooted at $A$, we have
\begin{equation}
\label{eq:det-mt-finite-branch-bound}
  \sum_{\sigma\in L_A}\widetilde Y(\sigma)
  \leq \frac{\widetilde x_A}{1-\widetilde x_A}.
\end{equation}
This is the bounded substitute for the infinite Galton--Watson summation in the
usual presentation of the Moser--Tardos proof.

For $m\geq1$, set
\begin{equation}
\label{eq:det-mt-u}
  u:=2r\bigl(|m|+|r|+2\bigr),
  \qquad
  h:=(d+1)u,
\end{equation}
where $|m|$ and $|r|$ denote binary lengths, so that $m<2^{|m|}$ and $r<2^{|r|}$. Bernoulli's inequality gives $\alpha^{2r}=(1-1/(2r))^{2r}\leq1/2$, exactly as for $(1-1/g)^g\leq1/2$ in \Cref{subsec:pwt}. Hence $\alpha^u\leq2^{-(|m|+|r|+2)}<1/(4rm)$, that is,
\begin{equation}
\label{eq:det-mt-tail-small}
  2rm\alpha^u<\frac12.
\end{equation}
Let $\mathcal L$ be the canonical list of all admissible full witness trees
$\sigma$, with arbitrary root label, satisfying
\begin{equation}
\label{eq:det-mt-critical-range}
  u\leq |V(\sigma)|\leq h=(d+1)u.
\end{equation}

\begin{lemma}[Polynomial enumeration]
\label{lem:det-mt-enumeration}
For fixed $d$ and $r$, the list $\mathcal L$ is computable by a $\PV$-function,
and $\PVO$ proves that it has polynomial length.
\end{lemma}

\begin{proof}
At every vertex labelled by $A$, a proper witness has at most $d+1$ possible
child labels, namely the members of $\GammaP(A)$.  Use the $\prec_{\A}$-order on the
events to index these child slots and encode a tree in breadth-first order by
its root label together with at most $(d+1)h$ child-presence bits.  We enumerate
all such codes, retain exactly the canonical codes of admissible trees, and
then test~\eqref{eq:det-mt-critical-range}.
The number of candidates is at most
\[
  m\,2^{(d+1)h}
  =m\,\bigl(2^{|m|+|r|+2}\bigr)^{2r(d+1)^2}
  \leq m\,(16rm)^{2r(d+1)^2}.
\]
Because $d$ and $r$ are fixed standard integers, the final exponent is fixed.
All structural tests are bounded scans of trees of $O(|m|)$ vertices.  Hence
the enumeration is a $\PV$-function and its polynomial bound is provable in
$\PVO$.
\end{proof}

\subsection{Range lemma}\label{subsec:det-mt-range}

The following is the finite range lemma of Moser and Tardos, in the form needed below. As in \Cref{subsec:range}, we work inside a fixed event log. For a position $t\leq L$, let $\sigma_t$ denote the full witness obtained from $W(t,\vbl(C(t)))$ by relabelling its root by $C(t)$.

\begin{lemma}[Moser--Tardos range lemma]
\label{lem:det-mt-range}
$\PVO$ proves the following. Let $C(1),\ldots,C(L)$ be an event log. If $|V(\sigma_t)|\geq u$ for some $t\leq L$, then there is $t'\leq L$ such that
\[
  u\leq |V(\sigma_{t'})|\leq(d+1)u.
\]
\end{lemma}

\begin{proof}
We argue in $\PVO$. Among the positions $t$ with $|V(\sigma_t)|\geq u$, choose one for which $|V(\sigma_t)|$ is least, and suppose, towards a contradiction, that $|V(\sigma_t)|>(d+1)u$. Let $A:=C(t)$ and $E:=\StepSet(t,\vbl(A))$.

By \Cref{lem:full-witness-passes}, $\sigma_t$ is admissible, hence proper, so the labels of the children of its root are distinct elements of $\GammaP(A)$, so by~\eqref{eq:det-mt-degree} the root has at most $d+1$ children. Every nonroot vertex lies in the subtree of exactly one child of the root. Hence some child $w$ has a subtree with at least $(|V(\sigma_t)|-1)/(d+1)\geq u$ vertices. Let $b:=s(w)$ and $B:=C(b)$, and write $E':=\StepSet(b,\vbl(B))$.

\emph{$\sigma_b$ is large.} Let $y$ be a proper descendant of $w$, with parent $p$. The parent is created before $y$ in the backward scan, so $s(y)<s(p)\leq b$, and $C(s(y))\sim C(s(p))$. By bounded induction on the depth of $y$ below $w$, $s(y)\in E'$: if $p=w$, then $\vbl(C(s(y)))$ meets $\vbl(B)$; otherwise $s(p)\in E'$ by the induction hypothesis. In both cases the selection rule (\Cref{lem:selection-rule}) gives $s(y)\in E'$. Hence $|V(\sigma_b)|=1+|E'|$ is at least the size of the subtree of $w$, and so $|V(\sigma_b)|\geq u$.

\emph{$\sigma_b$ is smaller than $\sigma_t$.} Since $b\in E$, the first direction of the proof of \Cref{lem:unique-root-child}, which does not use that the root has a unique child, gives $E'\subseteq\{s\in E:s<b\}$. Since $b\in E$ itself is not in $E'$, we get $|V(\sigma_b)|=1+|E'|\leq|E|<|V(\sigma_t)|$.

Thus $u\leq|V(\sigma_b)|<|V(\sigma_t)|$, contradicting the choice of $t$.
\end{proof}

\subsection{A good table by conditional expectations}\label{subsec:det-mt-table}

As in \Cref{subsec:good-table}, we construct the table by the method of conditional expectations, now for the list $\mathcal L$ and sampling tables of height $h$.  For a partial table $F$ and
$\sigma\in\mathcal L$, define
\[
  \widetilde{\Phi}(\sigma,F):=
  \prod_{v\in V(\sigma)}
  \CP([v],\rho^F_{\sigma,v}),
  \qquad
  \Phi(F):=\sum_{\sigma\in\mathcal L}\widetilde{\Phi}(\sigma,F),
\]
where $\rho^F_{\sigma,v}$ is defined as in \Cref{def:partial-table}, with the cells $\cell_\sigma(v,i)$ of \Cref{def:full-check}, now for every $v\in V(\sigma)$ including the root.  Since $\sigma$ is admissible, its
vertex--variable pairs use distinct table cells, by \Cref{lem:cell-injective}, which applies to full witnesses as noted after \Cref{def:full-check}.

\begin{lemma}[Critical-witness potential]
\label{lem:det-mt-potential}
$\PVO$ proves:
\begin{enumerate}
\item $\Phi(\emptyset)<1/2$;
\item if $(i,j)$ is an unfilled cell, then
\[
  \Phi(F)
  =\sum_{a<d_i}\mu_i(a)
  \Phi\bigl(F\cup\{(i,j)=a\}\bigr).
\]
Consequently, the least minimising value of the cell does not increase
$\Phi$.
\end{enumerate}
\end{lemma}

\begin{proof}
For $\sigma\in\mathcal L$, multiplying
\eqref{eq:det-mt-normalized-slack} over its vertices gives
\[
  \widetilde{\Phi}(\sigma,\emptyset)
  =\prod_{v\in V(\sigma)}\CP([v],\emptyset)
  \leq
  \alpha^{|V(\sigma)|}\widetilde Y(\sigma)
  \leq \alpha^u\widetilde Y(\sigma).
\]
Partition $\mathcal L$ by its root label and apply
\eqref{eq:det-mt-finite-branch-bound}, then
\eqref{eq:det-mt-ratio-bound} and~\eqref{eq:det-mt-tail-small}:
\[
  \Phi(\emptyset)
  \leq
  \alpha^u
  \sum_{A\in\A}\frac{\widetilde x_A}{1-\widetilde x_A}
  \leq 2rm\alpha^u
  <\frac12.
\]

The averaging identity is proved exactly as \Cref{lem:table-potential}(ii), using that the cells of $\sigma$ are distinct.
\end{proof}

Let $T^*$ be the output of \Cref{alg:build_table_clear}, run with $\mathcal L$ in place of $\mathcal F$, table height $h$, and the potential of \Cref{lem:det-mt-potential}.  By \Cref{lem:det-mt-enumeration}, the
list $\mathcal L$ is polynomial-sized, every value of the potential is an exact
rational obtained from polynomially many $\CP$ evaluations, and the domains
are explicit.  Thus this construction is a $\PV$-function.

\begin{lemma}[No critical witness]
\label{lem:det-mt-no-critical}
$\PVO$ proves that $\neg\Pass(\sigma,T^*)$ holds for every $\sigma\in\mathcal L$.
\end{lemma}

\begin{proof}
Bounded induction over the cells gives
$\Phi(T^*)\leq\Phi(\emptyset)<1/2$.  Every check cell of a tree in
$\mathcal L$ has second coordinate less than $h$, so it is present in the
complete table.  Hence every factor in $\widetilde{\Phi}(\sigma,T^*)$ is $0$ or $1$, and
\[
  \Phi(T^*)
  =\bigl|\{\sigma\in\mathcal L:
        \Pass(\sigma,T^*)\}\bigr|.
\]
This is a nonnegative integer below $1/2$, so it is zero, as in the proof of \Cref{lem:avoid-forbidden}.
\end{proof}

\subsection{Proof of \texorpdfstring{\Cref{thm:det-mt-pv}}{the main theorem}}\label{subsec:det-mt-main}

We now have all the pieces in place.

\begin{proof}[Proof of \Cref{thm:det-mt-pv}]
We argue in $\PVO$. If $m=0$ the conclusion is immediate, so assume $m\geq1$.  Construct $T^*$ as
above, and run \Cref{alg:mt} on $T^*$ with table height $h=(d+1)u$ and
resampling bound
\[
  R:=nh+1.
\]

\emph{Every occurring full witness has fewer than $u$ vertices.} Otherwise, \Cref{lem:det-mt-range} gives a position $t'$ with $u\leq|V(\sigma_{t'})|\leq(d+1)u$. By \Cref{lem:full-witness-passes}, $\sigma_{t'}$ is admissible, so $\sigma_{t'}\in\mathcal L$, and $\Pass(\sigma_{t'},T^*)$ holds. This contradicts \Cref{lem:det-mt-no-critical}.

\emph{The table is never exhausted.} Suppose that the run returns $\bot$ at line~\ref{alg:mt:exhaust} of \Cref{alg:mt} at step $s$, because $t_i=h$ for some $P_i\in\vbl(C(s))$. By the pointer invariant (\Cref{lem:pointer-invariant}), there are $h\geq u$ positions $s'<s$ with $P_i\in\vbl(C(s'))$. Each of them meets the root set $\vbl(C(s))$, so it is selected by the selection rule, and $\sigma_s$ has more than $u$ vertices, contradicting the previous paragraph.

\emph{The resampling bound is never reached.} As in the proof of \Cref{thm: LLL in PV}, every step that does not return increases $\sum_it_i\leq nh$, so at most $nh<R$ steps resample.

Thus \Cref{alg:mt} returns a total assignment on which no bad event is true. For fixed $d,r$, both the
table construction and the run are $\PV$-functions, so their
composition supplies the required witness inside $\PVO$.
\end{proof}

\section{Parallel Lovász Local Lemma in \texorpdfstring{$\VNCtwo$}{VNC2}}
\label{sec:hh-vnc2}
We prove a parallel algorithmic form of the symmetric Lov\'asz Local Lemma in
$\VNCtwo$ for explicitly represented atomic bad events over independent fair
bits, under a fixed slack condition.  We formalise the deterministic parallel
construction of Haeupler and Harris, which replaces the $O(\log N)$ adaptive maximal independent set (MIS) computations in the parallel Moser--Tardos algorithm by a single MIS
computation on a graph of witness DAGs~\cite{HH17}.
We work in $\VNCtwo$ and its universal conservative extension $\VNCtwobar$ (\Cref{sec:preliminaries}). Every circuit family considered below is FO-uniform and consists of bounded-fan-in circuits of polynomial size and depth $O(\log^2 N)$. Since $\VNCtwo$ contains $\mathsf{VTC}^0$~\cite{CN10}, it can count the elements of explicitly given sets of polynomial size, and we use such counting freely.

\paragraph{Atomic instances.}
Fix integers $1\leq a\leq b$.
An input LLL instance $I$ of size $N$ specifies independent uniform Boolean variables
$\Pvars=\{P_1,\ldots,P_n\}$ and atomic bad events
$\A=\{A_1,\ldots,A_m\}$.
An event $A\in \A$ is represented by a nonempty set $S_A\subseteq[n]$ of variables and a bit string $\alpha_A\in\{0,1\}^{S_A}$ such that
\begin{equation}
\label{eq:hh-atomic}
  A\text{ occurs under assignment }\rho: \Pvars \rightarrow \{0,1\}
  \quad\Longleftrightarrow\quad
  \rho(P_i)=\alpha_A(i),\quad\forall i\in S_A.
\end{equation}
Such an instance is an LLL instance in the sense of \Cref{subsec:lllframework}, with $D_i=\{0,1\}$, uniform distributions, and $\vbl(A)=\{P_i:i\in S_A\}$. In particular, $A\sim B$ if and only if $S_A\cap S_B\ne\varnothing$, and $\Gamma(A)$ and $\GammaP(A)$ are as in \Cref{subsec:lllframework}; we list $\GammaP(A)$ in the order $\prec_{\A}$.
If $m=0$, every assignment is good, so we assume $m\geq1$ and define
\[
  d:=\max_{A\in\A}\bigl|\{B\in\A:B\sim A\}\bigr|,
  \qquad
  w:=\min_{A\in\A}|S_A|,
  \qquad
  p:=2^{-w}.
\]
Thus every event depends on at most $d-1$ other events, and $\Pr[A]=2^{-|S_A|}\leq p$. If $d=1$, the scopes are pairwise disjoint and every event can be avoided separately, so we also assume $d\geq2$. Define
\begin{equation}
\label{eq:hh-qd}
  q_d:=\frac1d\left(1-\frac1d\right)^{d-1}
      =\frac{(d-1)^{d-1}}{d^d}.
\end{equation}
We work with the slack condition
\begin{equation}
\label{eq:hh-slack}
  p^b d^a\leq q_d^b.
\end{equation}
Since $q_d\approx1/(ed)$, this is asymptotically the condition $epd^{1+a/b}\leq1$ of~\cite{HH17}.
Let $L:=\lceil\log_2 N\rceil$ and $L_d:=\lfloor\log_2 d\rfloor\geq1$, and set
\begin{equation}
\label{eq:hh-K}
  K:=b\left\lceil\frac{8L}{aL_d}\right\rceil.
\end{equation}
The table we construct will admit no compatible witness with at least $K$ vertices (\Cref{subsec:hh-table}).
Let $\operatorname{Avoids}(I,\rho)$ be the $\Sigma^B_0$ formula which states that $\rho$ is a well-formed assignment to the variables encoded by
$I$ and that every bad event encoded by $I$ is false under $\rho$.
This section proves the following theorem.

\begin{theorem}[Parallel LLL in $\VNCtwo$]
\label{thm:hh-vnc2}
Fix standard integers $1\leq a\leq b$. $\VNCtwo$ proves that every encoded atomic LLL instance $I$ over independent fair bits satisfying the slack condition~\eqref{eq:hh-slack} has a good assignment:
\[
\VNCtwo\vdash\exists\rho\;\operatorname{Avoids}(I,\rho).
\]
Moreover, such an assignment is computed by an $\FNCtwo$ function.
\end{theorem}

\paragraph{Proof overview.}
The plan is similar to the one of \Cref{sec:det-lll-pv,sec:det-mt-pv}: we fix a resampling table $R$ in advance and choose it so that no large witness of a resampling history is compatible with it. Two features of the parallel setting change the details. First, the witnesses are \emph{witness DAGs} rather than trees: they record the resampling histories of the parallel algorithm, and can be merged when they are consistent. Second, the method of conditional expectations fixes the table cell by cell, which is inherently sequential. Instead, we search a polynomial-size family of approximately independent tables in parallel, and the union bound only has to hold up to a small additive error. The proof is organised as follows.
\begin{itemize}
\item \Cref{subsec:hh-wd} defines witness DAGs, their consistency and merges, and shows that every large compatible collectible WD has a compatible prefix of size in a critical interval $[K,2K]$ (\Cref{lem:hh-wd-operations}).
\item \Cref{subsec:hh-coding} codes the collectible WDs of size $t$ by integers below $4m(4d)^t$ and proves the mass bound $\sum_G q_d^{|G|}\leq4m$ for CWDs with at most $2K$ vertices (\Cref{lem:hh-cwd-coding}). Since these CWDs are small, the recursive argument of Moser and Tardos can be carried out directly in $\VNCtwobar$, over the polynomially many small witness trees.
\item \Cref{subsec:hh-field} constructs explicit finite fields of polynomial size (\Cref{lem:hh-field}), whose pairs of elements serve as the seeds for derandomising both the selection of the resampling table and the
maximal independent set computation.
\item \Cref{subsec:hh-table} selects a table admitting no compatible collectible WD of size at least $K=O(\log N)$ (\Cref{lem:hh-good-seed}). This is where the slack condition is used.
\item \Cref{subsec:hh-mis} gives a uniform $\mathsf{NC}^2$ circuit for a maximal independent set (\Cref{lem:hh-mis}).
\item \Cref{subsec:hh-final} applies this circuit once, to the inconsistency graph of the compatible single-sink WDs, and shows that merging the selected WDs yields an assignment avoiding every bad event (\Cref{lem:hh-one-mis}).
\item \Cref{subsec:hh-main} combines all these steps to prove \Cref{thm:hh-vnc2}.
\end{itemize}

\subsection{Witness DAGs}\label{subsec:hh-wd}

\begin{definition}[Witness DAG]
\label{def:hh-wd}
A witness DAG (abbreviated as WD) is a finite DAG $G$ whose vertices have labels
$[v]\in\A$ and such that, for distinct $u,v$, exactly one of $u\to v$ and
$v\to u$ occurs when $[u]\sim[v]$, and neither occurs otherwise.
Since $A\sim A$, all vertices labelled $A$ are linearly ordered by
the edge relation.  We call the $j$th such vertex the vertex with
extended label $(A,j)$.  Thus every vertex of a WD has a unique
extended label.
For each variable $P_i$, the vertices whose labels contain $P_i$ form
a linearly ordered complete DAG.  We call this the \emph{$i$-path} of
$G$ and denote it by $G[i]$.

For $r\geq0$ and $v_1,\ldots,v_r\in V(G)$, let $G(v_1,\ldots,v_r)$ be the
subgraph induced by the vertices having a directed path to at least one of
$v_1,\ldots,v_r$, where paths of length zero are allowed; for $r=0$ this is
the empty WD.  A subgraph of this form is a \emph{prefix} of $G$.
Equivalently, a prefix is a predecessor-closed induced sub-WD.

Given a resampling table $R$, for $v\in V(G)$ and $i\in S_{[v]}$, let
\[
  y_{v,i}:=|\{u\in V(G):i\in S_{[u]}\text{ and }u\to v\}|,
  \qquad
  X_G^v(P_i):=R(i,y_{v,i}+1).
\]
This is the \emph{configuration of $v$}.  If $R$ has columns
$1,\ldots,\kappa$, then $G$ is \emph{compatible with $R$} if
$|G[i]|\leq \kappa$ for every $i$ and $[v]$ is true on $X_G^v$ for every
$v\in V(G)$.
\end{definition}
Two WDs $G$ and $H$ are \emph{consistent} if, for every variable
$P_i$, either $G[i]$ is an initial segment of $H[i]$ or $H[i]$ is an
initial segment of $G[i]$, where the paths are regarded as sequences
of extended labels.  The choice of the longer path may depend on $i$.
The merge $G\vee H$ of two consistent WDs is obtained by taking the
union of their extended-label vertices and edges.  A WD is
\emph{collectible to} $B\in\mathcal{A}$ if every sink has a label dependent on $B$.
A nonempty WD collectible to some event is called a
\emph{collectible witness DAG}, or CWD.

Given a WD $G$ and an event $B$, one may adjoin a new sink vertex $v$ labelled
$B$, give it the next extended $B$-label, and add an edge $u\to v$ from every
old vertex $u$ with $[u]\sim B$.  The result is again a WD.  If
$G$ is collectible to $B$, the new vertex is its unique sink.
The following lemma is a constructive version of the truncation lemma
of Haeupler and Harris~\cite[Lemma~5.4]{HH17}: the truncation is computed
by an $\FNCtwo$ procedure, and its properties are proved in
$\VNCtwobar$.

\begin{lemma}
\label{lem:hh-wd-operations}
There is an $\FNCtwo$ function that, given $K\geq1$ and a compatible CWD
$G$ with $|G|\geq K$, outputs a compatible CWD prefix $H$ of $G$ such that
\begin{equation}
\label{eq:hh-balanced-prefix}
  K\leq|H|\leq2K.
\end{equation}
Moreover, $\VNCtwobar$ proves~\eqref{eq:hh-balanced-prefix} for this function, together with the following facts:
\begin{enumerate}
  \item Two prefixes of one WD are consistent.
  \item A pairwise consistent family has a well-defined merge, and every
        member is a prefix of the merge.
  \item If every member of a pairwise consistent family is compatible with $R$, then so is its merge.
  \item Every prefix of a compatible WD is compatible.
\end{enumerate}
\end{lemma}

\begin{proof}
\emph{Merge and compatibility.}
A predecessor-closed sub-WD induces an initial segment of every variable
path, so two prefixes of one WD are consistent.  Now let $\mathcal G$ be a
pairwise consistent finite family.  For each variable $P_i$, the paths
$G[i]$, $G\in\mathcal G$, form a finite chain under the initial-segment order;
use its longest member as the $i$-path of the merge and identify equal
extended labels.
We verify that the resulting union is a WD and that every input is its
prefix.  Suppose that $v\in V(G)$ for some $G\in\mathcal G$ and that $u\to v$
is an edge of the union.  Choose a variable $P_i$ shared by $[u]$ and $[v]$.
The path $G[i]$ is an initial segment of the union path and contains $v$;
hence it also contains the earlier vertex $u$.  Thus every input is
predecessor closed in the union.  If two union vertices are dependent, a
longest variable path containing both fixes their unique orientation.  If
the union contained a directed cycle, choose a cycle vertex lying in one
input $G$ and repeatedly use predecessor closure along the cycle; the whole
cycle would lie in $G$, contradicting the acyclicity of $G$.  Hence the union
is a WD, and every member of $\mathcal G$ is its prefix.
For a vertex belonging to an input WD, its predecessors on every variable
path are unchanged in the merge.  Its configuration is therefore unchanged.
Moreover, every $i$-path of the merge is the $i$-path of some input, so it has at most $\kappa$ vertices.
This proves preservation of compatibility under merging.  The same argument
applied to a predecessor-closed sub-WD proves preservation under prefixes.

\emph{Bounded-size CWD prefix.}
For every $v\in V(G)$, the graph $G(v)$ is a compatible prefix with
unique sink $v$, and is therefore a CWD collectible to $[v]$.
Suppose first that $|G(v)|\geq K$ for some $v$.  Choose $v^*$ for which
$|G(v^*)|$ is minimum among these vertices, breaking ties by the fixed vertex
order.  If $|G(v^*)|\leq2K$, take $H:=G(v^*)$ and we are done.  Otherwise let
\[
  C:=G(v^*)-v^*,
  \qquad B:=[v^*].
\]
Then $C$ is a compatible prefix of $G$ and $|C|\geq2K$.  It is
collectible to $B$.  Indeed, let $s$ be a sink of $C$.  Since
$s\in G(v^*)$, it has a directed path to $v^*$.  As $s$ has no
out-neighbour in $C$, this path must begin with the edge
$s\to v^*$.  Hence $[s]\sim B$.
Moreover, every sink $s$ of $C$ satisfies
\begin{equation}
\label{eq:hh-small-sink-closure}
  |C(s)|<K.
\end{equation}
To see this, note that $C(s)=G(s)$ is a proper prefix of $G(v^*)$.
If $|C(s)|\geq K$, this would contradict the minimal choice of
$|G(v^*)|$.
If instead $|G(v)|<K$ for every $v\in V(G)$, take $C:=G$ and let $B$
be the least event to which $G$ is collectible.  In this case
\eqref{eq:hh-small-sink-closure} again holds for every sink of $C$.
Thus, in either case, $C$ is a compatible CWD prefix of $G$,
$|C|\geq K$, it is collectible to $B$, and every sink closure in
$C$ has fewer than $K$ vertices.  List the sinks of $C$ as
$s_1,\ldots,s_t$ in the fixed order.  Since every vertex of a finite DAG reaches a sink, $C=C(s_1,\ldots,s_t)$.
Let $r$ be least integer such that
\[
  |C(s_1,\ldots,s_r)|\geq K
\]
and define
\[
  H:=C(s_1,\ldots,s_r).
\]
By the minimality of $r$ and
\eqref{eq:hh-small-sink-closure},
\[
  |H|
  \leq
  |C(s_1,\ldots,s_{r-1})|+|C(s_r)|
  <2K.
\]
Every sink of $H$ is among $s_1,\ldots,s_r$, so $H$ is collectible
to $B$.  Hence $H$ is the required compatible CWD prefix of $G$.
This proves~\eqref{eq:hh-balanced-prefix}.

\emph{Formalisation.}
A WD $G$ on at most $g$ vertices is represented by its $g\times g$ adjacency matrix $E_G$, with unused positions padded by isolated dummy vertices. Its reachability matrix $\operatorname{Reach}_G$ is obtained by $\lceil\log_2 g\rceil$ Boolean squarings of $I\vee E_G$, so it is an $\FNCtwo$ function. By $\Sigma^B_0$-induction on the number of squarings, $\VNCtwobar$ proves that $\operatorname{Reach}_G$ contains $E_G$ and the identity, that it is transitive, and that every pair $(u,w)\in\operatorname{Reach}_G$ with $u\neq w$ satisfies $u\to u'$ and $(u',w)\in\operatorname{Reach}_G$ for some $u'$. All notions used above, namely prefixes, sinks, the closures $G(v_1,\ldots,v_r)$, collectibility, consistency and merges, are $\Sigma^B_0$-definable from $E_G$ and $\operatorname{Reach}_G$, and their sizes are computed by counting. The choices of $v^*$, $B$ and $r$ use the $\Sigma^B_0$ least-number principle. The two arguments above that follow a directed path are formalised as follows. That every vertex $u$ reaches a sink follows by choosing $v$ with $(u,v)\in\operatorname{Reach}_G$ for which the number of vertices reachable from $v$ is least: if $v\to w$, then $w$ reaches strictly fewer vertices, since $G$ is acyclic. For the acyclicity of a merge $G^\vee$, a $\Sigma^B_0$-induction on the number of squarings shows that, for every input $G$, every pair of $\operatorname{Reach}_{G^\vee}$ ending in $V(G)$ starts in $V(G)$ and belongs to $\operatorname{Reach}_G$; hence a cycle of $G^\vee$ through a vertex of $G$ would be a cycle of $G$. All remaining steps are $\Sigma^B_0$ statements about these explicitly computed matrices.
\end{proof}

\subsection{Coding and the mass bound}\label{subsec:hh-coding}

\begin{lemma}
\label{lem:hh-cwd-coding}
For every $t\geq1$, there is an $\FNCtwo$ encoding of the $t$-vertex CWDs by integers below
\begin{equation}
\label{eq:hh-cwd-universe}
  U_t:=4m(4d)^t,
\end{equation}
together with a total $\FNCtwo$ decoder which returns a CWD or $\bot$, and which returns $G$ on the code of $G$.
Moreover, every finite family $\mathcal H$
of distinct CWDs with at most $2K$ vertices, for the number $K$ of~\eqref{eq:hh-K}, satisfies
\begin{equation}
\label{eq:hh-cwd-mass}
  \sum_{G\in\mathcal H}q_d^{|G|}\leq4m.
\end{equation}
For CWDs with at most $2K$ vertices, $\VNCtwobar$ proves these properties.
\end{lemma}

\begin{proof}
\emph{Canonical tree.} Let $G$ be a $t$-vertex CWD, and let $B$ be the $\prec_{\A}$-least event to which
$G$ is collectible.  Adjoin a new sink $v_0$ labelled $B$, with the
next extended $B$-label and all forced incoming edges.  Denote the
resulting $(t+1)$-vertex WD by $J$.  The vertex $v_0$ is the unique
sink of $J$; we regard it as the root of an auxiliary ordered tree.
Set $\ell(v_0)=0$ and, for $v\ne v_0$, define
\[
  \ell(v):=1+\max_{v\to w}\ell(w).
\]
Since $v_0$ is the unique sink, every $v\ne v_0$ has an out-neighbour,
and $v$ has an out-neighbour at level $\ell(v)-1$.
Among these out-neighbours, let the $\prec_{\A}$-least one be the parent of $v$.
If two vertices at the same level had dependent labels, the WD conditions would orient an edge between them, forcing their levels to
be different. Hence vertices at the same level have pairwise
independent labels.  In particular, siblings have distinct labels, and
we order them by the order $\prec_{\A}$ on their labels.  This produces a canonical
ordered rooted tree $\sigma_G$ whose depth function is $\ell$.

\emph{Encoding and decoding.} The code of $G$ records a balanced-parenthesis description of $\sigma_G$, the
root label, and, for each nonroot vertex in preorder, the position of
its label in the ordered dependency list of its parent's label.  The
parenthesis description uses $2(t+1)$ bits, there are $m$ choices for
the root label, and every dependency position is below $d$. Hence the
number of possible codes is at most
\[
  4^{t+1}m d^t=4m(4d)^t=U_t.
\]
The decoder checks that the code describes an ordered tree, and reconstructs the labels from the root label and the dependency positions, and the levels as the depths in the tree. Labels and levels determine all edges: two vertices with dependent labels must be joined, and every edge $u\to v$ of $J$ satisfies $\ell(u)>\ell(v)$. The decoder rejects if a dependent pair has the same level, or if the result is not a WD with a unique sink. Otherwise, it deletes the root and returns the remaining WD if it is nonempty and collectible to the root label, and $\bot$ otherwise. Every value other than $\bot$ is a CWD, and on the code of $G$ the decoder reconstructs $J$, and hence returns $G$.

Tree navigation is performed by prefix sums and
pointer jumping.  The levels are computed by max-plus repeated
squaring of the $(t+1)\times(t+1)$ adjacency matrix, with weights
capped at $t+1$, and the remaining checks are parallel all-pairs
comparisons.  Thus the encoding and decoding functions lie in
$\FNCtwo$.

\emph{Mass bound.} For each $G\in\mathcal H$, the canonical tree $\sigma_G$ is a proper full witness tree rooted at its root label, in the sense of \Cref{subsec:pwt}: every child label lies in $\GammaP$ of its parent's label, and siblings have distinct labels. Since $G$ is recovered from its code, the map $G\mapsto\sigma_G$ is injective, and $|V(\sigma_G)|=|G|+1\leq2K+1$.

Since these trees are small, we can bound the total weight of \emph{all} small proper full witness trees directly, by the recursive argument of Moser and Tardos. Take the certificate $x_A:=1/d$ for all $A\in\A$, with $x'_A$ and $Y(\sigma)=\prod_{v\in V(\sigma)}x'_{[v]}$ as in \Cref{subsec:pwt}. Since $|\Gamma(A)|\leq d-1$,
\[
x'_A=\frac1d\Bigl(1-\frac1d\Bigr)^{|\Gamma(A)|}\geq\frac1d\Bigl(1-\frac1d\Bigr)^{d-1}=q_d,
\qquad\text{so}\qquad
Y(\sigma)\geq q_d^{|V(\sigma)|}.
\]
For $A\in\A$ and $s\leq2K+1$, let $\mathcal T_A(s)$ be the set of proper full witness trees rooted at $A$ with at most $s$ vertices, and put $Z_A(s):=\sum_{\sigma\in\mathcal T_A(s)}Y(\sigma)$. We show by induction on $s$ that
\[
  Z_A(s)\leq\frac{x_A}{1-x_A}=\frac1{d-1}
  \qquad\text{for all }A\in\A.
\]
For $s=0$, the set $\mathcal T_A(0)$ is empty. For the induction step, list $\GammaP(A)$ as $B_1,\ldots,B_g$, and let $\mathcal T_A^j(s)$ be the set of trees in $\mathcal T_A(s)$ whose root children have labels among $B_1,\ldots,B_j$. A tree $\sigma\in\mathcal T_A^{j+1}(s)$ either lies in $\mathcal T_A^j(s)$, or it has a root child labelled $B:=B_{j+1}$. In the latter case, removing the subtree $\sigma''$ below this child leaves a tree $\sigma'\in\mathcal T_A^j(s)$, while $\sigma''\in\mathcal T_B(s-1)$, and $Y(\sigma)=Y(\sigma')\,Y(\sigma'')$. Since $\sigma$ is determined by $\sigma'$ and $\sigma''$, distributivity gives
\[
  \sum_{\sigma\in\mathcal T_A^{j+1}(s)}Y(\sigma)
  \leq
  \Bigl(\sum_{\sigma\in\mathcal T_A^{j}(s)}Y(\sigma)\Bigr)\bigl(1+Z_{B_{j+1}}(s-1)\bigr).
\]
The set $\mathcal T_A^0(s)$ consists of the root-only tree, of weight $x'_A$. By induction on $j$, and by the induction hypothesis for $s-1$,
\[
  Z_A(s)
  \leq
  x'_A\prod_{B\in\GammaP(A)}\Bigl(1+\frac{x_B}{1-x_B}\Bigr)
  =
  x_A\prod_{B\in\Gamma(A)}(1-x_B)\prod_{B\in\GammaP(A)}\frac1{1-x_B}
  =
  \frac{x_A}{1-x_A}.
\]
Since $G\mapsto\sigma_G$ is injective and $\sigma_G\in\mathcal T_B(2K+1)$ for its root label $B$, summing over the at most $m$ possible root labels gives
\[
  \sum_{G\in\mathcal H}q_d^{|G|}
  =
  \frac1{q_d}
  \sum_{G\in\mathcal H}q_d^{|V(\sigma_G)|}
  \leq
  \frac1{q_d}\sum_{B\in\A}Z_B(2K+1)
  \leq
  \frac{m}{q_d(d-1)}
  =
  m\left(\frac d{d-1}\right)^d
  \leq4m.
\]
For the final inequality, put $r=d-1$.  It is an equality when $r=1$;
for $r\geq2$, the binomial theorem gives
\[
  \left(1+\frac1r\right)^{r+1}
  \leq
  1+\frac32+
  \frac32\sum_{k=2}^{r+1}\frac1{k!}
  <4.
\]

\emph{Formalisation of the mass bound.} A proper full witness tree with at most $2K+1$ vertices is described by its root label, a balanced-parenthesis string, and the positions of the child labels in the dependency lists, which are below $d$. Since $KL_d=O(L)$, there are at most $m\,4^{2K+1}d^{2K+1}=N^{O(1)}$ such trees. Hence the sets $\mathcal T_A(s)$ and $\mathcal T_A^j(s)$, the weights $Y(\sigma)$, and the sums $Z_A(s)$ and $\sum_{\sigma\in\mathcal T_A^j(s)}Y(\sigma)$ are computed by $\FNCtwo$ functions, and the products over $j$ are prefix products, computed as in Step~5(a) of the proof of \Cref{lem:hh-field}. All these rationals have polynomial length. After multiplication by a common denominator, every inequality above compares sums of polynomially many integers, and it is proved by counting. The inductions on $s\leq2K+1$ and $j\leq d$ are $\Sigma^B_0$-inductions about these explicitly computed values.
\end{proof}

\subsection{Explicit finite fields}\label{subsec:hh-field}

Both the selection of the resampling table and the maximal independent set computation are derandomised by a search over a seed space. In both cases, a seed is a pair of elements of a finite field of polynomial
size. The polynomial size allows an $\FNCtwo$ circuit to test all
seeds in parallel.
The field structure makes the values derived from a uniform seed
sufficiently independent for the probabilistic estimates: the table
entries are approximately independent, and, as in Luby's
algorithm~\cite{luby1986simple}, the vertices are marked pairwise independently.
In this subsection, we construct such fields explicitly, as $\mathbb F_2[Z]/(f)$ for an explicit irreducible
polynomial $f$, so that field arithmetic is $\FNCtwo$-computable
and its properties are provable in $\VNCtwobar$.

\begin{lemma}[Explicit finite fields]\label{lem:hh-field}
Let $Q_0\geq2$ be given in unary, and let $h$ be the least number of the form $2\cdot3^j$ with $2^h\geq Q_0$. Put
\[
  f(Z):=Z^{2\cdot3^j}+Z^{3^j}+1,
  \qquad
  \mathbb F:=\mathbb F_2[Z]/(f),
\]
and represent the elements of $\mathbb F$ by the polynomials over $\mathbb F_2$ of degree less than $h$, that is, by bit strings of length $h$. Then:
\begin{enumerate}
\item $\mathbb F$ is a field with $Q:=2^h$ elements, and $Q_0\leq Q\leq Q_0^3$;
\item $h$, and addition, multiplication and inversion in $\mathbb F$, are computed by $\FNCtwo$ functions;
\item a nonzero polynomial of degree $e$ over $\mathbb F$ has at most $e$ roots in $\mathbb F$.
\end{enumerate}
$\VNCtwobar$ proves~(i) and~(iii), and the correctness of the functions in~(ii).
\end{lemma}

\begin{proof}
\emph{How the proof is formalised.} By the choice of $h$, we have $2^{h/3}<Q_0$ unless $h=2$, so $h=O(\log Q_0)$. Hence every polynomial of degree less than $h$ over $\mathbb F_2$ is a bit string of logarithmic length, there are at most $Q_0^3$ such polynomials, and all numbers that occur below are at most $Q_0^3$. Every object we need is therefore a table of polynomial size computed by an $\FNCtwo$ function: all entries are computed in parallel, and powers are computed by repeated squaring along a balanced tree. These tables are the residues $2^k \bmod 3^{j+1}$ for $k\leq h$; for a polynomial $p$ of degree at most $h$, the multiplication table of $\mathbb F_2[Z]/(p)$ and the powers of its elements; and the prefix products, quotients and remainders of polynomials over $\mathbb F$ described in Step~5. In $\VNCtwobar$ we use the function symbols for these $\FNCtwo$ functions together with their defining axioms. Every claim below is then a $\Sigma^B_0$ statement about explicitly given tables. It is proved by $\Sigma^B_0$-induction on a number below $Q_0^3$, by the $\Sigma^B_0$ least-number principle, or by counting the elements of a set of at most $Q_0^3$ elements.

\emph{Step 1: the powers of $2$ modulo $3^{j+1}$.} By induction on $i\leq j$, the number $2^{2\cdot3^i}-1$ is divisible by $3^{i+1}$ but not by $3^{i+2}$. For $i=0$ it equals $3$. For the induction step, put $x:=2^{2\cdot3^i}$, so that $2^{2\cdot3^{i+1}}-1=(x-1)(x^2+x+1)$. Since $x\equiv1\pmod3$, the factor $x^2+x+1$ is divisible by $3$; it is not divisible by $9$, since it equals $21$ for $i=0$, and $x\equiv1\pmod9$ gives $x^2+x+1\equiv3\pmod9$ for $i\geq1$.

Now let $t$ be the least positive number with $2^t\equiv1\pmod{3^{j+1}}$. By division with remainder, $2^k\equiv1\pmod{3^{j+1}}$ holds exactly when $t$ divides $k$. By the claim for $i=j$, $t$ divides $h=2\cdot3^j$, and $t$ is even, since $2^t\equiv(-1)^t\pmod3$. So $t=2\cdot3^i$ for some $i\leq j$, and the claim for $i$ excludes $i<j$. Hence $t=h$: if $2^k\equiv1\pmod{3^{j+1}}$, then $h$ divides $k$.

\emph{Step 2: Euclid's lemma.} Let $p$ be an irreducible polynomial over $\mathbb F_2$ of degree at most $h$, and let $c$ be a polynomial of degree less than $h$ not divisible by $p$. Among the nonzero polynomials $\gamma c+\gamma' p$ with $\deg\gamma<\deg p$ and $\deg\gamma'<h$, choose one, $g$, of least degree. The remainder of $p$, or of $c$, on division by $g$ is again of the form $\gamma c+\gamma' p$, and after reducing $\gamma$ modulo $p$ and adjusting $\gamma'$, a comparison of degrees gives $\deg\gamma'<h$. By the minimality of $g$, both remainders vanish, so $g$ divides $p$ and $c$. As $p$ is irreducible and does not divide $c$, we get $g=1$. Thus $\gamma c\equiv1\pmod p$, and $\mathbb F_2[Z]/(p)$ is a field.

\emph{Step 3: $f$ is irreducible.} Otherwise, choose a nonconstant divisor $p$ of $f$ of least degree $k$, so that $0<k<h$ and $p$ is irreducible. By Step~2, $\mathbb E:=\mathbb F_2[Z]/(p)$ is a field with $2^k$ elements. Let $\zeta\in\mathbb E$ be the class of $Z$ and put $y:=\zeta^{3^j}$. Since $p$ divides $f$, we have $y^2+y+1=0$. Hence $y\neq1$, and $y^3=1$ because $y^3-1=(y-1)(y^2+y+1)$. So $\zeta^{3^{j+1}}=1$ and $\zeta^{3^j}\neq1$, and the least $e>0$ with $\zeta^e=1$ divides $3^{j+1}$ but not $3^j$, so $e=3^{j+1}$. Thus the powers $\zeta^l$, $l<3^{j+1}$, are distinct. For nonzero $\beta\in\mathbb E$, the elements $\beta\zeta^l$ are again distinct, since $\mathbb E$ has no zero divisors. So the nonzero elements of $\mathbb E$ split into classes $\{\beta\zeta^l:l<3^{j+1}\}$ of exactly $3^{j+1}$ elements each, and counting gives $3^{j+1}\mid 2^k-1$. By Step~1, $h$ divides $k$, contradicting $0<k<h$.

\emph{Step 4: the field $\mathbb F$.} By Steps~2 and~3, $\mathbb F$ is a field with $Q=2^h$ elements. We have $Q\geq Q_0$ by the choice of $h$. If $j\geq1$, the minimality of $h$ gives $2^{h/3}<Q_0$, so $Q<Q_0^3$; if $j=0$, then $Q=4\leq Q_0^3$. Addition is the exclusive or of bit strings, multiplication is multiplication of polynomials followed by reduction modulo $f$, and the inverse of a nonzero element is found by testing all $Q$ candidates in parallel.

\emph{Step 5: roots.} We use two $\FNCtwo$ tools for polynomials over $\mathbb F$ of polynomially bounded degree. The identities of polynomial arithmetic that they need, namely associativity, distributivity and $(\phi\phi')(y)=\phi(y)\phi'(y)$, concern sums of polynomially many elements of $\mathbb F$. Since a sum in $\mathbb F$ is a coordinatewise parity, they are proved by counting.

\textit{(a) Prefix products.} Given polynomials $\phi_1,\ldots,\phi_M$, put $\phi_k:=1$ for $k\leq0$, $S_0(k):=\phi_k$ and $S_{\ell+1}(k):=S_\ell(k-2^\ell)\,S_\ell(k)$, and let $g_k:=S_J(k)$, where $2^J\geq M$. This is a circuit of $J=O(\log M)$ levels of multiplications. By $\Sigma^B_0$-induction on $\ell$, associativity gives
\[
  S_\ell(k)\,\phi_{k+1}=\phi_{k+1-2^\ell}\,S_\ell(k+1)\qquad\text{for all }k,
\]
and $S_\ell(0)=1$. For $\ell=J$ the factor $\phi_{k+1-2^J}$ equals $1$, so $g_0=1$ and $g_{k+1}=g_k\,\phi_{k+1}$.

\textit{(b) Division by a monic polynomial.} Let $g$ be monic of degree $k$ and $q$ of degree at most $e$, with $k\leq e$, and put $\nu:=e-k+1$. For a polynomial $\phi$ of degree at most $c$, let $\operatorname{rev}_c(\phi):=Z^c\phi(1/Z)$ be the polynomial with the coefficients of $\phi$ in reverse order; then $\operatorname{rev}_{c+c'}(\phi\phi')=\operatorname{rev}_c(\phi)\operatorname{rev}_{c'}(\phi')$. Since $g$ is monic, $\psi:=1-\operatorname{rev}_k(g)$ is divisible by $Z$. Let $w:=\prod_{l<J}(1+\psi^{2^l})$ with $2^J\geq \nu$. By induction on $J$, $(1-\psi)w=1-\psi^{2^J}$, and $\psi^{2^J}$ is divisible by $Z^{2^J}$, so $\operatorname{rev}_k(g)\,w\equiv1\pmod{Z^\nu}$. Let $u$ be the polynomial of degree less than $\nu$ with $\operatorname{rev}_{\nu-1}(u)\equiv\operatorname{rev}_e(q)\,w\pmod{Z^\nu}$, and put $r:=q-gu$. Then $\operatorname{rev}_e(gu)\equiv\operatorname{rev}_e(q)\pmod{Z^\nu}$, so $gu$ and $q$ agree in the coefficients of $Z^k,\ldots,Z^e$, and $\deg r<k$. This division is unique: if $gu+r=gu'+r'$ with $\deg r,\deg r'<k$ and $u\neq u'$, then $g(u-u')$ has degree at least $k$, since $g$ is monic, but equals $r'-r$.

Now let $q$ be a nonzero polynomial of degree $e$ over $\mathbb F$, and suppose that it has $e+1$ distinct roots $y_1,\ldots,y_{e+1}$. Let $g_k$ be the prefix products of the factors $Z-y_l$ by~(a), and, for $k\leq e$, let $q=g_ku_k+r_k$ with $\deg r_k<k$ be the division of~(b). By induction on $k$, $g_k(y)=\prod_{l\leq k}(y-y_l)$ is nonzero for every $y\notin\{y_1,\ldots,y_k\}$. We show by $\Sigma^B_0$-induction on $k\leq e$ that $r_k=0$; for $k=0$ we have $g_0=1$. Assume $r_k=0$ with $k<e$, so that $q=g_ku_k$. Since $q(y_{k+1})=0$ and $g_k(y_{k+1})\neq0$, we get $u_k(y_{k+1})=0$. Dividing $u_k$ by $Z-y_{k+1}$ by~(b), the remainder is the constant $u_k(y_{k+1})=0$, so $u_k=(Z-y_{k+1})u'$ and $q=g_k(Z-y_{k+1})u'=g_{k+1}u'$. By uniqueness, $u_{k+1}=u'$ and $r_{k+1}=0$. For $k=e$, this gives $q=g_eu_e$, where $g_e$ is monic of degree $e=\deg q$, so $u_e$ is a nonzero constant. Hence $q(y_{e+1})=u_e\,g_e(y_{e+1})\neq0$, a contradiction.
\end{proof}

\subsection{A table with no large compatible CWD}\label{subsec:hh-table}

Our goal is to construct, in uniform low depth, a resampling table
that admits no large compatible CWD.  By
\Cref{lem:hh-wd-operations}, it is enough to exclude compatible
CWDs whose sizes lie in a critical interval $[K,2K]$: every larger
compatible CWD has a compatible prefix in this range.

The construction has two numerical requirements.  We choose $K$ so
that the slack condition makes the total contribution of the CWDs in
this interval very small.  We then choose the number $q_0$ of tested
compatibility conditions and the size of the seed space so that the
two approximation errors in the subsequent union bound are also
small. Since the number $K$ of~\eqref{eq:hh-K} is a multiple of $b$, the slack condition
\eqref{eq:hh-slack} gives
\begin{equation}
\label{eq:hh-critical-decay}
  \left(\frac{p}{q_d}\right)^K
  =
  \left(\frac{p^b}{q_d^b}\right)^{K/b}
  \leq
  d^{-aK/b}
  \leq
  2^{-aKL_d/b}
  \leq
  2^{-8L}.
\end{equation}
The circuits must use index ranges that depend only on $N$, so we bound $K$ by $K_{\max}:=b\lceil8L/a\rceil$, which holds since $L_d\geq1$.
By \Cref{lem:hh-cwd-coding}, every $t$-vertex CWD has a code below $U_t=4m(4d)^t$, so
\[
  U:=\sum_{t=K}^{2K}U_t
\]
bounds the number of codes of CWDs in the critical size range.  Since $d\leq m\leq N$ and $KL_d\leq8bL/a+bL_d=O_{a,b}(L)$, we have
\begin{equation}
\label{eq:hh-key-size}
  U=N^{O_{a,b}(1)}.
\end{equation}
We use an ambient table with $N$ rows and $2K_{\max}+1$ columns, with
$T:=N(2K_{\max}+1)$ positions.  By~\eqref{eq:hh-key-size}, there is a constant $E$, depending only on $a$ and $b$, with $U\leq N^E$ and $T\leq N^E$. Put $q_0:=(E+2)L$ and $D:=2E+7$. Since $2^L\geq N\geq2$, we obtain
\begin{equation}
\label{eq:hh-sampler-bounds}
  U\leq N^E,
  \qquad
  T\leq N^E,
  \qquad
  U2^{-q_0}\leq N^{-2},
  \qquad
  64TU<N^D.
\end{equation}

The candidate codes are the pairs $(t,z)$ with $1\leq t\leq2K_{\max}$ and $z<N^E$; such a pair is used only if $z<U_t$, the decoder of \Cref{lem:hh-cwd-coding} returns a $t$-vertex CWD $G$, and $z$ is the code of $G$. Thus every CWD in the critical size range occurs exactly once among polynomially many candidate codes. For a decoded WD $G$, list its vertex--variable pairs
$(v,i)$, where $v\in V(G)$, $i\in S_{[v]}$, first by the canonical vertex order and then by $i$, and test the first
$\min\{q_0,\sum_{v\in V(G)}|S_{[v]}|\}$
corresponding conditions
\[
  R(i,y_{v,i}+1)=\alpha_{[v]}(i).
\]
These conditions use distinct table positions.  Indeed, for fixed
$i$, as $v$ ranges along the path $G[i]$, the values $y_{v,i}+1$ are
exactly $1,\ldots,|G[i]|$.
Thus pairs involving the same variable use different columns, while
pairs involving different variables use different rows.  Every WD
compatible with $R$ satisfies all of its tested conditions.

\paragraph{The table family.}
Let $\mathbb F$ be the field of \Cref{lem:hh-field} with $Q_0:=N^D+1$, so that $N^D<Q\leq(N^D+1)^3$, and let $\lambda:\mathbb F\to\mathbb F_2$ return the constant coefficient of an element in the basis $1,Z,\ldots,Z^{h-1}$. We index the $T$ ambient positions by $z\in\{0,\ldots,T-1\}$, where the cell $(i,j)$, with $i\leq N$ and $1\leq j\leq2K_{\max}+1$, has position $(i-1)(2K_{\max}+1)+(j-1)$. For a seed $s=(x,y)\in\mathbb F^2$, define
\begin{equation}
\label{eq:hh-generator}
  R_s(z):=\lambda(xy^z)\qquad(0\leq z<T).
\end{equation}
As a resampling table, $R_s$ is restricted to the rows $i\leq n$ and the columns $1\leq j\leq2K+1$. Put $\delta:=T/Q$.

\begin{lemma}[A table with no large compatible CWD]
\label{lem:hh-good-seed}
$\VNCtwobar$ proves the following.
\begin{enumerate}
\item For every set $\Pi$ of $k\leq q_0$ positions and every $\eta\in\{0,1\}^\Pi$,
\begin{equation}
\label{eq:hh-approx-independence}
  \#\{s\in\mathbb F^2:R_s|_\Pi=\eta\}\leq(2^{-k}+\delta)\,Q^2.
\end{equation}
\item There is a seed $s$ such that no CWD $G$ with $K\leq|G|\leq2K$ satisfies all its tested compatibility conditions under $R_s$. The least such seed $s^*$ is computed by an $\FNCtwo$ function.
\item No CWD with at least $K$ vertices is compatible with the table $R:=R_{s^*}$.
\end{enumerate}
\end{lemma}

\begin{proof}
\emph{How the proof is formalised.} There are $Q^2\leq(N^D+1)^6$ seeds and at most $2K_{\max}N^E$ candidate codes, so all objects below are tables of polynomial size computed by $\FNCtwo$ functions. These are the strings $R_s$ for all seeds $s$, computed with the powers $y^z$ by repeated squaring, and the $0/1$ table
\begin{multline*}
  \operatorname{Hit}(c,s):=1
  \;\Longleftrightarrow\;
  c\text{ is the candidate code of a CWD $G$ with }\\K\leq|G|\leq2K
  \text{ whose tested conditions all hold under }R_s.
\end{multline*}
In $\VNCtwobar$ we use the function symbols for these $\FNCtwo$ functions. Every probability in the usual presentation of the argument is replaced by the number of seeds with the corresponding property, which is a count over an explicitly given table. All remaining arguments are $\Sigma^B_0$-inductions on numbers of logarithmic size.

\emph{Step 1: parities.} For a nonempty $D_0\subseteq\{0,\ldots,T-1\}$, let $\beta(D_0)$ be the number of seeds for which $\bigoplus_{z\in D_0}R_s(z)=0$, minus the number of seeds for which it is $1$. Since $\lambda$ is $\mathbb F_2$-linear,
\[
  \bigoplus_{z\in D_0}R_{x,y}(z)=\lambda\bigl(x\,P_{D_0}(y)\bigr),
  \qquad
  P_{D_0}(Y):=\sum_{z\in D_0}Y^z.
\]
Fix $y$. If $P_{D_0}(y)\neq0$, then $x\mapsto xP_{D_0}(y)$ is a bijection of $\mathbb F$, and $\lambda$ vanishes on exactly $Q/2$ elements, namely those with constant coefficient $0$. So the seeds with this $y$ contribute $0$ to $\beta(D_0)$. If $P_{D_0}(y)=0$, they contribute $Q$. Since $P_{D_0}$ is nonzero of degree less than $T$, it has fewer than $T$ roots by \Cref{lem:hh-field}, and hence $0\leq\beta(D_0)<TQ$.

\emph{Step 2: approximate independence.} Let $\Pi$ and $\eta$ be as in~(i). For every seed $s$,
\[
  \sum_{D_0\subseteq \Pi}(-1)^{\sum_{z\in D_0}(R_s(z)+\eta(z))}
  =
  \begin{cases}
  2^k,&R_s|_\Pi=\eta,\\
  0,&\text{otherwise}.
  \end{cases}
\]
This is proved by $\Sigma^B_0$-induction on $k$: removing one position $z$ from $\Pi$ factors the sum as $1+(-1)^{R_s(z)+\eta(z)}$ times the sum over the remaining positions. The sum has $2^k\leq2^{q_0}=N^{O(1)}$ terms. Summing over all seeds and exchanging the two finite sums, which is a counting argument over a table of size $2^kQ^2$, gives
\[
  2^k\cdot\#\{s:R_s|_\Pi=\eta\}
  =
  Q^2+\sum_{\varnothing\neq D_0\subseteq \Pi}(-1)^{\sum_{z\in D_0}\eta(z)}\beta(D_0)
  \leq
  Q^2+(2^k-1)\,TQ,
\]
which implies~\eqref{eq:hh-approx-independence}.

\emph{Step 3: a single CWD.} Let $G$ be a CWD with $t$ vertices, $K\leq t\leq2K$. Its tested conditions prescribe the values of $k:=\min\{q_0,\sum_{v}|S_{[v]}|\}$ distinct positions. If all conditions are tested, then $k\geq tw$ and $2^{-k}\leq p^t$; otherwise $k=q_0$. By~(i), the number of seeds under which all tested conditions of $G$ hold is at most $(p^t+2^{-q_0}+\delta)\,Q^2$.

\emph{Step 4: the union bound.} By induction on the number of codes, using $|A\cup B|\leq|A|+|B|$ for explicitly given sets, the number of seeds $s$ with $\operatorname{Hit}(c,s)=1$ for some code $c$ is at most the sum over $c$ of the number of seeds with $\operatorname{Hit}(c,s)=1$. By Step~3, this is at most
\[
  Q^2\Bigl(\sum_{K\leq|G|\leq2K}p^{|G|}+U2^{-q_0}+U\delta\Bigr),
\]
where the sum ranges over the CWDs in the critical range; each of them has exactly one candidate code. The slack condition~\eqref{eq:hh-slack} gives $p<q_d$, so the mass bound of \Cref{lem:hh-cwd-coding} and~\eqref{eq:hh-critical-decay} give
\[
  \sum_{K\leq|G|\leq2K}p^{|G|}
  \leq\Bigl(\frac p{q_d}\Bigr)^K\sum_{K\leq|G|\leq2K}q_d^{|G|}
  \leq4m\,2^{-8L}.
\]
By~\eqref{eq:hh-sampler-bounds} and $Q>N^D$, we have $U2^{-q_0}\leq N^{-2}$ and $U\delta=UT/Q<1/64$. Hence fewer than $Q^2$ seeds are hit, and by the $\Sigma^B_0$ least-number principle there is a least seed $s^*$ with $\operatorname{Hit}(c,s^*)=0$ for all $c$. It is computed by testing all pairs $(c,s)$ in parallel, which proves~(ii).

\emph{Step 5: larger CWDs.} Suppose that a CWD $G$ with $|G|\geq K$ is compatible with $R$. Then $|G[i]|\leq2K+1$ for every $i$, and every vertex lies on some path $G[i]$, so $|G|\leq n(2K+1)$ and $G$ is a valid input to the $\FNCtwo$ function of \Cref{lem:hh-wd-operations}. It yields a compatible CWD prefix $H$ of $G$ with $K\leq|H|\leq2K$, and \Cref{lem:hh-cwd-coding} gives its code $c_H$. Since $H$ is compatible with $R$, all its tested conditions hold under $R$, so $\operatorname{Hit}(c_H,s^*)=1$, contradicting the choice of $s^*$. As $H$ and $c_H$ are given by function symbols applied to $G$, this argument proves the universal statement~(iii) in $\VNCtwobar$.
\end{proof}

\subsection{A uniform \texorpdfstring{$\mathsf{NC}^2$}{NC2} circuit for maximal independent set}\label{subsec:hh-mis}

In the next subsection, we select a maximal pairwise-consistent family
of compatible single-sink WDs by computing a maximal independent set
in their inconsistency graph.  We present a uniform $\mathsf{NC}^2$ circuit for this computation.  The phases below are internal to this circuit, which the Haeupler--Harris construction invokes only once.

\begin{lemma}[Uniform maximal independent set]
\label{lem:hh-mis}
There is a fixed FO-uniform bounded-fan-in circuit family of polynomial
size and depth $O(\log^2(u+2))$ which, given a graph $H$ on $[u]$ and
a set $V'\subseteq[u]$, outputs a maximal independent set $M$ of the
induced graph $H[V']$, that is,
\begin{equation}
\label{eq:hh-mis-correctness}
\begin{aligned}
  &M\subseteq V'\text{ is independent in }H,\\
  &\forall v\in V'\;
    \bigl(v\in M\ \vee\ \exists x\in M\ E_H(v,x)\bigr).
\end{aligned}
\end{equation}
Its correctness is provable in $\VNCtwobar$.
\end{lemma}

\begin{proof}
\emph{Marking rule.}
The case $u=0$ is immediate, so assume $u\geq1$.  We use the following
variant of Luby's MIS algorithm~\cite{luby1986simple}. Isolated
vertices are retained until the final step.
Let $G$ be the current graph.  For every nonisolated vertex $v$, set
\[
  k_v:=\lceil\log_2 d_G(v)\rceil,
  \qquad
  p_v:=2^{-(k_v+3)}.
\]
Then
\begin{equation}
\label{eq:hh-mis-marginal-range}
  \frac1{16d_G(v)}
  <
  p_v
  \leq
  \frac1{8d_G(v)}.
\end{equation}
Let $\mathbb F_u$ be the field of \Cref{lem:hh-field} with $Q_0:=8u$, so that $Q_u:=|\mathbb F_u|$ satisfies $8u\leq Q_u\leq(8u)^3$, and write $h_u:=\log_2Q_u$. Then
\[
  h_u\geq\lceil\log_2u\rceil+3.
\]
Identify the vertices with distinct elements
$\xi_v\in\mathbb F_u$.  For a seed
$(r,c)\in\mathbb F_u^2$, mark $v$ when the first $k_v+3$
coefficient bits of
\[
  r\xi_v+c
\]
in the polynomial basis are zero. Exactly a $p_v$ fraction of the seeds mark $v$.
For distinct vertices $v,w$, the map
\[
  (r,c)
  \longmapsto
  \bigl(r\xi_v+c,r\xi_w+c\bigr)
\]
is a bijection.  Indeed, subtracting the two outputs and dividing by
$\xi_v-\xi_w\ne0$ recovers $r$, after which $c$ is determined.
Hence each vertex $v$ is marked with probability $p_v$, and the
marking events are pairwise independent. Order the vertices lexicographically by
\[
  (d_G(v),v).
\]
A marked vertex is selected if none of its later neighbours is marked.
Consequently, two adjacent vertices cannot both be selected.
The complete procedure is summarised in \Cref{alg:hh-uniform-mis}.

\begin{algorithm}[ht]
\caption{Algorithm-\texttt{Uniform MIS}}
\label{alg:hh-uniform-mis}

\KwIn{A graph $H$ on $[u]$ and a set $V'\subseteq[u]$.}
\KwOut{A maximal independent set of $H[V']$.}

\If{$u=0$}{
  \Return{$\varnothing$}\;
}

Set $V_0\gets V'$, $J_0\gets\varnothing$, and
$t_*\gets512\lceil\log_2(u^2+1)\rceil$\;

\For{$t\gets0$ \KwTo $t_*-1$}{
  Set $G_t\gets H[V_t]$ and $e_t\gets|E(G_t)|$\;

  \eIf{$e_t=0$}{
    Set $W_t\gets\varnothing$\;
  }{
    For each nonisolated $v\in V_t$, set
    $k_v\gets\lceil\log_2d_{G_t}(v)\rceil$\;

    Order the vertices lexicographically by
    $(d_{G_t}(v),v)$\;

    \ForEach{$s=(r,c)\in\mathbb F_u^2$ \emph{in parallel}}{
      Let $\mathcal M_s$ be the set of nonisolated vertices
      $v\in V_t$ for which the first $k_v+3$ coefficient bits of
      $r\xi_v+c$ are zero\;

      Let $W_s$ be the set of vertices $v\in\mathcal M_s$ having no
      later neighbour in $\mathcal M_s$\;

      Set $D_s\gets e_t-\left|E\!\left(G_t[V_t\setminus N_{G_t}[W_s]]\right)\right|$\;
    }

    Let $s_t$ be the least seed $s\in\mathbb F_u^2$ satisfying
    $512D_s\geq e_t$, or set $s_t\gets(0,0)$ if no such seed exists\;

    Set $W_t\gets W_{s_t}$\;
  }

  Set $J_{t+1}\gets J_t\cup W_t$ and
$V_{t+1}\gets V_t\setminus N_{G_t}[W_t]$\;
}

Set $M\gets J_{t_*}\cup V_{t_*}$\;
\Return{$M$}\;

\end{algorithm}

We next prove that the required seed exists in every phase with
$e_t>0$, and that the algorithm outputs a maximal independent set.

\smallskip
\emph{Analysis of one phase.}
A phase removes every selected vertex together with all its neighbours.
Let $e:=|E(G)|$.
If $e=0$, the phase does nothing.  Assume that $e>0$. Orient every edge from its earlier endpoint to its later endpoint in
the order above.  Call a vertex $v$ \emph{good} if at most
$2d_G(v)/3$ of its neighbours are later than $v$.  Then
\begin{equation}
\label{eq:hh-good-degree-mass}
  \sum_{v\ \mathrm{good}}d_G(v)>\frac e2.
\end{equation}
Indeed, a vertex that is not good satisfies
\[
  d_G(v)<\frac32\operatorname{outdeg}(v).
\]
The sum of the degrees of all nongood vertices is therefore less than
$3e/2$, whereas the total degree is $2e$.
Fix a good vertex $v$.  It has at least $d_G(v)/3$ earlier
neighbours.  For every such neighbour $x$,
\[
  d_G(x)\leq d_G(v),
\]
and hence, by~\eqref{eq:hh-mis-marginal-range},
\[
  p_x>\frac1{16d_G(v)}.
\]
Thus the sum of the marking probabilities of the earlier neighbours
is greater than $1/48$.
List these earlier neighbours in the fixed vertex order, and let
$S_v$ be the shortest initial segment for which
\[
  P_v:=\sum_{x\in S_v}p_x
\]
is at least $1/64$.  Since every $p_x\leq1/8$, we have
\begin{equation}
\label{eq:hh-Pv-range}
  \frac1{64}\leq P_v<\frac9{64}.
\end{equation}
By the first two terms of inclusion--exclusion and pairwise
independence,
\[
  \Pr[\exists x\in S_v\text{ marked}]
  \geq
  P_v-\sum_{\{x,y\}\subseteq S_v}p_xp_y
  \geq
  P_v-\frac{P_v^2}{2}.
\]
For each $x\in S_v$, every later neighbour $y$ of $x$ satisfies
$d_G(y)\geq d_G(x)$, and therefore
\[
  \sum_{\substack{y\in N_G(x)\\
                   y\text{ later than }x}}
       p_y
  \leq
  d_G(x)\frac1{8d_G(x)}
  =
  \frac18.
\]
By a union bound and pairwise independence,
\[
  \Pr\bigl[
    \exists x\in S_v\text{ marked with a marked later neighbour}
  \bigr]
  \leq
  \sum_{x\in S_v}
    p_x
    \sum_{\substack{y\in N_G(x)\\
                     y\text{ later than }x}}
       p_y
  \leq
  \frac{P_v}{8}.
\]
If some vertex in $S_v$ is marked and no marked vertex in $S_v$ has a
marked later neighbour, then one of these earlier neighbours is
selected and deletes $v$.  Consequently,
\[
  \Pr[v\text{ is deleted}]
  \geq
  P_v-\frac{P_v^2}{2}-\frac{P_v}{8}
  \geq
  \frac1{128}.
\]
For the last inequality, the left-hand side is increasing on the
interval in~\eqref{eq:hh-Pv-range}, and at $P_v=1/64$ it equals
\[
  \frac{111}{8192}>\frac1{128}.
\]
For a seed $s$, let $D_s$ be the number of current edges deleted in
the phase.  By~\eqref{eq:hh-good-degree-mass}, the average over the
seeds of
\[
  \sum_{\substack{v\ \mathrm{good}\\v\text{ deleted}}}d_G(v)
\]
is greater than $e/256$.  For every seed, this sum is at most
$2D_s$, because every deleted edge is counted at most once at each
endpoint.  Hence
\[
  \frac1{|\mathbb F_u|^2}\sum_sD_s>\frac e{512}.
\]
Thus, whenever $e>0$, at least one seed satisfies the selection
condition in \Cref{alg:hh-uniform-mis}:
\[
  512D_s\geq e.
\]
The seed space has polynomial size, so all values $D_s$ can be
computed in parallel and the least such seed can be selected.  Hence
one phase has an FO-uniform $\mathsf{NC}^1$ implementation.

\smallskip
\emph{Iteration.}
Let $V_t$, $J_t$, $W_t$ and $e_t=|E(H[V_t])|$ be as in \Cref{alg:hh-uniform-mis}. The analysis above gives
\[
  512e_{t+1}\leq511e_t
\]
whenever $e_t>0$ (when $e_t=0$, the inequality is immediate).  Since $512^{512}>2\cdot511^{512}$,
every block of $512$ phases at least halves the number of remaining edges.  As $e_0<u^2+1$, the graph $H[V_{t_*}]$ has no edges.
A $\Sigma^B_0$-induction on $t$ proves in $\VNCtwobar$ that $J_t$ is
independent, that there is no edge between $J_t$ and $V_t$, and that
every vertex in $V'\setminus V_t$ either belongs to $J_t$ or has a
neighbour in $J_t$.  Since $H[V_{t_*}]$ has no edges, the output $M=J_{t_*}\cup V_{t_*}$ is
independent and satisfies~\eqref{eq:hh-mis-correctness}.

\emph{Formalisation.}
The seed space $\mathbb F_u^2$ has at most $(8u)^6$ elements, so every probability in the analysis is a number of seeds, counted over explicitly computed tables: the marked sets $\mathcal M_s$, the selected sets $W_s$ and the numbers $D_s$ for all seeds $s$. The marking rule marks $v$ for exactly $p_vQ_u^2$ seeds, and pairwise independence is the bijectivity of $(r,c)\mapsto(r\xi_v+c,r\xi_w+c)$, so that exactly $p_vp_wQ_u^2$ seeds mark both $v$ and $w$. The estimates of the phase analysis are then inequalities between such counts, proved by counting; in particular, $512\sum_sD_s>Q_u^2\,e$, so some seed satisfies $512D_s\geq e$. Field arithmetic, marking, selection, edge counting, and the selection of the least seed have depth $O(\log u)$ in each phase.
Since there are $O(\log u)$ sequential phases, the complete circuit
has depth $O(\log^2 u)$.
\end{proof}

\subsection{The maximal consistent family and the final assignment}\label{subsec:hh-final}

Fix the table $R$ selected in \Cref{lem:hh-good-seed}.
Let $\mathcal C_R$ be the set of candidate codes that decode to a
single-sink WD compatible with $R$.  Every such WD is
a CWD, since it is collectible to its sink label, and therefore has
fewer than $K$ vertices by \Cref{lem:hh-good-seed}.
By \Cref{lem:hh-cwd-coding}, a CWD with
$t<K$ vertices has a code below
\[
  U_t\leq U_K\leq U\leq N^E,
\]
so every compatible single-sink WD is represented in $\mathcal C_R$.

Let $\mathcal G_R$ be the inconsistency graph on the candidate codes: two codes in $\mathcal C_R$
are adjacent exactly when the WDs they decode to are inconsistent.  Apply the circuit of \Cref{lem:hh-mis} once, taking
$V'$ to be $\mathcal C_R$, and let
\[
  \mathcal I\subseteq\mathcal C_R
\]
be the resulting maximal independent set. We identify a code in $\mathcal C_R$ with the WD it decodes to.

\begin{lemma}[Final configuration from one MIS computation]
\label{lem:hh-one-mis}
Let
\[
  G:=\bigvee_{\tau\in\mathcal I}\tau.
\]
Define
\begin{equation}
\label{eq:hh-output}
  X^*(P_i):=R(i,|G[i]|+1).
\end{equation}
Then $\VNCtwobar$ proves that $X^*$ avoids every bad event.
Moreover, $\mathcal I$ is pairwise consistent, $G$ is compatible
with $R$, and $|G[i]|<K$, for all $i\in[n]$.
Finally,
\begin{equation}
\label{eq:hh-merge-size}
  |G|
  \leq
  \sum_{i\in[n]}|G[i]|
  <nK.
\end{equation}
Consequently, $G$ has a polynomial-size encoding, every table entry
used in~\eqref{eq:hh-output} is well-defined, and $X^*$ is a well-formed
assignment.
\end{lemma}

\begin{proof}
Since $\mathcal I$ is independent in $\mathcal G_R$, its members are
pairwise consistent.  The merge properties in
\Cref{lem:hh-wd-operations} therefore show that $G$ is compatible
with $R$ and that every $\tau\in\mathcal I$ is a prefix of $G$.
For each $i\in[n]$, the paths $\tau[i]$, for $\tau\in\mathcal I$,
form a chain under the initial-segment order.  Hence $G[i]$ is the
longest of these paths, or is empty when $\mathcal I$ is empty.
Since every $\tau\in\mathcal I$ has fewer than $K$ vertices, we have $|G[i]|<K$.
Every vertex $v$ of $G$ belongs to $G[i]$ for at least one
$i\in S_{[v]}$, because $S_{[v]}\ne\varnothing$.  This proves
\eqref{eq:hh-merge-size}.  It also gives
\[
  |G[i]|+1\leq K,
\]
so every table entry in~\eqref{eq:hh-output} is defined.

Suppose, towards a contradiction, that some event $B$ is true under
$X^*$.  Adjoin to $G$ a new sink vertex $v$ labelled $B$, give it the
next extended $B$-label, and add an edge $u\to v$ from every old
vertex $u$ with $[u]\sim B$.  Let $H$ be the resulting WD, and let
$H(v)$ be the prefix consisting of the vertices having a directed
path to $v$.
For every $i\in S_B$, each vertex on $G[i]$ has a label dependent on
$B$ and therefore points to $v$.  Thus the new vertex reads
\[
  X_{H(v)}^v(P_i)
  =
  R(i,|G[i]|+1)
  =
  X^*(P_i).
\]
Since $B$ is true under $X^*$, the event at $v$ occurs.
Every old vertex $u$ of $H(v)$ has the same configuration in $H(v)$
as in $G$.  Indeed, every predecessor of $u$ in $G$ also has a path
through $u$ to $v$ and therefore belongs to $H(v)$.  Hence all old
events in $H(v)$ remain true.  Moreover, for all $i\in[n]$,
\[
  |H(v)[i]|
  \leq
  |G[i]|+1
  \leq K.
\]
It follows that $H(v)$ is a single-sink WD compatible with $R$, and
therefore its code $c$ belongs to $\mathcal C_R$.

Every $\tau\in\mathcal I$ is a prefix of $G$, and $G$ is a prefix of
$H$.  Thus every $\tau\in\mathcal I$, as well as $H(v)$, is a prefix
of $H$.  By \Cref{lem:hh-wd-operations}, $H(v)$ is consistent
with every member of $\mathcal I$, so $c$ has no neighbour in
$\mathcal I$.  Since $\mathcal I$ is maximal in the inconsistency
graph on $\mathcal C_R$, we must have
\[
  c\in\mathcal I.
\]
The merge properties then imply that $H(v)$ is a prefix of $G$.
Choose $i\in S_B$, which is possible because $S_B\ne\varnothing$.
Every vertex on $G[i]$ points to $v$, so
\[
  |H(v)[i]|=|G[i]|+1.
\]
On the other hand, since $H(v)$ is a prefix of $G$, the path
$H(v)[i]$ is an initial segment of $G[i]$, and hence
\[
  |H(v)[i]|\leq|G[i]|.
\]
This is a contradiction. Therefore, $X^*$ avoids every bad event.
\end{proof}

\subsection{Proof of \texorpdfstring{\Cref{thm:hh-vnc2}}{the main theorem}}\label{subsec:hh-main}

We now have all the pieces in place to complete the proof of \Cref{thm:hh-vnc2}.

\begin{proof}[Proof of \Cref{thm:hh-vnc2}]
Work in $\VNCtwobar$, and let $I$ be an encoded atomic LLL instance satisfying the slack condition. Let $\operatorname{Avoid}_{a,b}(I)$ be the assignment~\eqref{eq:hh-output}, where $R$ is the table of \Cref{lem:hh-good-seed} and $\mathcal I$ is the maximal independent set computed in \Cref{subsec:hh-final} by one application of the circuit of \Cref{lem:hh-mis} to $\mathcal G_R$. By \Cref{lem:hh-one-mis}, $\operatorname{Avoid}_{a,b}(I)$ is a well-formed assignment that avoids every bad event, so $\exists\rho\;\operatorname{Avoids}(I,\rho)$.

Each step is given by FO-uniform polynomial-size circuits of depth $O(\log^2 N)$: table generation and seed selection, CWD decoding, compatibility and consistency testing, construction of $\mathcal G_R$, the MIS computation, merging, and the final output. Since only a fixed number of these circuits are composed, $\operatorname{Avoid}_{a,b}$ is an $\FNCtwo$ function, and hence a function symbol of $\VNCtwobar$. The formula $\exists\rho\;\operatorname{Avoids}(I,\rho)$ is in the language of $\VNCtwo$, so its proof transfers from $\VNCtwobar$ to $\VNCtwo$ by conservativity.
\end{proof}

\section{\texorpdfstring{$k$}{k}-CNF formulas}
\label{sec:kcnf}
We conclude by applying \Cref{thm: LLL in PV,thm:LLL-in-APC,thm:det-mt-pv,thm:hh-vnc2} to CNF formulas. Beyond substituting the clause-falsification probability into the LLL conditions, we check that the instances and numerical hypotheses required by these theorems can themselves be constructed and verified in the corresponding theories.

Throughout the section, let $F$ be an \emph{exact $k$-CNF formula} over Boolean variables $P_1,\ldots,P_n$, that is, every clause of $F$ consists of $k$ literals on $k$ distinct variables. For a clause $C$, let $A_C$ be the bad event that $C$ is falsified, and let $\vbl(C)$ be the set of variables occurring in $C$. Let
\[
d:=\max_C|\Gamma(A_C)|
\qquad\text{and}\qquad
\lambda_d:=\frac{d^d}{(d+1)^{d+1}},
\]
so that $d$ is the maximum number of other clauses sharing a variable with a given clause. This section proves the following theorem.

\begin{theorem}[$k$-CNF formulas]\label{thm:kcnf}
The following hold for exact $k$-CNF formulas $F$.
\begin{enumerate}
\item For every fixed $r\geq1$, $\PVO$ proves that $F$ is satisfiable if $2^{-kr}\leq\lambda_d^{r+1}$.
\item $\APC$ proves that $F$ is satisfiable if $2^{-k}\leq\lambda_d$. Moreover, finding a satisfying assignment under this condition is deterministic polynomial-time many-one reducible to a single instance of $\mathsf{LossyCode}$.
\item For all fixed $d$ and $r\geq2$, $\PVO$ proves that $F$ is satisfiable if $2^{-k}\leq(1-\frac1r)\lambda_d$.
\item For all fixed $1\leq a\leq b$, $\VNCtwo$ proves that $F$ is satisfiable if $2^{-kb}(d+1)^a\leq\lambda_d^b$.
\end{enumerate}
In cases~(i) and~(iii), a satisfying assignment is computed by a $\PV$-function, and in case~(iv) by an $\FNCtwo$ function.
\end{theorem}

Since
\[
\lambda_d=\frac{1}{(d+1)(1+1/d)^d}>\frac{1}{e(d+1)},
\]
the four conditions hold in particular when, respectively,
\[
d+1\leq\frac{2^{kr/(r+1)}}{e},
\qquad
d+1\leq\frac{2^k}{e},
\qquad
d+1\leq\Bigl(1-\frac1r\Bigr)\frac{2^k}{e},
\qquad
d+1\leq e^{-b/(a+b)}\,2^{kb/(a+b)}.
\]
These bounds are compared in \Cref{subsec:results}.

\subsection{CNF formulas as LLL instances}

We first verify that clause-falsification events form instances of the framework of \Cref{subsec:lllframework}, in $\PVO$. Every variable has domain $D_i=\{0,1\}$ and distribution $\mu_i(0)=\mu_i(1)=\frac12$.

\paragraph{The conditional-probability circuit.} Given $A_C$ and a partial assignment $\rho$, the circuit $\CP(A_C,\rho)$ scans $C$. If some literal of $C$ whose variable is assigned by $\rho$ is satisfied, it outputs $0$. Otherwise it counts the number $t$ of unset variables of $C$ and outputs $2^{-t}$. We verify the two identities of \Cref{def:cp} in $\PVO$. If $\rho$ assigns every variable of $C$, then $t=0$, so $\CP$ outputs $1$ exactly when no literal of $C$ is satisfied, that is, when $A_C$ occurs. Now let $P_i\in\vbl(C)$ be unset. If some literal whose variable is assigned by $\rho$ already satisfies $C$, then all three values $\CP(A_C,\rho)$ and $\CP(A_C,\rho\cup\{P_i=b\})$, $b\in\{0,1\}$, are $0$. Otherwise, since the variables of $C$ are distinct, $P_i$ occurs in exactly one literal of $C$; exactly one value of $P_i$ satisfies this literal, giving $0$, while the other leaves $t-1$ unset variables, so that
\[
\tfrac12\CP(A_C,\rho\cup\{P_i=0\})+\tfrac12\CP(A_C,\rho\cup\{P_i=1\})
=\tfrac12\,2^{-(t-1)}=2^{-t}=\CP(A_C,\rho).
\]
In particular, $\CP(A_C,\emptyset)=2^{-k}$.

\paragraph{The certificate.} If $d=0$, the clauses have pairwise disjoint variable sets, and a satisfying assignment is obtained by satisfying each clause separately. Assume $d\geq1$, and put $x_C:=1/(d+1)$ for every clause $C$. Then
\[
x'_C
=\frac{1}{d+1}
\Bigl(\frac{d}{d+1}\Bigr)^{|\Gamma(A_C)|}\geq \lambda_d.
\]
The padding convention of \Cref{subsec:lllframework} holds automatically. Indeed, $x_C/(1-x_C)=1/d$, so $S\leq m$, and $1/x'_C\leq1/\lambda_d=(d+1)(1+1/d)^d<4(d+1)$, by the binomial estimate at the end of the mass bound in the proof of \Cref{lem:hh-cwd-coding}. Hence the integer $M$ of~\eqref{eq:choice-M} is polynomially bounded.

\paragraph{Atomic representation.} For the theorem of \Cref{sec:hh-vnc2}, each event $A_C$ is represented by the sorted scope $S_C:=\{i:P_i\in\vbl(C)\}$ together with the unique bit string $\alpha_C$ falsifying every literal of $C$. Then $p=2^{-k}$, the maximum closed dependency degree is $d+1$, and
\[
q_{d+1}=\frac1{d+1}\Bigl(1-\frac1{d+1}\Bigr)^{d}=\frac1{d+1}\Bigl(\frac{d}{d+1}\Bigr)^d=\lambda_d.
\]
This representation and the numbers $p$ and $d$ are computed from $F$ by an $\FNCtwo$ function.

\subsection{Proof of \texorpdfstring{\Cref{thm:kcnf}}{the theorem}}

\begin{proof}[Proof of \Cref{thm:kcnf}]
We may assume $d\geq1$. In each case, we verify the hypothesis of the corresponding theorem.
\begin{enumerate}
\item By $\CP(A_C,\emptyset)=2^{-k}$ and $\lambda_d\leq x'_C$,
\[
\CP(A_C,\emptyset)^r=2^{-kr}\leq\lambda_d^{r+1}\leq(x'_C)^{r+1},
\]
which is the slack condition~\eqref{eqn:slack_LLL}. Apply \Cref{thm: LLL in PV}.
\item Similarly, $\CP(A_C,\emptyset)=2^{-k}\leq\lambda_d\leq x'_C$ is the LLL condition~\eqref{eq:apc-lll-condition}. Apply \Cref{thm:LLL-in-APC} and, for the reduction, \Cref{cor:lossycode}.
\item Here $\CP(A_C,\emptyset)\leq(1-\frac1r)\lambda_d\leq(1-\frac1r)x'_C$, which is~\eqref{eq:det-mt-slack}, and $|\Gamma(A_C)|\leq d$, which is~\eqref{eq:det-mt-degree}. Apply \Cref{thm:det-mt-pv}.
\item With $p=2^{-k}$ and $q_{d+1}=\lambda_d$, the condition reads $p^b(d+1)^a\leq q_{d+1}^b$, which is~\eqref{eq:hh-slack} for the closed degree $d+1$ in place of $d$. Apply \Cref{thm:hh-vnc2}.
\qedhere
\end{enumerate}
\end{proof}

\bibliographystyle{plain}
\bibliography{ref}

\end{document}